\documentclass[aps,prl,reprint,superscriptaddress,nofootinbib,floatfix]{revtex4-2}

\usepackage{amsmath, amssymb, amsthm}
\usepackage{graphicx}
\usepackage{xcolor}
\usepackage{tikz}
\usetikzlibrary{decorations.pathreplacing}
\usepackage{placeins}
\usepackage{braket}
\usepackage[hidelinks]{hyperref}

\newcommand{\Fib}{\mathrm{Fib}}
\newcommand{\Wt}{\mathcal{L}^{\tau,\tau}_{\mathbf{1}\leftarrow\mathbf{1}}}
\newcommand{\phigold}{\varphi}
\newcommand{\bi}{\boldsymbol{i}}
\newcommand{\bs}{\boldsymbol{s}}
\newcommand{\bt}{\boldsymbol{t}}
\tikzset{zb/.style={}, xl/.style={}, yl/.style={}, aone/.style={}, bone/.style={}, atwo/.style={},
  btwo/.style={}, athree/.style={}, bthree/.style={}, zt/.style={}}
\newcommand{\cgbands}{%
  \fill[black!6, rounded corners=4pt] (1.5,-1.85) rectangle (2.85,1.85);     
  \fill[black!6, rounded corners=4pt] (3.05,-1.85) rectangle (5.25,1.85);    
  \fill[black!6, rounded corners=4pt] (5.45,-1.85) rectangle (8.35,1.85);    
  \fill[black!6, rounded corners=4pt] (8.55,-1.85) rectangle (10.75,1.85);}  
\newcommand{\cgbandlabels}{%
  \node at (2.175,-2.3) {$\bra{\lambda;\bt}$};
  \node at (4.15,-2.3) {(1) vertices};
  \node at (6.9,-2.3) {(2) half-braiding};
  \node at (9.65,-2.3) {$\ket{\alpha;\nu\,\bi;\mu\,\bs}$};
  \node[font=\footnotesize] at (2.175,-2.85) {$e_{\bt}^\dagger$};
  \node[font=\footnotesize] at (4.15,-2.85) {$V^{a_3}_{a_1a_2}\otimes V^{\bar b_3}_{\bar b_1\bar b_2}$};
  \node[font=\footnotesize] at (6.9,-2.85) {$\mathbf 1_{a_1}\otimes c_{\bar b_1a_2}\otimes\mathbf 1_{\bar b_2}$};
  \node[font=\footnotesize] at (9.65,-2.85) {$(e_{\bi}\otimes e_{\bs})\circ\alpha$};}
\newcommand{\cgskeleton}{%
  \draw[zb] (11.2,0) -- (10.3,0);
  \draw[xl] (10.3,0) -- (9.3,0.95);
  \draw[yl] (10.3,0) -- (9.3,-0.95);
  \draw[aone] (9.3,0.95) -- (8.8,1.45) -- (4.3,1.45) -- (3.8,0.95);
  \draw[btwo] (9.3,-0.95) -- (8.8,-1.45) -- (4.3,-1.45) -- (3.8,-0.95);
  \draw[atwo] (9.3,-0.95) -- (8.8,-0.45) -- (7.2,-0.45) .. controls (6.5,-0.45) and (6.5,0.45) ..
    (5.8,0.45) -- (4.3,0.45) -- (3.8,0.95);
  \draw[bone, preaction={draw, black!6, line width=4pt, solid}]
    (7.2,0.45) .. controls (6.5,0.45) and (6.5,-0.45) .. (5.8,-0.45);
  \draw[bone] (9.3,0.95) -- (8.8,0.45) -- (7.2,0.45);
  \draw[bone] (5.8,-0.45) -- (4.3,-0.45) -- (3.8,-0.95);
  \draw[athree] (3.8,0.95) -- (2.2,0);
  \draw[bthree] (3.8,-0.95) -- (2.2,0);
  \draw[zt] (2.2,0) -- (1.3,0);
  \foreach \p in {(10.3,0),(9.3,0.95),(9.3,-0.95),(3.8,0.95),(3.8,-0.95),(2.2,0)} \node[vtx] at \p {};}
\newcommand{\Tr}{\operatorname{Tr}}
\newcommand{\Tube}{\mathrm{Tube}(\Fib)}
\newcommand{\Ttw}{T_{\rm tw}}
\newcommand{\Htw}{H_{\rm tw}}
\newcommand{\CRT}{\mathsf{CRT}}
\newcommand{\sT}{\mathsf{T}}
\newcommand{\sC}{\mathsf{C}}
\newcommand{\Oeps}{\mathcal{E}}
\newcommand{\Oc}{\mathcal{C}}
\newcommand{\Oj}{\mathcal{J}}
\newcommand{\Z}{\mathbb{Z}}
\newcommand{\etao}{\eta_{\mathrm{odd}}}
\newcommand{\etae}{\eta_{\mathrm{even}}}
\newcommand{\etac}{\eta_{\mathrm{CZ}}}
\newcommand{\etactw}{\tilde\eta_{\mathrm{CZ}}}
\newcommand{\Htwe}{\tilde H}
\newcommand{\CZ}{\mathrm{CZ}}

\newcommand{\Mc}{\mathcal{M}}
\newcommand{\On}{\mathcal{O}}
\newcommand{\Dfour}{D_4}

\begin{document}

\title{Categorical eigenstate thermalization}

\author{Kristan Jensen}
\affiliation{Department of Physics and Astronomy, University of Victoria, Victoria, BC V8W 3P6, Canada}
\author{Sridip Pal}
\affiliation{Department of Theoretical Physics, Tata Institute of Fundamental Research, Homi Bhabha Rd, Mumbai 400005, India}
\author{Moshe Rozali}
\affiliation{Department of Physics and Astronomy, University of British Columbia, Vancouver, BC V6T 1Z1, Canada}

\date{\today}

\begin{abstract}

We formulate the eigenstate thermalization hypothesis (ETH) for 1+1-dimensional systems with a categorical symmetry. Matrix elements must be resolved by representations of the tube algebra, or equivalently by objects of the Drinfeld center, since resolving them by conserved charges alone can lead to apparent violations of the ETH. We present a categorical Wigner-Eckart theorem that splits matrix elements into Clebsch-Gordan coefficients and reduced matrix elements, which we propose obey the ETH. We test this in chains with non-abelian, anomalous, and non-invertible symmetry, and give evidence that the smooth part of the reduced matrix elements of local operators is nearly the same in every symmetry sector.
\end{abstract}

\maketitle

\emph{The categorical ETH ansatz.}
\label{sec:intro}
The eigenstate thermalization hypothesis (ETH) \cite{Deutsch,Srednicki94,Srednicki99} explains how an isolated quantum system reaches equilibrium. It states that the matrix elements of few-body observables in the energy eigenbasis take a universal form:
\begin{equation}
  \label{eq:eth}
  \begin{split}
  O_{mn} &\;=\; O(\bar E)\,\delta_{mn}
  \;+\; e^{-S(\bar E)/2} f_O(\bar E, \omega)\, R_{mn},\\
  \bar E &\;=\; \tfrac{E_m+E_n}{2},\qquad \omega = E_m - E_n,
  \end{split}
\end{equation}
where the microcanonical expectation value $O(\bar E)$ and $|f_O(\bar E,\omega)|^2$ are smooth functions, $S(\bar E)$ is the microcanonical entropy, and the $R_{mn}$ are independent pseudo-random variables of zero mean and unit variance \cite{DAlessio}. As with other diagnostics of chaos, the ansatz applies only once all symmetries have been resolved, separating randomness from relations implied by symmetry. Indeed, unresolved symmetries produce apparent violations of \eqref{eq:eth} and of random-matrix spectral statistics \cite{MondainiRigol,ODea}.

For a chaotic many-body system with an abelian symmetry, one diagonalizes the conserved charges and tests the ETH in each charge sector \cite{MondainiRigol,LeBlondRigol}. Non-commuting charges are handled by the non-abelian ETH \cite{Murthy,Lasek,PatilRigol,Noh,JindalHosur,Majidy}, in which the Wigner-Eckart theorem separates the multiplet structure from reduced matrix elements that obey the ETH. Spin chains can have more general symmetries. Some symmetry operators have no inverse, such as Kramers-Wannier duality in the critical Ising model and its analogues in anyon chains \cite{Feiguin,BuicanGromov,AMF}. Some group symmetries cannot be made on-site, which is how 't~Hooft anomalies are realized on the lattice \cite{Else:2014anomalous,Lin:2019anomalies}. Both of these are described by fusion categories \cite{SchaferNamekiICTP,ShaoTASI,BhardwajLectures}.

Such symmetries can relate different many-body systems, for example a chain on a ring and the same chain with a twisted boundary condition at one bond. In the self-dual Ising chain, Kramers-Wannier duality maps the $\Z_2$-odd states of the periodic chain onto the $\Z_2$-even states of the antiperiodic chain, so the two sectors are exactly isospectral. In a chaotic Fibonacci chain, a non-invertible symmetry relates a sector of the periodic chain to a sector of a twisted chain in the same way, and it also equates the matrix elements, in the two sectors, of operators that commute with the symmetry. Testing the ETH block by block treats these matrix elements as independent and misses these relations. Here we propose a form of the ETH that includes all such relations, for a general categorical symmetry in 1+1 dimensions.

For a finite group without an anomaly, our proposal is the non-abelian ETH in every twisted chain, extended to operators that create symmetry defects. Gauging a subgroup can turn the symmetry into an anomalous or a non-invertible one. It changes which sectors lie in the periodic chain and which operators are local, but not the spectra or the reduced matrix elements in corresponding sectors, so for these symmetries the categorical ansatz follows from that of the group. We test it in chains with non-abelian, anomalous and non-invertible symmetries, summarizing our results for all three below. The last is a Fibonacci chain, whose symmetry cannot be obtained by gauging a finite group~\cite{Etingof:2002vpd}.

\paragraph{Sectors and anyons.}
\label{sec:framework:tube}
Put the chain on a ring, and let $\mathcal C$ be the fusion category of its symmetry lines. We review fusion categories, and the construction below, in Section~\ref{sec:wetheorem} of the Supplemental Material~\cite{CategoricalETHSupplement}. For a finite group the simple lines are the group elements. Inserting a simple line $x$ at one bond gives a twisted chain with Hilbert space $\mathcal H_x$, and the trivial line $x=\mathbf 1$ gives the periodic chain. The symmetry acts on these spaces through operators made of symmetry lines wrapped around the ring, some of which map one twisted space into another. These operators form the tube algebra, whose irreducible representations are labeled by the anyons $\mu$ of the Drinfeld center $Z(\mathcal C)$ \cite{Muger:2003quantumdouble,Lin:2022asymptotic}. For an anomaly-free $\Z_2$ symmetry these are the four anyons of the toric code, namely the even and the odd states of the periodic and of the antiperiodic chain. The Hilbert space decomposes as
\begin{equation}
  \label{eq:bimodule}
  \bigoplus_x \mathcal H_x \;=\; \bigoplus_{\mu} V_\mu \otimes \Mc_\mu\,,
\end{equation}
where the tube algebra acts on $V_\mu$ and the Hamiltonian acts as $\mathbf 1\otimes H_\mu$. Each basis vector of $V_\mu$ labels a component of $\mu$, that is, a sector $W^\mu_{y,s}$ of states in one twisted space $\mathcal H_y$. The index $s$ tells apart components in the same space, and we suppress it in general formulas. Each eigenstate $m$ of $H_\mu$ appears once in every component, so the components of one anyon are exactly isospectral \cite{CuiJensenPalRozali}, and elements of the tube algebra called intertwiners map them onto each other. For a group the components are the states of one multiplet, or lie in twisted spaces with conjugate twists. In the Fibonacci chain one anyon has a component in the periodic chain and one in the twisted chain. Our companion paper~\cite{CuiJensenPalRozali} formulates random-matrix theory for these sectors.

\paragraph{Charged operators and the ansatz.}
\label{sec:framework:ansatz}

An operator is neutral if it commutes with the entire tube algebra, and not only with the conserved charges. Such an operator acts within each representation, as $\mathbf 1\otimes O_{\Mc}$ on $V_\mu\otimes\Mc_\mu$, so its matrix elements between components of one representation coincide exactly. In contrast, a charged operator transforms under the tube algebra as a nontrivial anyon $\nu$, its tube charge. Like a sector, a component of a charged operator carries a lower label, the line $x$ on which it ends, and we write it as $O^{(\nu)}_x$.

An operator with $x=\mathbf 1$ is a charged operator in the familiar sense and acts within one Hilbert space, as $\sigma^z$ does in the Ising chain. An operator with $x\neq\mathbf 1$ is a \emph{defect-creation operator}. It sits at the end of a symmetry line $x$, so it changes the boundary condition of the chain at one point and maps $\mathcal H_y$ to $\mathcal H_{y'}$ with $y'\subset x\otimes y$. A non-invertible symmetry can put both kinds in one multiplet. In the Ising conformal field theory, the order operator ($x=\mathbf 1$) and the disorder operator at the end of the $\Z_2$ line ($x=\eta$) both carry the charge $(\sigma,\sigma)$, and Kramers-Wannier duality maps one into the other.

Our central proposal is an ETH ansatz for neutral and charged operators, including defect-creation operators. The first step uses the categorical Wigner-Eckart theorem, which follows from Schur's lemma for the tube algebra and which we present in Section~\ref{sec:wetheorem} (see also \cite{BLV}), to separate the kinematics fixed by the symmetry from the dynamical content of the matrix elements. Matrix elements of an operator of tube charge $\nu$ between states of the sectors $W^{\mu}_y$ and $W^{\mu'}_{y'}$ factorize:
\begin{equation}
  \label{eq:wepure}
  \braket{W^{\mu'}_{y'}, n \,|\, O^{(\nu)}_x \,|\, W^{\mu}_{y}, m}
  \;=\; C^{\,\nu x}_{\mu y\to\mu' y'}\; X^{\mu\mu'}_{\nu,\,nm},
\end{equation}
where $C^{\,\nu x}_{\mu y\to\mu' y'}$ is the categorical Clebsch-Gordan (CG) coefficient for fusing the component $x$ of $\nu$ with the component $y$ of $\mu$ into the component $y'$ of $\mu'$, and $X^{\mu\mu'}_{\nu,\,nm}$ is a reduced matrix element. We call an ordered pair of sectors $W^\mu_y\to W^{\mu'}_{y'}$ a \emph{channel}. The CG coefficient vanishes unless $\mu'$ appears in $\nu\otimes\mu$, and otherwise the categorical data fix it. We suppress a fusion-multiplicity label and the junction where the operator's line meets the twist line, which are fixed in all our examples. Section~\ref{sec:wetheorem} gives the general form and a procedure for computing the coefficients. The reduced matrix element depends on the two sectors only through their anyon types, since the tube algebra identifies the multiplicity spaces of the components of one anyon. In the Wigner-Eckart theorem for $SU(2)$ the spins play the role of the anyons, and the magnetic quantum numbers that of the components. Applying the ETH to the reduced matrix element gives our {\it categorical ETH ansatz},
\begin{equation}
  \label{eq:wecharged}
  \boxed{\begin{aligned}
  &\braket{W^{\mu'}_{y'}, n \,|\, O^{(\nu)}_x \,|\, W^\mu_y, m}\\
  &\qquad= C^{\,\nu x}_{\mu y\to\mu' y'}\;O^{\mu}_\nu(\bar E)\,\delta_{\mu\mu'}\,\delta_{mn}\\
  &\qquad\quad+ C^{\,\nu x}_{\mu y\to\mu' y'}\;e^{-\bar S(\bar E)/2}\,f^{\mu\mu'}_\nu(\bar E,\omega)\,R^{\mu\mu'}_{nm}
  \end{aligned}}
\end{equation}
where $m$ and $n$ label the eigenstates of $H_\mu$ and $H_{\mu'}$, so all components of an anyon share the same label, and $\omega=E_n-E_m$. Here $S_\mu=\ln\rho_\mu$ is the microcanonical entropy of a sector of anyon $\mu$, the same for all its components, and $\bar S = \tfrac{1}{2}[S_\mu(\bar E) + S_{\mu'}(\bar E)]$ is the mean of the two sector entropies. The $R^{\mu\mu'}_{nm}$ are the pseudo-random variables of \eqref{eq:eth}, one matrix for each operator and pair of anyon types.

The split between the CG coefficient and the smooth functions depends on how the fusion vertices are normalized. We use the isotopy normalization \cite{Kitaev:2006anyons}, for which we will see below that the smooth functions of a local operator are the same in every channel up to small corrections.

The diagonal term carries $\delta_{\mu\mu'}\delta_{mn}$ but no Kronecker delta in the components, so it connects the matched eigenstates $\ket{W^\mu_y,m}$ and $\ket{W^\mu_{y'},m}$ of any two components of one anyon, whether they lie in one twisted space or in two. Within one component it can give a charged operator a nonzero thermal value. This requires $\mu$ to appear in $\nu\otimes\mu$, which never happens for an abelian group without an anomaly. It is familiar for non-abelian groups, for example for a quadrupole operator in multiplets of spin $j\geq1$ \cite{Murthy}, and it also happens for anomalous abelian groups and for non-invertible symmetries.

\emph{The models.}
\label{sec:models}
We test \eqref{eq:wecharged} with exact diagonalization in three chains, summarized in Table~\ref{tab:examples}. 
\begin{table}[t]
\centering
\footnotesize
\setlength{\tabcolsep}{3pt}
\begin{tabular}{l|lll}
\hline\hline
 & $S_3$ & type-III & Fibonacci \\
\hline
symmetry & $S_3$ & $\Z_2^3$, anomalous & $\Fib$ \\
anyons & $8$ & $22$ & $4$ \\
example & $(e,\mathbf 2)$ & $\etae$, $\epsilon=+1$ & $(\tau,\tau)$ \\
components & $\Z_3$ charge $\pm1$ & $\etao=\pm1$ & $W_-$ and $W_1$ \\
lie in & periodic chain & a twisted chain & periodic, twisted \\
intertwiner & transposition & charge $\etactw$ & from the $\tau$ line \\
\hline\hline
\end{tabular}
\caption{Our three examples, with one anyon of two isospectral components for each. The End Matter explains the notation for the type-III chain.}
\label{tab:examples}
\end{table}

\paragraph{Group symmetry.} Our first example is the three-state Potts chain with a next-nearest-neighbor coupling, which we describe in Section~\ref{sec:s3}. Its $S_3$ symmetry has no anomaly. For any such group $G$ the tube algebra is the quantum double $D(G)$ \cite{deWildPropitius:1995}, whose anyons are pairs of a conjugacy class and an irreducible representation of the centralizer of one of its elements. In each twisted space the categorical ETH reduces to the non-abelian ETH of the centralizer.

\paragraph{Anomalous abelian symmetry.} Next we discuss a qubit chain whose $\Z_2^3$ symmetry carries the type-III anomaly $\omega$, a mixed anomaly of all three generators. Its tube algebra is the twisted quantum double $D^\omega(\Z_2^3)$ \cite{deWildPropitius:1995,Goff:2006twisted}, with $22$ anyons, $14$ of them of quantum dimension $2$. In each twisted space two of the conserved charges anticommute, so every level there is at least doubly degenerate. In a basis that diagonalizes one of these two charges the other is an intertwiner between its charge sectors, so it is not enough to resolve a commuting set of charges. We treat this chain in Section~\ref{sec:typeIII} of the End Matter, where gauging maps it to chains with non-abelian or non-invertible symmetries.

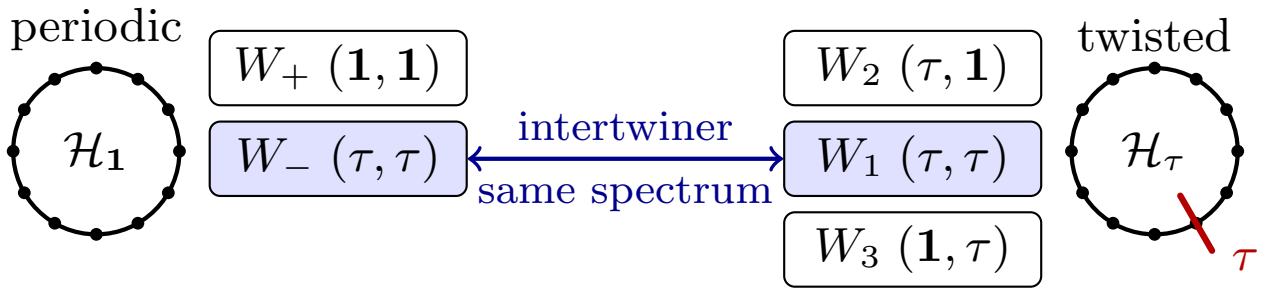
\begin{figure}[t]
\centering
\begin{tikzpicture}[font=\small, line cap=round,
  sec/.style={draw, rounded corners=2pt, inner sep=2.5pt, minimum width=1.7cm}]
  \draw[thick] (0,0) circle (0.55);
  \foreach \a in {0,30,...,330} \fill (0,0) ++(\a:0.55) circle (1.2pt);
  \node at (0,0) {$\mathcal H_{\mathbf 1}$};
  \node[above] at (0,0.55) {periodic};
  \draw[thick] (7.0,0) circle (0.55);
  \foreach \a in {0,30,...,330} \fill (7.0,0) ++(\a:0.55) circle (1.2pt);
  \draw[very thick, red!70!black] (7.0,0) ++(-60:0.34) -- ++(-60:0.42);
  \node[red!70!black] at (7.6,-0.72) {$\tau$};
  \node at (7.0,0) {$\mathcal H_\tau$};
  \node[above] at (7.0,0.55) {twisted};
  \node[sec] (Wp) at (1.6,0.55) {$W_+$\;$(\mathbf 1,\mathbf 1)$};
  \node[sec, fill=blue!12] (Wm) at (1.6,-0.05) {$W_-$\;$(\tau,\tau)$};
  \node[sec] (W2) at (5.4,0.55) {$W_2$\;$(\tau,\mathbf 1)$};
  \node[sec, fill=blue!12] (W1) at (5.4,-0.05) {$W_1$\;$(\tau,\tau)$};
  \node[sec] (W3) at (5.4,-0.65) {$W_3$\;$(\mathbf 1,\tau)$};
  \draw[<->, thick, blue!55!black] (Wm.east) -- (W1.west)
    node[midway, above, font=\footnotesize] {intertwiner}
    node[midway, below, font=\footnotesize] {same spectrum};
\end{tikzpicture}

\caption{The Fibonacci chain. The five sectors, $W_\pm$ of the periodic chain and $W_{1,2,3}$ of the twisted chain,
with their anyons in $Z(\Fib)$, and the intertwiner between the two components of $(\tau,\tau)$.}
\label{fig:fib}
\end{figure}

\paragraph{Non-invertible symmetry.} Finally we discuss a periodic golden chain of Fibonacci anyons \cite{Feiguin}, perturbed by an integrability-breaking Fibonacci-symmetric coupling between next-nearest neighbors. Its symmetry category $\Fib$ has the simple lines $\mathbf 1$ and $\tau$, with $\tau\otimes\tau=\mathbf 1\oplus\tau$, so there is one twisted chain. The periodic chain splits into two sectors $W_\pm$, and the twisted chain into three, $W_1$, $W_2$ and $W_3$. These five sectors are the components of the four anyons of $Z(\Fib)$, which are pairs of simple lines. The anyon $(\tau,\tau)$ has two components, $W_-$ and $W_1$, as shown in Fig.~\ref{fig:fib}, and the intertwiner between them is built from the non-invertible line $\tau$. Local operators are neutral in this chain. The charged operators are open $\tau$ strings, whose endpoints carry the charge, and defect-creation operators, which have a single endpoint. See Section~\ref{sec:model} for details.

In each chain we construct the full tube algebra and the projectors onto its irreducible representations, building on \cite{BuicanGromov,AMF,Belletete,Sinha,FerragattaVanRees,LDV}, so that every sector we study has a definite anyon type. To our knowledge, the lattice intertwiner between the periodic and the twisted Fibonacci chain is new.

\emph{Checks of the ansatz: exact identities.}
\label{sec:checks}
The tube algebra implies exact identities on the lattice, which test our construction of the sectors, the intertwiners and the charged operators, and all of them hold to $2\times10^{-10}$ or better. The components of one anyon are isospectral and the matrix elements of neutral operators coincide between them, also for $W_-$ and $W_1$ of the Fibonacci chain. Matrix elements of charged operators vanish in channels forbidden by fusion, and the Wigner-Eckart relations hold between the components of a multiplet. An operator of indefinite anyon type also tests the braiding phases. For the equal-weight defect-creation operator of Section~\ref{sec:we} they fix the ratio of $\sum_{m,n}|O_{mn}|^2$ in the channels $W_+\to W_2$ and $W_+\to W_3$ to $1.51639\ldots$, which the lattice reproduces to twelve digits. 

\paragraph{Checks of the ansatz: Clebsch-Gordan weights.} We check the CG coefficients by summing over all states at infinite temperature. Let the weight $\kappa_{\mu y\to\mu' y'}$ of a channel be $\sum_{m,n}|O_{mn}|^2$, summed over the states of its two sectors and divided by their dimensions. The ansatz \eqref{eq:wecharged} with sector-blind smooth functions (which we discuss below) predicts
\begin{equation}
  \label{eq:kappa}
  \kappa_{\mu y\to\mu' y'}\simeq\kappa_O\,\big|C^{\,\nu x}_{\mu y\to\mu' y'}\big|^2\big/\sqrt{d_\mu\,d_{\mu'}}\,,
\end{equation}
where $d_\mu$ is the quantum dimension of $\mu$ and $\kappa_O$ is set by the operator alone, as we derive in Section~\ref{sec:wetheorem}. For the $\tau$ string of the Fibonacci chain we find that $\kappa_{W_+\to W_-}/\kappa_{W_2\to W_3}$ approaches the golden ratio $\phigold$ with corrections consistent with $L^{-2}$. The limiting value is the ratio of the squared CG coefficients, since $\sqrt{d_\mu d_{\mu'}}$ is the same in both channels. In the $S_3$ chain we compute the weight ratios exactly at finite $L$ in Section~\ref{sec:s3:charged} and find that they likewise agree with \eqref{eq:kappa} up to exponentially small corrections in $L$.

\emph{Checks of the ansatz: statistics.}
\label{sec:checks:statistical} Once the tube algebra is resolved, we test the ETH in each sector with standard diagnostics \cite{DAlessio,Beugeling1,Beugeling2,KimIkedaHuse,MondainiRigol,LeBlond}, defined in Section~\ref{sec:s3:sectors}. These are the mean gap ratio $\braket{r}$ \cite{OganesyanHuse,AtasBogomolnyGiraudRoux}, the fluctuations $\Sigma_{\rm d}$ and $\Sigma_{\rm od}$ of the diagonal and off-diagonal matrix elements, the ratio $\Gamma_O=\overline{|O_{mn}|^2}/\overline{|O_{mn}|}^{\,2}$ of the off-diagonal elements, and the largest deviation $z$ of the $N$ diagonal elements from the smooth function $O(\bar E)$, in units of their standard deviation at nearby energies. As Table~\ref{tab:checks} shows, every sector we study is chaotic, with nearly Gaussian matrix elements in the class of the Gaussian orthogonal ensemble (GOE). The fluctuation $\Sigma_{\rm d}$ falls as $e^{-S_\mu/2}$, and we see no anomalous eigenstates at the largest sizes.

We find no correlations between the spectra of different sectors, except for the components of one anyon and for sectors with complex-conjugate topological spins, whose spectra coincide. The cross-sector form factors in Figs.~\ref{fig:sffs3} and~\ref{fig:sfffib} show this, which is evidence that the sectors are correctly resolved. In the unperturbed golden chain, which is integrable, $\Sigma_{\rm d}$ falls with the block dimension $D_b$ only as $D_b^{-0.14}$, consistent with the weak ETH \cite{Alba,LeBlond}, compared with $D_b^{-0.48}$ in the chaotic chain. In the chaotic chains, the exceptions to the GOE statistics are some defect-creation operators that mix tube charges. As Section~\ref{sec:hoyt} explains, a combination of two such operators from $W_-$ to $W_1$ has $\Gamma_O\simeq1.50$, against $1.60$ for either alone, because their matrix elements have different phases.

The ansatz also fixes the size of the off-diagonal elements, through the factor $e^{-S/2}$. The spectral function $|f_O(\bar E,\omega)|^2=\rho_\mu(\bar E)\,\overline{|O_{mn}|^2}$ of a neutral operator should therefore not depend on $L$. In the Fibonacci chain it collapses for $L=14$--$30$ onto one smooth curve, shown in Fig.~\ref{fig:f2}, whose low-frequency plateau \cite{Dymarsky,Schonle} extends to lower $\omega$ as $L$ grows. In the $S_3$ chain the root mean square at fixed $\omega$ falls as $e^{-pS}$ with $p=0.48$--$0.51$, against the predicted $1/2$.

\emph{Locality and sector blindness.}
\label{sec:blindness}
The ansatz \eqref{eq:wecharged} allows the smooth functions to depend on the anyon types of the two states, just as the non-abelian ETH allows them to depend on the multiplets of the states \cite{Murthy,JindalHosur}. However, the anyon type of the state is a global property. We therefore expect the smooth functions of local operators to be sector-blind,
\begin{equation}
  \label{eq:blind}
  O^{\mu}_\nu(\bar E)\simeq O_\nu(\bar E),\qquad
  f^{\mu\mu'}_\nu(\bar E,\omega)\simeq f_\nu(\bar E,\omega),
\end{equation}
up to corrections controlled by locality. A sector projector wraps around the full chain, so for equal-time quantities, such as the smooth diagonal function $O^\mu_\nu(\bar E)$ and the channel weights $\kappa$ of an operator at a fixed position, we expect that these corrections are exponentially small in $L$, as Section~\ref{sec:we} shows for the averages of the $\tau$ string in $W_-$ and $W_+$. We find numerically that the residual sector dependence is small at the sizes we reach, at most $1.5\times10^{-3}$ in the thermal values of Table~\ref{tab:checks}, and that the spectral functions of the five Fibonacci sectors fall on one curve, as shown in Fig.~\ref{fig:f2}. In most channels the residual dependence decreases with system size. The open $\tau$ strings of the Fibonacci chain act through their endpoints, and their matrix elements depend only weakly on the length of the string, so we expect sector blindness for them as well.

\begin{figure}[t]
\centering
\includegraphics[width=\columnwidth]{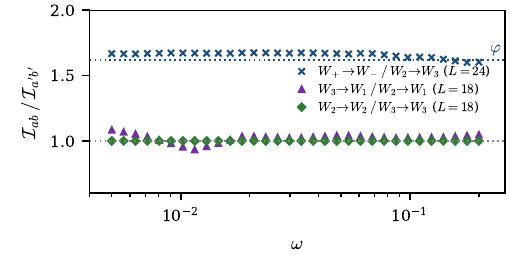}
\caption{Ratios of the spectral functions $\mathcal I_{ab}=e^{\bar S}\,\overline{|O_{mn}|^2}$ of two channels of the $\tau$ string in the Fibonacci chain. For the $(\tau,\tau)$ channels of the periodic and the twisted chain ($L=24$) sector blindness predicts the ratio of the squared CG coefficients, the golden ratio $\phigold$, at every $\omega$. The ratios that exchange the conjugate sectors $W_2$ and $W_3$ ($L=18$) are close to one, as the exact pairing of these two sectors requires.}
\label{fig:ratio}
\end{figure}

We can also test sector blindness at fixed frequency. For an operator $O$ of definite charge we define the spectral function in the channel $W_a\to W_b$ by $\mathcal I_{ab}(\omega)=e^{\bar S}\,\overline{|O_{mn}|^2}$, averaging at fixed $\bar E$ and $\omega$. At nonzero $\omega$, sector blindness predicts the same $\mathcal I_{ab}(\omega)/|C|^2$ in every allowed channel of $O$. For the $\tau$ string at $L=24$, $\mathcal I_{+-}(\omega)/\mathcal I_{23}(\omega)$ is nearly constant for $\omega\lesssim0.07$, about $3\%$ above $\phigold$ (Fig.~\ref{fig:ratio}). In the $S_3$ chain we compare $\overline{|O_{mn}|^2}(\omega)/\kappa_{a\to b}$ across channels of each local charged operator. At $L=12$ these functions agree to about $4\%$, except for the channel between the two components of the doublet $(e,\mathbf 2)$, which converges more slowly.

\begin{table}[t]
\centering
\footnotesize
\setlength{\tabcolsep}{3pt}
\begin{tabular}{l|lll}
\hline\hline
 & $S_3$ & type-III & Fibonacci \\
\hline
largest $L$ & $12$ & $22$ & $30$, twisted $28$ \\
largest block & $2.2\times10^4$ & $4.8\times10^4$ & $4.5\times10^4$ \\
$\braket{r}$ \ ($0.531$) & $0.529$--$0.534$ & $0.530$--$0.531$ & $0.530$--$0.531$ \\
$\Sigma_{\rm d}$ exponent \ ($1/2$) & $0.50$--$0.56$ & $0.46$--$0.50$ & $0.47$--$0.51$ \\
$\Sigma^2_{\rm d}/\Sigma^2_{\rm od}$ \ ($2$) & $1.94$--$2.07$ & $1.97$--$2.04$ & $1.99$--$2.16$ \\
$\Gamma_O$ \ ($\pi/2$) & $1.62$--$1.77$ & $1.57$ &$1.53$--$1.61$ \\
$\max|z|-\sqrt{2\ln N}$ & $\le1.2$ & $\le0.5$ & $\le1.3$ \\
spread of $O(\bar E)$ & $\le6\times10^{-4}$ & $\le1.3\times10^{-3}$ & $\le1.5\times10^{-3}$ \\
\hline\hline
\end{tabular}
\caption{Statistical checks at the largest sizes, with the reference values in parentheses. Ranges run over the sectors and the observables. The exponent of $\Sigma_{\rm d}$ is fitted against the entropy of the sector ($S_3$, type-III) or against $\ln D_b$ (Fibonacci). The type-III data are from the twisted space of the End Matter. The last row is the largest difference of the thermal values between sectors, for the Fibonacci chain from the open $\tau$ string at
$L=24$.}
\label{tab:checks}
\end{table}

For a local charged operator we expect the smooth diagonal term in \eqref{eq:wecharged} to be exponentially small in $L$, since the sector average involves a symmetry line wrapped around the chain. We resolve no such term above the fluctuations for the local charged operators of the $S_3$ and type-III chains. The same holds for the matrix elements of the Fibonacci defect-creation operator between matched states of $W_-$ and $W_1$. Among the charged operators we studied, only non-local ones have a smooth diagonal term of order one.

\emph{Discussion.}
\label{sec:discussion}
Leaving the components of an anyon unresolved produces apparent violations of the ETH. For example, when two charges do not commute, as in the twisted spaces of our anomalous chain, no basis diagonalizes both. Operators dressed by a symmetry line then show either two branches of diagonal elements, the form of violation reported in \cite{Fukushima}, or elements of order one between exactly degenerate states. The diagonal term of our categorical ansatz accounts for both of these, so that the fully resolved chain obeys the categorical ETH.

The Fibonacci chain shows why a non-invertible symmetry requires the full tube algebra, and not only the conserved charges of each chain. A sector of the periodic chain and a sector of the twisted chain, unrelated by ordinary symmetry, have the same spectrum and the same matrix elements of neutral operators, down to the pseudo-random part. Moreover, the smooth functions nearly agree in all five sectors, even between sectors unrelated by symmetry, as expected from locality.

It would also be interesting to test categorical ETH in the theories of~\cite{Mazac:2026bbq}.

\begin{acknowledgments}
\emph{Acknowledgments.} We thank Chuanxin Cui and Marcos Rigol for interesting discussions. This project started when MR was co-organizing the workshop ``Quantum Chaos and Holography'' at MITP Mainz, and MR thanks the institute for its hospitality and the participants for many useful discussions. KJ and MR are supported in part by NSERC Subatomic Discovery Grants. We thank the Digital Research Alliance of Canada and its Fir and Nibi clusters, on which much of the numerics was run. The work of SP is supported by the Department of Atomic Energy, Government of India, under Project Identification Number RTI-4012 and the Infosys Endowment for the study of the Quantum Structure of Spacetime. SP would also like to acknowledge his debt to the people of India for their steady support of the study of basic science.

We used Anthropic's Claude extensively to write and check the code (for example by reproducing known results and subjecting the code to sanity checks). We have used Opus 5.5 and 5.6 for editing the draft and assembling the bibliography.
\end{acknowledgments}

\paragraph*{Data availability.} The data that support the findings of this article, the code that
produces them and a technical note with the full analyses are openly available
\cite{CategoricalETHNote}.

\bibliographystyle{unsrt}
\bibliography{categorical_eth}

\begin{thebibliography}{10}

\bibitem{Deutsch}
J.~M. Deutsch.
\newblock {Quantum statistical mechanics in a closed system}.
\newblock {\em Phys.\ Rev.\ A}, 43:2046, 1991.
\newblock
  \href{https://doi.org/10.1103/PhysRevA.43.2046}{doi:10.1103/PhysRevA.43.2046}.

\bibitem{Srednicki94}
M.~Srednicki.
\newblock {Chaos and quantum thermalization}.
\newblock {\em Phys.\ Rev.\ E}, 50:888, 1994.
\newblock
  \href{https://arxiv.org/abs/cond-mat/9403051}{arXiv:cond-mat/9403051}.

\bibitem{Srednicki99}
M.~Srednicki.
\newblock {The approach to thermal equilibrium in quantized chaotic systems}.
\newblock {\em J.\ Phys.\ A}, 32:1163, 1999.
\newblock
  \href{https://arxiv.org/abs/cond-mat/9809360}{arXiv:cond-mat/9809360}.

\bibitem{DAlessio}
L.~D'Alessio, Y.~Kafri, A.~Polkovnikov, and M.~Rigol.
\newblock {From quantum chaos and eigenstate thermalization to statistical
  mechanics and thermodynamics}.
\newblock {\em Adv.\ Phys.}, 65:239, 2016.
\newblock \href{https://arxiv.org/abs/1509.06411}{arXiv:1509.06411}.

\bibitem{MondainiRigol}
R.~Mondaini and M.~Rigol.
\newblock {Eigenstate thermalization in the two-dimensional transverse field
  Ising model. II. Off-diagonal matrix elements of observables}.
\newblock {\em Phys.\ Rev.\ E}, 96:012157, 2017.
\newblock \href{https://arxiv.org/abs/1705.08058}{arXiv:1705.08058}.

\bibitem{ODea}
N.~O'Dea.
\newblock {Level statistics detect generalized symmetries}.
\newblock \href{https://arxiv.org/abs/2406.03983}{arXiv:2406.03983}.

\bibitem{LeBlondRigol}
T.~LeBlond and M.~Rigol.
\newblock {Eigenstate thermalization for observables that break Hamiltonian
  symmetries and its counterpart in interacting integrable systems}.
\newblock {\em Phys.\ Rev.\ E}, 102:062113, 2020.
\newblock \href{https://arxiv.org/abs/2008.01085}{arXiv:2008.01085}.

\bibitem{Murthy}
C.~Murthy, A.~Babakhani, F.~Iniguez, M.~Srednicki, and N.~Yunger Halpern.
\newblock {Non-Abelian eigenstate thermalization hypothesis}.
\newblock {\em Phys.\ Rev.\ Lett.}, 130:140402, 2023.
\newblock \href{https://arxiv.org/abs/2206.05310}{arXiv:2206.05310}.

\bibitem{Lasek}
A.~Lasek et~al.
\newblock {Numerical evidence for the non-Abelian eigenstate thermalization
  hypothesis}.
\newblock {\em Phys.\ Rev.\ E}, 113:054140, 2026.
\newblock \href{https://arxiv.org/abs/2412.07838}{arXiv:2412.07838}.

\bibitem{PatilRigol}
R.~Patil and M.~Rigol.
\newblock {Eigenstate thermalization in spin-1/2 systems with SU(2) symmetry}.
\newblock {\em Phys.\ Rev.\ B}, 111:205126, 2025.
\newblock \href{https://arxiv.org/abs/2503.01846}{arXiv:2503.01846}.

\bibitem{Noh}
J.~D. Noh.
\newblock {Eigenstate thermalization hypothesis in two-dimensional XXZ model
  with or without SU(2) symmetry}.
\newblock {\em Phys.\ Rev.\ E}, 107:014130, 2023.
\newblock \href{https://arxiv.org/abs/2210.14589}{arXiv:2210.14589}.

\bibitem{JindalHosur}
S.~Jindal and P.~Hosur.
\newblock {Eigenstate chaos in the presence of non-Abelian symmetries}.
\newblock \href{https://arxiv.org/abs/2605.30798}{arXiv:2605.30798}.

\bibitem{Majidy}
S.~Majidy, W.~F.~Braasch Jr., A.~Lasek, T.~Upadhyaya, A.~Kalev, and N.~Yunger
  Halpern.
\newblock {Noncommuting conserved charges in quantum thermodynamics and
  beyond}.
\newblock {\em Nat.\ Rev.\ Phys.}, 5:689, 2023.
\newblock \href{https://arxiv.org/abs/2306.00054}{arXiv:2306.00054}.

\bibitem{Feiguin}
A.~Feiguin, S.~Trebst, A.~W.~W. Ludwig, M.~Troyer, A.~Kitaev, Z.~Wang, and
  M.~H. Freedman.
\newblock {Interacting anyons in topological quantum liquids: The golden
  chain}.
\newblock {\em Phys.\ Rev.\ Lett.}, 98:160409, 2007.
\newblock
  \href{https://arxiv.org/abs/cond-mat/0612341}{arXiv:cond-mat/0612341}.

\bibitem{BuicanGromov}
M.~Buican and A.~Gromov.
\newblock {Anyonic chains, topological defects, and conformal field theory}.
\newblock {\em Commun.\ Math.\ Phys.}, 356:1017, 2017.
\newblock \href{https://arxiv.org/abs/1701.02800}{arXiv:1701.02800}.

\bibitem{AMF}
D.~Aasen, R.~S.~K. Mong, and P.~Fendley.
\newblock {Topological defects on the lattice I: The Ising model}.
\newblock {\em J.\ Phys.\ A}, 49:354001, 2016.
\newblock \href{https://arxiv.org/abs/1601.07185}{arXiv:1601.07185}.

\bibitem{Else:2014anomalous}
Dominic~V. Else and Chetan Nayak.
\newblock Classifying symmetry-protected topological phases through the
  anomalous action of the symmetry on the edge.
\newblock {\em Phys. Rev. B}, 90:235137, 2014.
\newblock \href{https://arxiv.org/abs/1409.5436}{arXiv:1409.5436}.

\bibitem{Lin:2019anomalies}
Ying-Hsuan Lin and Shu-Heng Shao.
\newblock Anomalies and bounds on charged operators.
\newblock {\em Phys. Rev. D}, 100:025013, 2019.
\newblock \href{https://arxiv.org/abs/1904.04833}{arXiv:1904.04833}.

\bibitem{SchaferNamekiICTP}
S.~Sch{\"a}fer-Nameki.
\newblock {ICTP Lectures on (Non-)Invertible Generalized Symmetries}, 2023.
\newblock \href{https://arxiv.org/abs/2305.18296}{arXiv:2305.18296}.

\bibitem{ShaoTASI}
S.-H. Shao.
\newblock {What's Done Cannot Be Undone: TASI Lectures on Non-Invertible
  Symmetries}, 2023.
\newblock \href{https://arxiv.org/abs/2308.00747}{arXiv:2308.00747}.

\bibitem{BhardwajLectures}
L.~Bhardwaj, L.~E. Bottini, L.~Fraser-Taliente, L.~Gladden, D.~S.~W. Gould,
  A.~Platschorre, and H.~Tillim.
\newblock {Lectures on Generalized Symmetries}, 2023.
\newblock \href{https://arxiv.org/abs/2307.07547}{arXiv:2307.07547}.

\bibitem{Etingof:2002vpd}
P.~Etingof, D.~Nikshych, and V.~Ostrik.
\newblock {On fusion categories}.
\newblock {\em Ann.\ of Math.}, 162:581--642, 2005.
\newblock \href{https://arxiv.org/abs/math/0203060}{arXiv:math/0203060}.

\bibitem{CategoricalETHSupplement}
{See Supplemental Material at [URL will be inserted by publisher] for the proof
  of the categorical Wigner--Eckart theorem, the construction of symmetry
  sectors and charged operators, and numerical tests of the categorical ETH in
  the $S_3$ and Fibonacci chains}.

\bibitem{Muger:2003quantumdouble}
M.~M{\"u}ger.
\newblock {From subfactors to categories and topology II: The quantum double of
  tensor categories and subfactors}.
\newblock {\em J.\ Pure Appl.\ Algebra}, 180:159--219, 2003.
\newblock \href{https://arxiv.org/abs/math/0111205}{arXiv:math/0111205}.

\bibitem{Lin:2022asymptotic}
Y.-H. Lin, M.~Okada, S.~Seifnashri, and Y.~Tachikawa.
\newblock {Asymptotic density of states in 2d CFTs with non-invertible
  symmetries}.
\newblock {\em JHEP}, 03:094, 2023.
\newblock \href{https://arxiv.org/abs/2208.05495}{arXiv:2208.05495}.

\bibitem{CuiJensenPalRozali}
C.~Cui, K.~Jensen, S.~Pal, and M.~Rozali.
\newblock {Categorical RMT}, 2026.
\newblock \href{https://arxiv.org/abs/2611.13093}{arXiv:2611.13093}.

\bibitem{BLV}
J.~C. Bridgeman, L.~Lootens, and F.~Verstraete.
\newblock {Invertible bimodule categories and generalized Schur orthogonality}.
\newblock {\em Commun.\ Math.\ Phys.}, 402:2691, 2023.
\newblock \href{https://arxiv.org/abs/2211.01947}{arXiv:2211.01947}.

\bibitem{Kitaev:2006anyons}
A.~Kitaev.
\newblock {Anyons in an exactly solved model and beyond}.
\newblock {\em Annals Phys.}, 321:2, 2006.
\newblock
  \href{https://arxiv.org/abs/cond-mat/0506438}{arXiv:cond-mat/0506438}.

\bibitem{deWildPropitius:1995}
Mark de~Wild~Propitius.
\newblock {\em Topological interactions in broken gauge theories}.
\newblock PhD thesis, University of Amsterdam, 1995.
\newblock \href{https://arxiv.org/abs/hep-th/9511195}{arXiv:hep-th/9511195}.

\bibitem{Goff:2006twisted}
Christopher Goff, Geoffrey Mason, and Siu-Hung Ng.
\newblock On the gauge equivalence of twisted quantum doubles of elementary
  abelian and extra-special 2-groups.
\newblock {\em J. Algebra}, 312:849--875, 2007.
\newblock \href{https://arxiv.org/abs/math/0603191}{arXiv:math/0603191}.

\bibitem{Belletete}
J.~Bellet\^ete, A.~M. Gainutdinov, J.~L. Jacobsen, H.~Saleur, and T.~S.
  Tavares.
\newblock {Topological defects in periodic RSOS models and anyonic chains}.
\newblock \href{https://arxiv.org/abs/2003.11293}{arXiv:2003.11293}.

\bibitem{Sinha}
M.~Sinha, T.~S. Tavares, A.~Roy, and H.~Saleur.
\newblock {Integrability and lattice discretizations of all topological defect
  lines in minimal CFTs}.
\newblock {\em Nucl.\ Phys.\ B}, 1023:117308, 2026.
\newblock \href{https://arxiv.org/abs/2509.04257}{arXiv:2509.04257}.

\bibitem{FerragattaVanRees}
M.~Ferragatta and B.~C. van Rees.
\newblock {On the $(\mathrm{Fib} \boxtimes \mathrm{Fib}) \rtimes S_2$ fusion
  category}.
\newblock {\em JHEP}, 06:174, 2026.
\newblock \href{https://arxiv.org/abs/2602.06117}{arXiv:2602.06117}.

\bibitem{LDV}
L.~Lootens, C.~Delcamp, and F.~Verstraete.
\newblock {Dualities in one-dimensional quantum lattice models: topological
  sectors}.
\newblock {\em PRX Quantum}, 5:010338, 2024.
\newblock \href{https://arxiv.org/abs/2211.03777}{arXiv:2211.03777}.

\bibitem{Beugeling1}
W.~Beugeling, R.~Moessner, and M.~Haque.
\newblock {Finite-size scaling of eigenstate thermalization}.
\newblock {\em Phys.\ Rev.\ E}, 89:042112, 2014.
\newblock \href{https://arxiv.org/abs/1308.2862}{arXiv:1308.2862}.

\bibitem{Beugeling2}
W.~Beugeling, R.~Moessner, and M.~Haque.
\newblock {Off-diagonal matrix elements of local operators in many-body quantum
  systems}.
\newblock {\em Phys.\ Rev.\ E}, 91:012144, 2015.
\newblock \href{https://arxiv.org/abs/1407.2043}{arXiv:1407.2043}.

\bibitem{KimIkedaHuse}
H.~Kim, T.~N. Ikeda, and D.~A. Huse.
\newblock {Testing whether all eigenstates obey the eigenstate thermalization
  hypothesis}.
\newblock {\em Phys.\ Rev.\ E}, 90:052105, 2014.
\newblock \href{https://arxiv.org/abs/1408.0535}{arXiv:1408.0535}.

\bibitem{LeBlond}
T.~LeBlond, K.~Mallayya, L.~Vidmar, and M.~Rigol.
\newblock {Entanglement and matrix elements of observables in interacting
  integrable systems}.
\newblock {\em Phys.\ Rev.\ E}, 100:062134, 2019.
\newblock \href{https://arxiv.org/abs/1909.09654}{arXiv:1909.09654}.

\bibitem{OganesyanHuse}
V.~Oganesyan and D.~A. Huse.
\newblock {Localization of interacting fermions at high temperature}.
\newblock {\em Phys.\ Rev.\ B}, 75:155111, 2007.
\newblock
  \href{https://arxiv.org/abs/cond-mat/0610854}{arXiv:cond-mat/0610854}.

\bibitem{AtasBogomolnyGiraudRoux}
Y.~Y. Atas, E.~Bogomolny, O.~Giraud, and G.~Roux.
\newblock {Distribution of the Ratio of Consecutive Level Spacings in Random
  Matrix Ensembles}.
\newblock {\em Phys.\ Rev.\ Lett.}, 110:084101, 2013.
\newblock \href{https://arxiv.org/abs/1212.5611}{arXiv:1212.5611}.

\bibitem{Alba}
V.~Alba.
\newblock {Eigenstate thermalization hypothesis and integrability in quantum
  spin chains}.
\newblock {\em Phys.\ Rev.\ B}, 91:155123, 2015.
\newblock \href{https://arxiv.org/abs/1409.6096}{arXiv:1409.6096}.

\bibitem{Dymarsky}
A.~Dymarsky.
\newblock {Bound on eigenstate thermalization from transport}.
\newblock {\em Phys.\ Rev.\ Lett.}, 128:190601, 2022.
\newblock \href{https://arxiv.org/abs/1804.08626}{arXiv:1804.08626}.

\bibitem{Schonle}
C.~Sch\"onle, D.~Jansen, F.~Heidrich-Meisner, and L.~Vidmar.
\newblock {Eigenstate thermalization hypothesis through the lens of
  autocorrelation functions}.
\newblock {\em Phys.\ Rev.\ B}, 103:235137, 2021.
\newblock \href{https://arxiv.org/abs/2011.13958}{arXiv:2011.13958}.

\bibitem{Fukushima}
O.~Fukushima and R.~Hamazaki.
\newblock {Violation of eigenstate thermalization hypothesis in quantum field
  theories with higher-form symmetry}.
\newblock {\em Phys.\ Rev.\ Lett.}, 131:131602, 2023.
\newblock \href{https://arxiv.org/abs/2305.04984}{arXiv:2305.04984}.

\bibitem{Mazac:2026bbq}
D.~Maz{\'a}{\v{c}} and Z.~Zheng.
\newblock {1d bootstrap is all you need}, 2026.
\newblock \href{https://arxiv.org/abs/2612.41365}{arXiv:2612.41365}.

\bibitem{CategoricalETHNote}
K.~Jensen, S.~Pal, and M.~Rozali.
\newblock {Categorical eigenstate thermalization: technical note, code and
  data}.
\newblock \url{https://github.com/mrozali/categorical-eth/releases/tag/v1.0.0},
  2026.
\newblock Version 1.0.0, archived on Zenodo (DOI to be added).

\bibitem{Seifnashri:2024cluster}
Sahand Seifnashri and Shu-Heng Shao.
\newblock Cluster state as a noninvertible symmetry-protected topological
  phase.
\newblock {\em Phys. Rev. Lett.}, 133:116601, 2024.
\newblock \href{https://arxiv.org/abs/2404.01369}{arXiv:2404.01369}.

\bibitem{Wang:2014bosonic}
Juven~C. Wang, Luiz~H. Santos, and Xiao-Gang Wen.
\newblock Bosonic anomalies, induced fractional quantum numbers and degenerate
  zero modes: the anomalous edge physics of symmetry-protected topological
  states.
\newblock {\em Phys. Rev. B}, 91:195134, 2015.
\newblock \href{https://arxiv.org/abs/1403.5256}{arXiv:1403.5256}.

\bibitem{Onoda}
S.~Onoda, O.~Fukushima, R.~Hamazaki, and O.~Morikawa.
\newblock {Eigenstate thermalization hypothesis with projective
  representation}.
\newblock {\em JHEP}, 06:138, 2026.
\newblock \href{https://arxiv.org/abs/2509.01931}{arXiv:2509.01931}.

\bibitem{Tachikawa:2017gauging}
Yuji Tachikawa.
\newblock On gauging finite subgroups.
\newblock {\em SciPost Phys.}, 8:015, 2020.
\newblock \href{https://arxiv.org/abs/1712.09542}{arXiv:1712.09542}.

\bibitem{Li:2024noninvertible}
Yabo Li and Mikhail Litvinov.
\newblock Non-invertible {SPT}, gauging and symmetry fractionalization, 2024.
\newblock \href{https://arxiv.org/abs/2405.15951}{arXiv:2405.15951}.

\bibitem{Mozrzymas:2005}
M.~Mozrzymas.
\newblock {Wigner--Eckart theorem for tensor operators of Hopf algebras}.
\newblock {\em Int.\ J.\ Geom.\ Meth.\ Mod.\ Phys.}, 2:393--408, 2005.
\newblock \href{https://arxiv.org/abs/math-ph/0404019}{arXiv:math-ph/0404019}.

\bibitem{Fukushima:2024projective}
Osamu Fukushima.
\newblock Remarks on effects of projective phase on eigenstate thermalization
  hypothesis.
\newblock {\em PTEP}, 2024:043B03, 2024.
\newblock \href{https://arxiv.org/abs/2310.11425}{arXiv:2310.11425}.

\bibitem{IkhlefJacobsenSaleur}
Y.~Ikhlef, J.~L. Jacobsen, and H.~Saleur.
\newblock {The $Z_2$ staggered vertex model and its applications}.
\newblock {\em J.\ Phys.\ A}, 43:225201, 2010.
\newblock \href{https://arxiv.org/abs/0911.3003}{arXiv:0911.3003}.

\end{thebibliography}

\section*{End Matter}

\section{The $\Z_2^3$ type-III chain}
\label{sec:typeIII}
In the periodic chain the three $\Z_2$ charges commute. In a twisted chain the anomaly makes two of them anticommute. Observables dressed by these charges then appear to violate the ETH, and no choice of basis removes the apparent violation for both simultaneously.

\subsection{The model and its symmetry}
\label{sec:typeIII:model}

Consider a periodic chain of $L$ qubits, with $L$ even, and Pauli operators $X_j$, $Z_j$ on each site $j$. The symmetry is generated by three commuting $\Z_2$ involutions,
\begin{equation}
  \label{eq:generators}
  \begin{gathered}
  \etao=\prod_{j\ \mathrm{odd}} X_j,\qquad
  \etae=\prod_{j\ \mathrm{even}} X_j,\\
  \etac=\prod_{j=1}^{L}\CZ_{j,j+1},
  \end{gathered}
\end{equation}
where $\CZ_{j,j+1}=\tfrac12(1+Z_j+Z_{j+1}-Z_jZ_{j+1})$ is the controlled-$Z$ gate. The first two are on-site and the third is not, since $\etac X_j\etac=Z_{j-1}X_jZ_{j+1}$. The symmetry carries the type-III anomaly \cite{Else:2014anomalous}, and the realization \eqref{eq:generators} is identified in \cite{Seifnashri:2024cluster}. We take the Hamiltonian
\begin{equation}
  \label{eq:HtypeIII}
  \begin{split}
  H=\sum_{j=1}^{L}\Big[\,&h\big(X_j+Z_{j-1}X_jZ_{j+1}\big)+J\,Z_jZ_{j+2}\\
  &+K\big(X_jX_{j+2}+Z_{j-1}X_jX_{j+2}Z_{j+3}\big)\Big],
  \end{split}
\end{equation}
with $h=J=1$ and $K=\tfrac12$. Translations by an even number of sites commute with the symmetry, while the translation $T$ by one site exchanges $\etao$ and $\etae$. Since $H$ is real and reflection symmetric, we expect GOE statistics at fixed momentum once the remaining symmetries are resolved.
\paragraph{The twisted space.}
\label{sec:typeIII:tube}
The lattice signature of the anomaly is that in a space twisted by any one generator the other two anticommute \cite{Lin:2019anomalies,Wang:2014bosonic}. We discuss the $\etae$-twisted space, with an $\etae$ defect on the link between sites $L$ and $1$. Its Hamiltonian $\Htwe$ is \eqref{eq:HtypeIII} with the boundary condition $X_{j+L}=X_j$, $Z_{j+L}=(-1)^{j+1}Z_j$. It commutes with $\etao$, with $\etae$, and with the $\CZ$ product dressed at the defect, $\etactw=\etac\,Z_1$. These charges obey
\begin{equation}
  \label{eq:anticomm}
  \{\etactw,\etao\}=0,\qquad [\etactw,\etae]=[\etao,\etae]=0 .
\end{equation}

Here $\etae$ is central, with eigenvalue $\epsilon=\pm1$, and the anticommuting pair makes every level a doublet. Each of the seven twisted spaces carries two irreducible representations of dimension two, one for each eigenvalue of its twist. These are the $14$ anyons of quantum dimension $2$. Together with the eight charge sectors of the periodic chain, where the generators commute, they are the $22$ anyons of the quantum double $D(\Dfour)$\footnote{We write $\Dfour$ for the dihedral group of order eight, following \cite{deWildPropitius:1995}. Much of the recent literature, including \cite{Seifnashri:2024cluster}, writes $D_8$.}.

The twisted translation $\tilde T=X_2T^2$ and the reflection about site~$1$ commute with $\Htwe$ and with all three charges. Since $\tilde T^{L/2}=\etae$, the topological spin $\epsilon$ of the doublet appears as the fractional part of the momentum. We resolve the momentum $k$ and, at $k=0$ and $\pi$, the reflection parity. Exact diagonalization at $L=12$ to $22$ confirms that every level of a block of fixed $\epsilon$, $k$ and parity is an exact doublet.
\subsection{The categorical ETH in the twisted space}
\label{sec:typeIII:eth}

At fixed $\epsilon$ the charges $\etao$ and $\etactw$ generate the algebra of $2\times2$ matrices. The twisted Hilbert space therefore factorizes into a doublet $V_\epsilon\cong\mathbb{C}^2$, on which the charges act, times a multiplicity space $\Mc_\epsilon$ of dimension $2^{L-2}$, on which the Hamiltonian acts. This is one term $V_\mu\otimes\Mc_\mu$ of \eqref{eq:bimodule}, with the components $W^\mu_{y,s}$ for $y=\etae$ and $s=\pm$. We call a choice of basis for the doublet a frame, and in the $\etao$ frame $\etao$ is diagonal,
\begin{equation}
  \label{eq:VM}
  \etao=\sigma_z\otimes1,\qquad \etactw=\sigma_x\otimes1,\qquad \Htwe=1\otimes h_\epsilon.
\end{equation}
The basis states are $\ket{\sigma,n}=\ket{\sigma}\otimes\ket{n}$, with $\sigma=\pm$ the eigenvalue of $\etao$ and $\ket n$ an eigenstate of $h_\epsilon$. The intertwiner $\etactw$ maps $\ket{+,n}$ to its exactly degenerate partner $\ket{-,n}$ in the other component. An operator of definite charge under $\etao$ and $\etactw$, and even under $\etae$, is a Pauli matrix on $V_\epsilon$ times a reduced operator on $\Mc_\epsilon$,
\begin{equation}
  \label{eq:WEtypeIII}
  O=\sigma_a\otimes O_{\Mc},\qquad \sigma_a\in\{1,\sigma_x,\sigma_y,\sigma_z\}.
\end{equation}
This is the Wigner-Eckart form \eqref{eq:wepure}. The entries of $\sigma_a$ are the CG coefficients, and the matrix elements of $O_{\Mc}$ are the reduced matrix elements. The ansatz \eqref{eq:wecharged} becomes the ordinary ETH for $O_{\Mc}$,
\begin{equation}
  \label{eq:ethtypeIII}
  (O_{\Mc})_{nm}=O(\bar E)\,\delta_{mn}+e^{-S_\epsilon(\bar E)/2}\,f(\bar E,\omega)\,R_{nm},
\end{equation}
where $S_\epsilon$ is the entropy of $\Mc_\epsilon$.
\begin{figure}[t]
\centering
\includegraphics[width=\columnwidth]{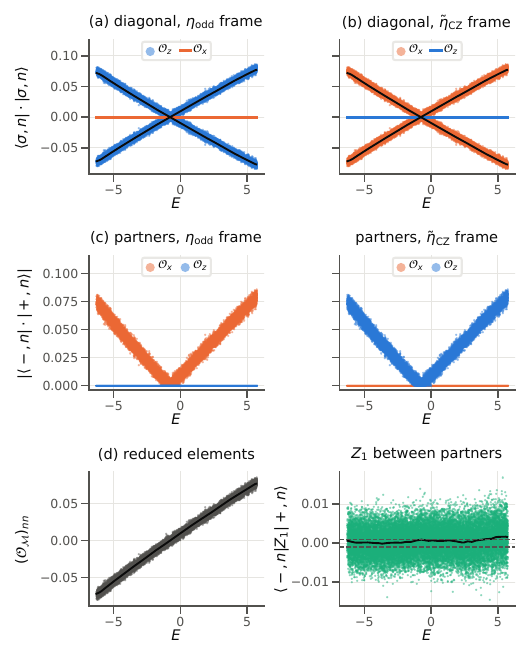}
\caption{Dressed observables in the $\etae$-twisted space, for $\On=Z_jZ_{j+2}$ with $j$ odd, at $\epsilon=+1$, $L=22$, $k=0$ and even parity, in the central half of the spectrum. (a)~In the $\etao$ frame $\On_z$ has two branches $\pm\On(\bar E)$ and $\On_x$ has no diagonal elements. (b)~The $\etactw$ frame exchanges the roles. (c)~In each frame the observable without diagonal elements has elements of order one between degenerate partners (partner matrix elements), equal in magnitude to the diagonal elements of the reduced operator. (d)~Left, the diagonal reduced matrix elements $(\On_{\Mc})_{nn}$ and their running mean, an estimate of $\On(\bar E)$. Right, the matrix elements $\langle -,n|Z_1|+,n\rangle$ between degenerate
partners and their running average, with the scale $\pm2^{1-L/2}$ dashed.}
\label{fig:frameswap}
\end{figure}

The matrix elements of $O$ depend on the frame, while those of $O_{\Mc}$ do not. In the $\etao$ frame an operator with $\sigma_a=\sigma_z$ has two branches $\pm O(\bar E)$ of diagonal elements, one for each component. It anticommutes with $\etactw$, so it is charged, and it can have diagonal elements only because the symmetry is anomalous. An operator with $\sigma_a=\sigma_x$ has no diagonal elements, but its \emph{partner matrix elements} $\braket{-,n|O|+,n}$, between the two degenerate states, equal $(O_{\Mc})_{nn}$, and they look like off-diagonal elements at $\omega=0$. In the $\etactw$ frame the two operators exchange roles, so no frame puts both in the standard form of the ETH. When $O(\bar E)$ is of order one, these are the two apparent violations referred to in the Discussion. The diagonal term of \eqref{eq:wecharged} accounts for both, since it carries $\delta_{\mu\mu'}$ but no Kronecker delta in the components.

We test this with the dressed observables $\On_z=\etao\,\On=\sigma_z\otimes\On_{\Mc}$ and $\On_x=\etactw\,\On=\sigma_x\otimes\On_{\Mc}$, where $\On=1\otimes\On_{\Mc}$ is a neutral local operator such as $Z_jZ_{j+2}$. The observables are non-local, since $\etao$ and $\etactw$ act on the whole chain, but the reduced operator that they share is local, and its smooth part is the thermal value of $\On$, of order one. Fig.~\ref{fig:frameswap} shows their matrix elements in the two frames, and the single smooth function behind them. For $\On=Z_jZ_{j+2}$ with $j$ odd the fluctuations of the diagonal reduced matrix elements fall as $(\dim\Mc_\epsilon)^{-0.48}$ over $L=14$ to $22$. At $L=22$ the ratio of diagonal to off-diagonal variance is $2.00$ and the kurtosis of the off-diagonal elements is $3.01$, against the GOE values $2$ and $3$. Table~\ref{tab:checks} lists the other checks.

A local charged operator behaves differently. We have $Z_1=\etactw\,\etac=\sigma_x\otimes(\etac)_{\Mc}$, so $Z_1$ is local but its reduced operator, the product of $\CZ$ gates over the whole chain, is not. The diagonal of $(\etac)_{\Mc}$ averages exactly to $2^{1-L/2}=(\dim\Mc_\epsilon)^{-1/2}$ over $\Mc_\epsilon$. This is $e^{-S_\epsilon/2}$ at infinite temperature, the size of the fluctuations, and Fig.~\ref{fig:frameswap}(d) shows that the running mean stays below the fluctuations in the central half of the spectrum. This is consistent with an exponentially small smooth part, as we expect from locality, and $Z_1$ thermalizes as an ordinary charged operator does.

The type-III chain realizes the ETH with projective representations of Ref.~\cite{Onoda}, but for an internal symmetry. Its authors conjecture that the smooth diagonal function of the reduced operator vanishes as $L\to\infty$ for every local charged operator, and our $Z_1$ is consistent with this.

\subsection{The doublet in three dual chains}
\label{sec:typeIII:D4}
The anomaly is trivial on the subgroups generated by one or two of the three generators, so these can be gauged. Every chain obtained in this way has the same $22$ anyons, since $D^{\omega}(\Z_2^3)\cong D(\Dfour)$ \cite{deWildPropitius:1995,Goff:2006twisted}. We follow the $\epsilon=+1$ doublet into two of them.
\begin{itemize}

\item Gauging $\etao$, a Kramers-Wannier transformation on the odd sublattice, gives a chain with an ordinary $\Dfour$ symmetry without an anomaly \cite{Tachikawa:2017gauging,Li:2024noninvertible}. It turns the anomalous $\Z_2^3$ symmetry into the non-abelian group $\Dfour$, and the $\etao$ charge of a state into a twist by the center of $\Dfour$. The two components of the doublet therefore lie in two twisted chains whose twists are conjugate in $\Dfour$, and the image of $\etac$ maps one onto the other, as a symmetry implementing unitary operator does in the $S_3$ chain.
\item Gauging both flips with discrete torsion, the Kennedy-Tasaki transformation, gives a chain with the non-invertible $\mathrm{Rep}(\Dfour)$ symmetry of the cluster chain \cite{Seifnashri:2024cluster,Li:2024noninvertible}. One component now lies in the periodic chain and the other in a chain twisted by an invertible line. The non-invertible line that $\etac$ becomes relates them, as the $\tau$ line does in the Fibonacci chain.
\end{itemize}

The degeneracy of the type-III chain and the two isospectralities are thus one irreducible representation of the tube algebra, seen in three chains related by gauging. The three chains share their spectra and reduced matrix elements in corresponding sectors, so the ansatz for the type-III chain follows from that for the $\Dfour$ chain.
\clearpage
\onecolumngrid
\begin{center}
\textbf{\large Supplemental Material for ``Categorical eigenstate thermalization''}\\[4pt]
Kristan Jensen, Sridip Pal, and Moshe Rozali
\end{center}
\vspace{6pt}

\setcounter{section}{0}
\setcounter{equation}{0}
\setcounter{figure}{0}
\setcounter{table}{0}
\setcounter{footnote}{0}
\renewcommand{\thesection}{S\arabic{section}}
\renewcommand{\thesubsection}{\thesection.\arabic{subsection}}
\renewcommand{\thesubsubsection}{\thesubsection.\arabic{subsubsection}}
\makeatletter
\renewcommand{\p@subsection}{}
\renewcommand{\p@subsubsection}{}
\makeatother
\renewcommand{\theequation}{S\arabic{equation}}
\renewcommand{\thefigure}{S\arabic{figure}}
\renewcommand{\thetable}{S\arabic{table}}

\FloatBarrier

\FloatBarrier
\section{The categorical Wigner-Eckart theorem}
\label{sec:wetheorem}

In this Section we state and prove the theorem behind eq.~\eqref{eq:wepure}, for sectors that may lie in different twisted Hilbert spaces, and we give a procedure for computing the CG coefficients. The proof is that of the ordinary theorem, with the tube algebra in place of the group. It uses three structures, and any algebra with them has a Wigner-Eckart theorem with the same proof: 
\begin{enumerate}
    \item An algebra that acts semisimply on the Hilbert space.
    \item A rule by which it acts on a charge and a state together.
    \item Schur's lemma, which leaves one independent reduced matrix element for each copy of the final representation in the fusion of the charge with the initial representation.
\end{enumerate} 
For the tube algebra they are the subjects of the paragraphs on the states, on the tube algebra action, and on intertwiners and coupled states below. We begin with a review of fusion categories and of the construction of the tube algebra.

\paragraph{Fusion categories.} The finite symmetries of a 1+1-dimensional system, invertible or not, are described by a unitary fusion category $\mathcal C$ \cite{SchaferNamekiICTP,ShaoTASI,BhardwajLectures}. Its objects are topological lines, which we call symmetry lines, and a line is simple if it is not a sum of others. Two parallel lines fuse, $x\otimes y=\bigoplus_zN^z_{xy}\,z$, and lines meet at topological junctions. For simple lines $x,y,z$, the junctions at which $x$ and $y$ fuse to $z$ form a vector space $\mathrm{Hom}_{\mathcal C}(x\otimes y,z)$ of dimension $N^z_{xy}$. More generally, $\mathrm{Hom}_{\mathcal C}(A,B)$ denotes the space of morphisms from $A$ to $B$. The $F$-symbols relate the two orders in which three lines can fuse. For a finite group $G$ the simple lines are the group elements, which fuse by group multiplication, and the $F$-symbols are phases $\omega(g,h,k)$. They form a three-cocycle, whose class in $H^3(G,U(1))$ is the 't~Hooft anomaly. Each simple line has a quantum dimension $d_x$, with $d_xd_y=\sum_zN^z_{xy}\,d_z$, which is one for an invertible line and larger than one for a non-invertible line.

\paragraph{The tube algebra.} Inserting a simple line $x$ along the time direction defines the twisted Hilbert space $\mathcal H_x$. A simple line $a$ wrapped on the spatial circle at fixed time defines an operator on the untwisted space $\mathcal H_{\mathbf 1}$, and these operators obey the fusion rules of $\mathcal C$. On a twisted space the wrapped line must cross the defect $x$, so an operator also needs a choice of topological junction. The general such operator, a ``lasso'' \cite{FerragattaVanRees}, is a line $a$ wound once around the circle that meets the incoming defect $x$ and the outgoing defect $y$ at a junction $\alpha\in\mathrm{Hom}_{\mathcal C}(a\otimes x,\,y\otimes a)$. It maps $\mathcal H_x$ to $\mathcal H_y$. By $F$-moves, any network of topological lines on the cylinder between two times reduces to a linear combination of lassos. The lassos with $y=x$ therefore give every symmetry operator acting within $\mathcal H_x$, and those with $y\neq x$ give every topological map between twisted spaces. Together they span the tube algebra
\begin{equation}
  \label{eq:tubealgebra}
  \mathrm{Tube}(\mathcal C)=\bigoplus_{x,y,a}\mathrm{Hom}_{\mathcal C}(a\otimes x,\,y\otimes a)\,.
\end{equation}
Its elements multiply by stacking the cylinders. The tube algebra contains the fusion ring as the subalgebra $x=y=\mathbf 1$ and is strictly larger for any nontrivial $\mathcal C$. The projectors onto its irreducible representations are the minimal central idempotents, constructed for example in \cite{FerragattaVanRees}. In the main text an intertwiner is an element of the tube algebra that maps one component of an anyon to another and intertwines their Hamiltonians. In the proof below the Clebsch--Gordan maps intertwine the action of the tube algebra on the fused representation with its action on the final representation, as in \eqref{eq:weintertwiner}.

\paragraph{States.} For unitary $\mathcal C$ the tube algebra is a finite-dimensional $C^*$-algebra, hence semisimple. Its irreducible representations $V_\mu$ are labeled by the anyons $\mu$ of the Drinfeld center $Z(\mathcal C)$, and with the fusion product below they form a fusion category equivalent to $Z(\mathcal C)$ \cite{Muger:2003quantumdouble,Lin:2022asymptotic}. The total Hilbert space $\mathcal H_{\rm tot}=\bigoplus_x\mathcal H_x$ decomposes as the bimodule of eq.~\eqref{eq:bimodule}, where the tube algebra acts on $V_\mu$ and the Hamiltonian acts on $\Mc_\mu$. A representation $V_\mu$ can be spread over several twisted spaces, and the projectors $p_y$ split it into components, $V_\mu=\bigoplus_y V^y_\mu$ with $V^y_\mu=p_yV_\mu$. Here $\dim V^y_\mu$ is the number of times the line $y$ appears in $\mu$ regarded as a line of $\mathcal C$. We choose orthonormal bases $\ket{\mu;y\,s}$ of $V^y_\mu$, with $s=1,\dots,\dim V^y_\mu$, and $\ket{m}$ of $\Mc_\mu$.

The pair $(y,s)$ is the component index, the analog of the index of an ordinary multiplet. We write it as
the bold multi-index $\bs=(y,s)$, labeling a component of the tube algebra representation. The line $y\in\bs$
records which twisted space this component lies in. We can have examples where all components lie in
different twisted Hilbert spaces ($y=\mathbf 1,\tau$ and $s=1$ in the Fibonacci chain), and cases where all
components lie in the same Hilbert space ($y=e$ and $s=1,2$ for the $S_3$ chain) and any case in between.
With this notation,
\begin{equation}
  \label{eq:westates}
  \ket{\mu;\bs;m}=\ket{\mu;\bs}\otimes\ket{m}\in\mathcal H_y
\end{equation}
form an orthonormal basis of $\mathcal H_{\rm tot}$. A lasso acts as
\begin{equation}
  \label{eq:welasso}
  \mathcal L\ket{\mu;\bs;m}=\sum_{\bs'}D^\mu_{\bs'\bs}(\mathcal L)\ket{\mu;\bs';m},
\end{equation}
where $D^\mu_{\bs'\bs}(\mathcal L)$ vanishes unless $\mathcal L$ maps $\mathcal H_y$ to $\mathcal H_{y'}$. A
Hamiltonian that commutes with every lasso therefore acts on $m$ alone, with energies $E^\mu_m$ that do
not depend on $\bs$, so the components of one anyon are exactly isospectral even when they lie in
different twisted spaces. A sector $W^\mu_y$ of the main text is the set of states $\ket{\mu;\bs;m}$ with fixed $(\mu,\bs)$,
$\bs=(y,s)$, with the bases of the $V^y_\mu$ chosen to diagonalize the commuting charges. In the Fibonacci chain only $(\tau,\tau)$ has two components, $W_-$ in the periodic chain and
$W_1$ in the twisted chain, and they share the index $m$.

\paragraph{Tube algebra action.} Two tube algebra representations $V_\nu$ and $V_\mu$ fuse into a
representation $V_\nu\circledast V_\mu$ with the basis $\ket{\alpha;\nu\,\bi;\mu\,\bs}$,
$\alpha=1,\dots,N^z_{xy}$, one vector for each component $\bi=(x,i)$ of the charge, each component
$\bs=(y,s)$ of the state and each junction $\alpha\in\mathrm{Hom}_{\mathcal C}(z,x\otimes y)$, at which the
line $x$ of the charge meets the line $y$ of the state and continues as $z$. The vectors of total twist $z$
span the component
\begin{equation}
  \label{eq:tubefusion}
  (V_\nu\circledast V_\mu)^z=\bigoplus_{x,y}\mathrm{Hom}_{\mathcal C}(z,x\otimes y)\otimes V^x_\nu\otimes
  V^y_\mu .
\end{equation}
A lasso acts on the fused space by encircling both factors,
\begin{equation}
  \label{eq:wefusedaction}
  \mathcal L\ket{\alpha;\nu\,\bi;\mu\,\bs}=\sum_{\alpha',\bi',\bs'}
  D^{\nu\circledast\mu}_{\alpha'\bi'\bs',\,\alpha\bi\bs}(\mathcal L)\,\ket{\alpha';\nu\,\bi';\mu\,\bs'},
\end{equation}
where the matrix $D^{\nu\circledast\mu}$ follows from $D^\nu$ and $D^\mu$ through the $F$-moves and the
half-braidings, which resolve the lasso around both factors into lassos around each. In general the matrix
is not a tensor product of $D^\nu$ and $D^\mu$. The uncoupled states carry the junction label $\alpha$,
distinct from the channel label $\kappa$ of the coupled states below. In all our examples both these
indices are trivial. In the Fibonacci chain $V_{(\tau,\tau)}\circledast V_{(\tau,\tau)}$ has the two basis
vectors $(x,y)=(\mathbf 1,\mathbf 1),(\tau,\tau)$ with $z=\mathbf 1$ and the three basis vectors
$(x,y)=(\mathbf 1,\tau),(\tau,\mathbf 1),(\tau,\tau)$ with $z=\tau$, five in all. This matches
$(\tau,\tau)\otimes(\tau,\tau)=(\mathbf 1,\mathbf 1)\oplus(\tau,\mathbf 1)\oplus(\mathbf 1,\tau)
\oplus(\tau,\tau)$ with dimensions $1+1+1+2$. 

By semisimplicity and the equivalence with $Z(\mathcal C)$,
\begin{equation}
  \label{eq:wefusion}
  V_\nu\circledast V_\mu\cong\bigoplus_\lambda N^\lambda_{\nu\mu}\,V_\lambda ,
\end{equation}
with the fusion multiplicities $N^\lambda_{\nu\mu}$ of $Z(\mathcal C)$. For a group without an anomaly the
tube algebra is the quantum double $D(G)$, a Hopf algebra, and $\circledast$ is the tensor product of
$D(G)$-modules.

\paragraph{Charged operators.} By the bimodule decomposition of the Hilbert space, the charge $\nu$ fuses
with the total Hilbert space as $V_\nu\circledast\mathcal H_{\rm tot}=\bigoplus_\mu(V_\nu\circledast
V_\mu)\otimes\Mc_\mu$, on which a lasso acts by eq.~\eqref{eq:wefusedaction} and leaves the multiplicity
index alone. An operator of charge $\nu$ adds the charge to the state, so that $O\psi$ transforms as the
pair of the charge and the state. An operator multiplet of tube charge $\nu$ is therefore a linear map
$\Phi:V_\nu\circledast\mathcal H_{\rm tot}\to\mathcal H_{\rm tot}$ that commutes with the tube algebra. Its
components are the operators
\begin{equation}
  \label{eq:wecomponents}
  O^{(\nu)}_{\bi,\alpha}:\mathcal H_y\to\mathcal H_z,\qquad
  O^{(\nu)}_{\bi,\alpha}\ket{\mu;\bs;m}=\Phi\big(\ket{\alpha;\nu\,\bi;\mu\,\bs}\otimes\ket{m}\big),
\end{equation}
which insert the component $\bi=(x,i)$ of the charge, sitting at the end of the line $x$, at the junction
$\alpha$ with the twist line $y$ of the state, resulting in total twist $z$. In components the definition
therefore reads
\begin{equation}
  \label{eq:wemultiplet}
  \mathcal L\,O^{(\nu)}_{\bi,\alpha}\ket{\mu;\bs;m}=\sum_{\alpha',\bi',\bs'}
  D^{\nu\circledast\mu}_{\alpha'\bi'\bs',\,\alpha\bi\bs}(\mathcal L)\,O^{(\nu)}_{\bi',\alpha'}\ket{\mu;\bs';m}
\end{equation}
for every lasso and every state, the analog of the tensor-operator condition of a group symmetry
$U(g)\,O_i\,U(g)^{-1}=\sum_{i'}D^\nu_{i'i}(g)\,O_{i'}$, when  multiplied by $U(g)$ from the right. In the
Fibonacci example a component with $x=\mathbf 1$ maps each $\mathcal H_y$ to itself, whereas a component
with $x=\tau$ maps $\mathcal H_{\mathbf 1}$ to $\mathcal H_\tau$ and $\mathcal H_\tau$ to
$\mathcal H_{\mathbf 1}\oplus\mathcal H_\tau$.

\paragraph{Intertwiners and coupled states.} By eq.~\eqref{eq:wefusion} the fused space contains
$N^\lambda_{\nu\mu}$ copies of $\lambda$. We define an intertwiner of the tube algebra as a map
$C:V_\nu\circledast V_\mu\to V_\lambda$ with
\begin{equation}
  \label{eq:weintertwiner}
  C\,D^{\nu\circledast\mu}(\mathcal L)=D^\lambda(\mathcal L)\,C\quad\text{for every lasso } \mathcal L .
\end{equation}
These intertwiners form a space of dimension $N^\lambda_{\nu\mu}$, and we choose a basis $C_\kappa$ with
$C_\kappa C_{\kappa'}^\dagger=\delta_{\kappa\kappa'}\mathbf 1$, so that the coupled states below are
orthonormal. We give
the fused space an inner product in which the adjoint of every lasso acts as its adjoint, which is
possible for any representation of a finite-dimensional $C^*$-algebra. The adjoint intertwiner map then
defines the coupled states, which span the $\kappa$-th copy of $\lambda$ in the product
$V_\nu\circledast V_\mu$ and transform under the lassos as $\ket{\lambda;\bt}$,
\begin{equation}
  \label{eq:wecoupled}
  \ket{(\nu\mu)\kappa;\lambda\,\bt}=C_\kappa^\dagger\ket{\lambda;\bt},\qquad
  \mathcal L\ket{(\nu\mu)\kappa;\lambda\,\bt}=\sum_{\bt'}D^\lambda_{\bt'\bt}(\mathcal L)\ket{(\nu\mu)\kappa;\lambda\,\bt'} .
\end{equation}
The coupled states lie in $(V_\nu\circledast V_\mu)^z$, with $z$ the line of $\bt$, since $C_\kappa$
commutes with $p_z$, which acts on the fused space as the projector onto the component $z$. The CG
coefficients are the matrix elements of the intertwiners, or equivalently the overlaps of the coupled
states with the uncoupled states,
\begin{equation}
  \label{eq:weCG}
  \langle\lambda\,\bt\,|\,\nu\,\bi;\,\mu\,\bs\rangle^\kappa_\alpha
  =\langle\lambda;\bt\,|\,C_\kappa\,|\,\alpha;\nu\,\bi;\mu\,\bs\rangle
  =\langle(\nu\mu)\kappa;\lambda\,\bt\,|\,\alpha;\nu\,\bi;\mu\,\bs\rangle .
\end{equation}

\paragraph{The theorem.} The categorical Wigner-Eckart theorem states that
\begin{equation}
  \label{eq:weproof}
  \langle\lambda;\bt;n\,|\,O^{(\nu)}_{\bi,\alpha}\,|\,\mu;\bs;m\rangle
  =\sum_{\kappa=1}^{N^\lambda_{\nu\mu}}\langle\lambda\,\bt\,|\,\nu\,\bi;\,\mu\,\bs\rangle^\kappa_\alpha\,
  \langle\lambda\,n\,\|\,O^{(\nu)}\,\|\,\mu\,m\rangle_\kappa ,
\end{equation}
where $N^\lambda_{\nu\mu}$ is the fusion multiplicity of $Z(\mathcal C)$, the CG coefficients are those of
eq.~\eqref{eq:weCG}, and the reduced matrix elements do not depend on the component indices $\bt$, $\bi$,
$\bs$ or on the junction $\alpha$. To prove it, fix the source $\mu$ and the target $\lambda$, and collect
the matrix elements into one array,
\begin{equation}
  \label{eq:weTdef}
  T^{\,\bt}_{\alpha\bi\bs}(n,m)=\langle\lambda;\bt;n\,|\,O^{(\nu)}_{\bi,\alpha}\,|\,\mu;\bs;m\rangle .
\end{equation}
The proof follows that of the ordinary theorem. Take the matrix element of eq.~\eqref{eq:wemultiplet} with
$\bra{\lambda;\bt';n}$. On the left insert a complete set of states between $\mathcal L$ and the operator.
By eq.~\eqref{eq:welasso} only the states $\ket{\lambda;\bt;n}$ with the same $\lambda$ and $n$ contribute,
with the coefficients $D^\lambda_{\bt'\bt}(\mathcal L)$, so
\begin{equation}
  \label{eq:weT}
  \sum_{\bt}D^\lambda_{\bt'\bt}(\mathcal L)\,T^{\,\bt}_{\alpha\bi\bs}(n,m)
  =\sum_{\alpha',\bi',\bs'}T^{\,\bt'}_{\alpha'\bi'\bs'}(n,m)\,
  D^{\nu\circledast\mu}_{\alpha'\bi'\bs',\,\alpha\bi\bs}(\mathcal L) .
\end{equation}
The indices $n,m$ are spectators. For each pair $(n,m)$ the array $T(n,m)$ solves the same linear
equation, which is the condition for the matrix elements of an intertwiner of the tube algebra from
$V_\nu\circledast V_\mu$ to $V_\lambda$. Expanding each solution in the basis $C_\kappa$ and taking matrix
elements with eq.~\eqref{eq:weCG} gives eq.~\eqref{eq:weproof}, with unique coefficients
$\langle\lambda\,n\,\|\,O^{(\nu)}\,\|\,\mu\,m\rangle_\kappa$. By Schur's lemma for the tube algebra and
eq.~\eqref{eq:wefusion}, the intertwiners from $V_\nu\circledast V_\mu$ to $V_\lambda$ form a space of
dimension $N^\lambda_{\nu\mu}$, one for each coupled copy of $\lambda$, which sets the range of the sum in
eq.~\eqref{eq:weproof}. For a group without an anomaly, where the tube algebra is the Hopf algebra $D(G)$,
eq.~\eqref{eq:weproof} reduces to the Wigner-Eckart theorem for Hopf algebras \cite{Mozrzymas:2005}. Ref.~\cite{BLV} remarks in its conclusions that the tensors of string-net states with matrix product
operator symmetries can be read as generalized Clebsch-Gordan coefficients.

\paragraph{Normalization.} So far the coupled states are orthonormal. Then the $C_\kappa$ are fixed up to a unitary
change of basis among the copies, and the CG coefficients are called the unitary ones. We use
isotopy-normalized vertices instead \cite{Kitaev:2006anyons}. They multiply the CG coefficients of a channel
by the combination of the quantum dimensions $(d_\nu d_\mu/d_\lambda)^{1/4}$ and divide the reduced matrix
elements by the same factor. The theorem is left unchanged by this rescaling, one constant per triple
$(\nu,\mu,\lambda)$, which matters only when channels are compared, as sector blindness does. From here on
$\langle\lambda\,\bt\,|\,\nu\,\bi;\,\mu\,\bs\rangle_\alpha$ denotes the isotopy-normalized coefficient,
$(d_\nu d_\mu/d_\lambda)^{1/4}$ times that of eq.~\eqref{eq:weCG}, and
$\langle\lambda\,n\,\|\,O^{(\nu)}\,\|\,\mu\,m\rangle$ the reduced matrix element divided by the same factor.
The junction $\alpha$ needs a convention of its own when the twist changes. We normalize it so that the
isotopy-normalized vertex fusing $x$ and $y$ back into $z$ inverts it, $V^z_{xy}\circ\alpha=\mathbf 1_z$.
For an invertible symmetry, and whenever $x=\mathbf 1$, this is a unit-norm junction, and in the
Fibonacci chain it is one also for the channels from $\mathcal H_{\mathbf 1}$ to $\mathcal H_\tau$. With
unit-norm junctions throughout, a channel from $\mathcal H_y$ to $\mathcal H_z$ and its reverse would
have coefficients that differ in magnitude by $(d_z/d_y)^{1/2}$, and the matrix elements of a Hermitian
operator could not be sector-blind in both directions.
The mean entropy $\bar S$ in eq.~\eqref{eq:wecharged} likewise gives a channel and its reverse the same
entropy factor.

For a single channel, $N^\lambda_{\nu\mu}=1$ as in all our examples, and with the component labels fixed
by the operator and the two sectors, eq.~\eqref{eq:weproof} in this normalization is eq.~\eqref{eq:wepure},
with
\begin{equation}
  \label{eq:wedictionary}
  \begin{gathered}
  \ket{W^\mu_y,m}=\ket{\mu;\bs;m},\qquad \ket{W^{\mu'}_{y'},n}=\ket{\lambda;\bt;n},\qquad
  O^{(\nu)}_x=O^{(\nu)}_{\bi,\alpha},\\
  C^{\,\nu x}_{\mu y\to\mu' y'}=\langle\lambda\,\bt\,|\,\nu\,\bi;\,\mu\,\bs\rangle_\alpha,\qquad
  X^{\mu\mu'}_{\nu,\,nm}=\langle\lambda\,n\,\|\,O^{(\nu)}\,\|\,\mu\,m\rangle ,
  \end{gathered}
\end{equation}
with $\mu'=\lambda$ and with $y$, $y'$ and $x$ the lines of $\bs$, $\bt$ and $\bi$. In the examples,
where the sectors have names, such as $W_\pm$ and $W_{1,2,3}$ in the Fibonacci chain, we write the
coefficient of a channel between two named sectors as, for example, $C^{\,\nu}_{W_-\to W_+}$, and
label other channel quantities, such as $\mathcal I_{+-}$, by the sector names.

With the isotopy normalization the split into $C$ and
$f^{\mu\mu'}_\nu$ in eq.~\eqref{eq:wecharged} is defined up to rescaling
$C^{\,\nu x}_{\mu y\to\mu' y'}\to\gamma_\nu\,C^{\,\nu x}_{\mu y\to\mu' y'}$ and
$f^{\mu\mu'}_\nu\to f^{\mu\mu'}_\nu/\gamma_\nu$, together with $O^{\mu}_\nu\to O^{\mu}_\nu/\gamma_\nu$,
one factor for each charge. The factor $\gamma_\nu$ enters no prediction, since the ansatz only relates the
channels of one charge to each other and not to those of another charge. 

The line $x$ is not fixed by $y$ and $y'$ alone, since for example both $x=\mathbf 1$ and $x=\tau$ map
$\mathcal H_\tau$ to $\mathcal H_\tau$ in the Fibonacci chain.

\paragraph{Channel weights.} With $P^\mu_y$ the projector onto $W^\mu_y$, eq.~\eqref{eq:wepure} gives the
weight of a channel at infinite temperature,
\begin{equation}
  \label{eq:kappafull}
  \kappa_{\mu y\to\mu' y'}\equiv\frac{{\rm Tr}\big[P^{\mu'}_{y'}\,O^{(\nu)}_x P^\mu_y\,O^{(\nu)\dagger}_x\big]}{\dim W^\mu_y\,\dim W^{\mu'}_{y'}}
  =\frac{\big|C^{\,\nu x}_{\mu y\to\mu' y'}\big|^2\,\big\|X^{\mu\mu'}_\nu\big\|_F^2}{\dim W^\mu_y\,\dim W^{\mu'}_{y'}}\,,
\end{equation}
where $\|O\|_F^2=\mathrm{Tr}(O^\dagger O)=\sum_{m,n}|O_{mn}|^2$ is the squared Frobenius norm. This step is exact. In the ansatz \eqref{eq:wecharged} with sector-blind smooth functions the mean square of the elements of $X^{\mu\mu'}_\nu$ is proportional to $e^{-\bar S}$, with a constant that depends on the operator alone. At infinite temperature $e^{-\bar S}$ is proportional to $(\dim W^\mu_y\,\dim W^{\mu'}_{y'})^{-1/2}$, and at large $L$ the dimension of $W^\mu_y$ is proportional to $d_\mu$, which gives eq.~\eqref{eq:kappa}.

\paragraph{Gauging.} Gauging a finite symmetry replaces $\mathcal C$ by another fusion category with the same Drinfeld center \cite{Muger:2003quantumdouble,Etingof:2002vpd}. The anyons $\mu$, the spaces $\Mc_\mu$ with their Hamiltonians $H_\mu$, and the reduced matrix elements of eq.~\eqref{eq:weproof} do not change. What changes is the way each anyon splits into twisted spaces, and with it which sectors lie in the periodic chain and which operators are local. The ETH for the reduced matrix elements is therefore the same statement before and after gauging, provided that it is made for all anyons $\mu$ and all charges $\nu$. For example, gauging a $\Z_2$ symmetry exchanges the odd sector of the periodic chain with the even sector of the antiperiodic chain, and the local order operator of the gauged chain is the disorder operator of the original chain.

\paragraph{Computing the CG coefficients.} The definition~\eqref{eq:weCG} is also a prescription for
computing the CG coefficients, once the vectors of the representations are written as morphisms of
$\mathcal C$, that is, as junctions of lines. In $\mathcal C$ the lines are the objects, such as $y$ or the
pair of parallel lines $a\otimes\bar b$, and the morphisms are the junctions between them, so that
$\mathrm{Hom}_{\mathcal C}(y,a\otimes\bar b)$ is the space of junctions at which a line $y$ opens into the
lines $a$ and $\bar b$. For a modular $\mathcal C$, as $\Fib$ is, $Z(\mathcal C)\simeq\mathcal
C\boxtimes\overline{\mathcal C}$, and the anyon $\mu=(a,b)$ is the object $a\otimes\bar b$ of $\mathcal C$,
with $\bar b$ the line $b$ of $\overline{\mathcal C}$ regarded as a line of $\mathcal C$, and not the dual
of $b$. Its half-braiding is built from the braiding of $\mathcal C$ for $a$ and from its inverse for $\bar b$
\cite{Muger:2003quantumdouble}. A vector of the component of $\mu=(a,b)$ in $\mathcal H_y$ is a junction at
which the twist line $y$ opens into the lines of the anyon,
\begin{equation}
  \label{eq:wecompmorph}
  V^y_{(a,b)}=\mathrm{Hom}_{\mathcal C}(y,a\otimes\bar b),
\end{equation}
which reproduces the count of components above. A unit-norm component $\ket{\mu;\bs}$, with
$\bs=(y,s)$, is a morphism $e_{\bs}:y\to a\otimes\bar b$ with $e_{\bs}^\dagger e_{\bs}=\mathbf 1_y$. The CG
coefficient then follows as depicted in figure~\ref{fig:cggeneral}.

\emph{Ket and bra.} For $\nu=(a_1,b_1)$ and $\mu=(a_2,b_2)$ the uncoupled state
$\ket{\alpha;\nu\,\bi;\mu\,\bs}$ is the morphism
$(e_{\bi}\otimes e_{\bs})\circ\alpha:z\to a_1\otimes\bar b_1\otimes a_2\otimes\bar b_2$. Preparation of this
state is drawn as the ket in figure~\ref{fig:cggeneral}. Similarly the target bra $\bra{\lambda;\bt}$, with
$\lambda=(a_3,b_3)$ and $\bt=(z,t)$, is the morphism $e_{\bt}^\dagger:a_3\otimes\bar b_3\to z$, the adjoint
of the target component, which closes the lines of $\lambda$ back into the twist line $z$. It is drawn as
the bra in figure~\ref{fig:cggeneral}.

\emph{Intertwiner.} The intertwiners from $V_\nu\circledast V_\mu$ to $V_\lambda$ are the morphisms of
$Z(\mathcal C)$ from $\nu\otimes\mu$ to $\lambda$, that is, the morphisms of $\mathcal C$ that commute with
the half-braidings \cite{Muger:2003quantumdouble}. With isotopy-normalized vertices
\cite{Kitaev:2006anyons} the intertwiner is the composition
\begin{equation}
  \label{eq:weCmorph}
  C:\;a_1\otimes\bar b_1\otimes a_2\otimes\bar b_2
  \;\xrightarrow{\;\mathbf 1_{a_1}\otimes c_{\bar b_1a_2}\otimes\mathbf 1_{\bar b_2}\;}\;
  a_1\otimes a_2\otimes\bar b_1\otimes\bar b_2
  \;\xrightarrow{\;V^{a_3}_{a_1a_2}\otimes V^{\bar b_3}_{\bar b_1\bar b_2}\;}\;
  a_3\otimes\bar b_3 .
\end{equation}
In the matrix element~\eqref{eq:weCG} we let the second map act on the bra first. The two maps then act
in two steps, drawn as the two middle blocks of figure~\ref{fig:cggeneral}.
(1)~\emph{Splitting the bra.} The second map is a morphism of the center
$\mathcal C\boxtimes\overline{\mathcal C}$. The vertex
$V^{a_3}_{a_1a_2}\in\mathrm{Hom}_{\mathcal C}(a_1\otimes a_2,a_3)$ fuses the two lines of $\mathcal C$, and
$V^{\bar b_3}_{\bar b_1\bar b_2}$ fuses the two lines of $\overline{\mathcal C}$. Acting on the bra, it
splits the target $\lambda$ into the two pairs of lines of $\nu\otimes\mu=(a_1\otimes a_2,\,b_1\otimes
b_2)$, so that $\bra{\lambda;\bt}\,(V^{a_3}_{a_1a_2}\otimes V^{\bar b_3}_{\bar b_1\bar b_2})$ ends on the
four lines $a_1\otimes a_2\otimes\bar b_1\otimes\bar b_2$, both lines of $\mathcal C$ coming first. The ket
ends on the same four lines in the order $a_1\otimes\bar b_1\otimes a_2\otimes\bar b_2$. The two vertices
are unitary vertices times $(d_{a_1}d_{a_2}/d_{a_3})^{1/4}$ and $(d_{b_1}d_{b_2}/d_{b_3})^{1/4}$, and
together they give the factor $(d_\nu d_\mu/d_\lambda)^{1/4}$ of the isotopy normalization.
(2)~\emph{Half-braiding.} The first map compares the two orders of the four lines. The crossing
$c_{\bar b_1a_2}$, the braiding of $\mathcal C$ or its inverse, moves the line $\bar b_1$ of the charge
past the line $a_2$ of the state and leaves $a_1$ and $\bar b_2$ alone. It comes from the half-braiding of
the two anyons, and its orientation is the one that makes $C$ a morphism of $Z(\mathcal C)$.

\emph{Matrix element.} Composing with $C$ maps the uncoupled state to a vector of $V^z_\lambda$, and by
eq.~\eqref{eq:weCG} the CG coefficient is its component along the target component $e_{\bt}$,
\begin{equation}
  \label{eq:weCGdiagram}
  \langle\lambda\,\bt\,|\,\nu\,\bi;\,\mu\,\bs\rangle_\alpha\,\mathbf 1_z
  =e_{\bt}^\dagger\circ C\circ(e_{\bi}\otimes e_{\bs})\circ\alpha .
\end{equation}
Figure~\ref{fig:cggeneral} draws this composition from right to left, in the order of the formula, with the
ket, the two steps of $C$ and the bra as four blocks. It is a closed diagram from $z$ to $z$. The junction
splits $z$ into the lines $x$ and $y$, the components open these into the lines of the two anyons, $C$
reorders and fuses them, and the target component closes them back into $z$.
In Section~\ref{sec:we} we use this procedure to compute all the CG coefficients of the Fibonacci chain.

\begin{figure}[htbp]
\centering
\begin{tikzpicture}[thick, line cap=round, scale=0.92,
  lab/.style={font=\small}, vtx/.style={circle, fill, inner sep=1.1pt}]
  \cgbands
  \cgskeleton
  \node[lab, above] at (10.95,0) {$z$};          \node[lab, below] at (1.65,0) {$z$};
  \node[lab, above right] at (9.8,0.47) {$x$};   \node[lab, below right] at (9.8,-0.47) {$y$};
  \node[lab, above] at (7.95,1.45) {$a_1$};      \node[lab, above] at (7.95,0.45) {$\bar b_1$};
  \node[lab, below] at (7.95,-0.45) {$a_2$};     \node[lab, below] at (7.95,-1.45) {$\bar b_2$};
  \node[lab, above] at (4.75,1.45) {$a_1$};      \node[lab, above] at (4.75,0.45) {$a_2$};
  \node[lab, below] at (4.75,-0.45) {$\bar b_1$}; \node[lab, below] at (4.75,-1.45) {$\bar b_2$};
  \node[lab, above] at (2.7,0.36) {$a_3$};       \node[lab, below] at (2.7,-0.36) {$\bar b_3$};
  \node[lab, below right] at (10.25,-0.05) {$\alpha$};
  \node[lab, above right] at (9.3,1.0) {$e_{\bi}$};
  \node[lab, below right] at (9.3,-1.0) {$e_{\bs}$};
  \node[lab, above left] at (3.8,1.0) {$V^{a_3}_{a_1a_2}$};
  \node[lab, below left] at (3.8,-1.0) {$V^{\bar b_3}_{\bar b_1\bar b_2}$};
  \node[lab, above left] at (2.15,0.05) {$e_{\bt}^\dagger$};
  \draw[decorate, decoration={brace, amplitude=5pt}, thin] (3.05,2.0) -- (8.35,2.0)
    node[midway, above=6pt, lab] {$C$, eq.~\eqref{eq:weCmorph}};
  \cgbandlabels
  \node[anchor=east] at (1.15,0) {$\langle\lambda\,\bt\,|\,\nu\,\bi;\,\mu\,\bs\rangle_\alpha\,\mathbf 1_z\;=$};
\end{tikzpicture}
\caption{The CG coefficient as the matrix element $\langle\lambda;\bt|\,C\,|\alpha;\nu\,\bi;\mu\,\bs\rangle$
of eq.~\eqref{eq:weCG}, drawn from right to left. The shaded blocks are the bra, the two steps of the
intertwiner $C$, eq.~\eqref{eq:weCmorph}, and the ket. In the ket, the uncoupled state, the junction
$\alpha$ splits the total twist $z$ into the line $x$ of the charge and the line $y$ of the state, and the
components $e_{\bi}$ and $e_{\bs}$ open these into the lines $a_1,\bar b_1$ and $a_2,\bar b_2$ of the two
anyons. In step (1) the vertices, a morphism of $Z(\mathcal C)$, split the bra $e_{\bt}^\dagger$ into the
four lines $a_1,a_2,\bar b_1,\bar b_2$ of $\nu\otimes\mu$. In step (2) the half-braiding moves $\bar b_1$
past $a_2$ and so matches these with the four lines $a_1,\bar b_1,a_2,\bar b_2$ of the ket. The closed
diagram is a multiple of $\mathbf 1_z$, and the proportionality constant is the CG coefficient.}
\label{fig:cggeneral}
\end{figure}

\FloatBarrier
\section{Group symmetry: an $S_3$ chain}
\label{sec:s3}

\subsection{The model}
\label{sec:s3:model}

Consider a chain of $L$ sites carrying a qutrit on each site $i=0,\dots,L-1$, with basis states $\ket{s_i}$, $s_i\in\{0,1,2\}$, which we call colors. The global symmetry is a permutation $g\in S_3$ acting simultaneously on all colors by the unitary $U(g)\ket{s_0\dots s_{L-1}}=\ket{g(s_0)\dots g(s_{L-1})}$. We denote the identity by $e$ and use the following generators,
\begin{equation}
  \sT:\ 0\mapsto 0,\ 1\mapsto 2,\ 2\mapsto 1, \qquad \sC:\ 0\mapsto 1\mapsto 2\mapsto 0 .
\end{equation}
A twisted sector labeled by $x\in S_3$ is obtained by imposing twisted boundary conditions. Every
term that crosses the bond between sites $L-1$ and $0$, which we call the seam, uses $s_L=x(s_0)$ and
$s_{L+1}=x(s_1)$. The Hamiltonian with twist $x$ is
\begin{equation}
  \label{eq:s3H}
  H_x \;=\; \sum_{i=0}^{L-1}\Big(\delta_{s_i,s_{i+1}} \;+\; \delta_{s_i,s_{i+2}}
  \;+\; \sum_{a\neq b}\ket{a}_i\bra{b}_i\Big) .
\end{equation}
All three Hamiltonians act on the same $3^L$-dimensional space, which equipped with $H_x$ is the
twisted Hilbert space $\mathcal H_x$. All terms except those crossing the seam are invariant under
conjugation by any element of $S_3$. With those terms such conjugation maps $H_x$ to $H_{gxg^{-1}}$.
Therefore twists by conjugate elements give unitarily equivalent chains, so it is sufficient to take
one representative of each conjugacy class, $x\in\{e,\sT,\sC\}$. Finally, $H_x$ is a real matrix in
the color basis.

The first and last terms form the three-state Potts chain, with the Potts interaction
$\delta_{s_i,s_{i+1}}$ and the transverse field $\sum_{a\neq b}\ket{a}_i\bra{b}_i=X_i+X_i^{T}$, where
$X_i$ is the cyclic shift of the color of site $i$. Without the middle term the chain is not quite at the integrable self-dual point of the Potts chain, which
needs the Potts interaction three times as strong as the field. Nevertheless, its level statistics stay below the
GOE value at the sizes we reach, with mean gap ratios $0.495$--$0.509$ at $L=10$ over the momentum blocks with $k\neq-k$. The
middle term, the Potts interaction between next-nearest neighbors, plays the role of an integrability breaking perturbation. With it every sector is chaotic, with mean gap ratios $0.529$--$0.534$ at $L=12$ against the GOE
value $0.531$ (section~\ref{sec:s3:levels}). 

The chain is translation invariant in each twisted sector. The twisted translation
$T_x\ket{s_0s_1\dots s_{L-1}}=\ket{s_1\dots s_{L-1}\,x(s_0)}$ commutes with $H_x$, and $T_x^L=U(x)$ because after $L$ steps every color has crossed the seam once.
Let $\rho$ be an irreducible representation of the centralizer of $x$, with
character $\chi$. Since $x$ commutes with its whole centralizer, $U(x)$ acts on
the sector of the anyon $([x],\rho)$, where $[x]$ is the conjugacy class of $x$,
as the phase $\theta=\chi(x)/\chi(e)$, which is the topological spin of the
anyon. We write $\theta=e^{2\pi i h}$, with $h\in[0,1)$. The eigenvalues
$e^{ik}$ of $T_x$ then obey $e^{ikL}=\theta$, so the momenta are
\begin{equation*}
  k=\frac{2\pi}{L}\,(n+h), \qquad n=0,\dots,L-1,
  \label{eq:S3momenta}
\end{equation*}
and the spin appears as the fractional part of the momentum in units of $2\pi/L$. The reflection $s_i\mapsto s_{L-1-i}$ reverses in which direction the seam is crossed and maps $\mathcal H_x$ to $\mathcal H_{x^{-1}}$
and $k$ to $-k$. We resolve every sector by momentum, and at the momenta with $k=-k\ \!(\rm{mod} \ \!2\pi)$ also by the
reflection, composed where necessary with the unitary operator that maps $\mathcal H_{x^{-1}}$ back to
$\mathcal H_x$.

\subsection{Symmetry sectors}
\label{sec:s3:sectors}

The conjugacy classes of $S_3$ are the identity, the three transpositions and the two three-cycles,
with the representatives $e$, $\sT$ and $\sC$ defined above. The centralizers of these representatives
are $S_3$, $\{e,\sT\}$ and $\{e,\sC,\sC^2\}$, respectively. An anyon (tube algebra sector) of $D(S_3)$ is a conjugacy class
together with an irreducible representation of the centralizer of its representative
\cite{deWildPropitius:1995}. The eight anyons are therefore
\begin{equation}
  (e,\mathbf 1),\ (e,\mathrm{sgn}),\ (e,\mathbf 2),\qquad (t,+),\ (t,-),\qquad
  (c,1),\ (c,\xi),\ (c,\xi^2),
\end{equation}
where $\mathbf 1$, $\mathrm{sgn}$ and $\mathbf 2$ are the trivial, sign and two-dimensional
representations of $S_3$, $\pm$ is the eigenvalue of $U(\sT)$, and $1,\xi,\xi^2$ are the eigenvalues
of $U(\sC)$.

In the twisted space $\mathcal{H}_x$ the centralizer $K$ of $x$ acts by the
unitaries $U(g)$, and the irreducible representation $\rho$ of $K$ labels the
anyon. The components of the anyon in $\mathcal{H}_x$ are labeled by
$s=1,\dots,\dim\rho$, and each component is one symmetry block. The projector
onto it is
\begin{equation}P_{\rho,s}=\frac{\dim\rho}{|K|}\sum_{g\in K}\overline{\rho_{ss}(g)}\,U(g),
  \label{eq:S3projector}
\end{equation}
where $\rho_{ss}(g)$ are the diagonal matrix elements of $\rho$ in an
orthonormal basis. For every anyon except $(e,\mathbf{2})$ the representation is
one-dimensional, so there is a single component and $\rho_{11}$ is the
character of $\rho$. For $(e,\mathbf{2})$ we choose the basis in which
$\rho(\mathsf{C})=\mathrm{diag}(\xi,\xi^2)$. The transpositions are then
off-diagonal and drop out of eq.~\eqref{eq:S3projector}, and the two components
are the charge sectors on which $U(\mathsf{C})$ acts as $\xi$ and as $\xi^2$.
The intertwiner $U(\mathsf{T})$ maps one onto the other, so every level of
$(e,\mathbf{2})$ is doubly degenerate.

The dimension of a block is the trace of its projector. The trace
$\mathrm{Tr}\,U(g)$ counts the color configurations fixed by $g$ ($3^L$ for the
identity, one for a transposition and none for a three-cycle), so the block
dimensions are $(3^L\pm3)/6$ for $(e,\mathbf{1})$ and $(e,\mathrm{sgn})$,
$(3^L\pm1)/2$ for $(t,\pm)$, and $3^{L-1}$ for each component of
$(e,\mathbf{2})$ and for each of $(c,1)$, $(c,\xi)$ and $(c,\xi^2)$.
Within each block we resolve the
momentum and, at $k=-k$ modulo $2\pi$, the reflection (section~\ref{sec:s3:model}). The blocks we diagonalize are
therefore about $L$ times smaller, with at most $22150$ states at $L=12$.

Summing over the components of \eqref{eq:S3projector} gives the projector onto the whole anyon,
\begin{equation*}
  P_\rho=\sum_{s}P_{\rho,s}
  =\frac{\dim\rho}{|K|}\sum_{g\in K}\overline{\chi_\rho(g)}\,U(g),
\end{equation*}
with $\chi_\rho$ the character of $\rho$, which is the form quoted in
Ref.~\cite{CuiJensenPalRozali}.

\paragraph{Antiunitary symmetries and the expected ensembles.} Since $H_x$ and every $U(g)$ are real,
complex conjugation $\Theta$ commutes with $H_x$. It maps $k$ to $-k$ and the eigenspace $U(\sC)=\xi$
onto $U(\sC)=\xi^2$. Composed with the reflection $\mathcal R$, and where needed with $U(\sT)$, it gives
an antiunitary symmetry that maps every momentum block to itself and squares to one. Specifically these are  $\Theta\mathcal R$
for $(e,\mathbf 1)$, $(e,\mathrm{sgn})$ and $(t,\pm)$, and $\Theta\,U(\sT)\mathcal R$ for the component
$U(\sC)=\xi$ of $(e,\mathbf 2)$, for $(c,1)$ and for $(c,\xi)$. Every block is therefore GOE. Complex conjugation maps
$(c,\xi)$ onto $(c,\xi^2)$, so the two have the same spectrum, and the model has seven independent
GOE sectors. In the disordered chain of Ref.~\cite{CuiJensenPalRozali}, which has no reflection
symmetry, the sectors $(c,\xi)$ and $(c,\xi^2)$ are instead in the GUE class.

\paragraph*{Diagnostics.} The statistical checks of the main text use the following
quantities.
The diagonal elements consist of the smooth function $O(\bar E)$ and a
fluctuation. To isolate the fluctuation we take the difference of neighboring
eigenstates of a block, and define the diagonal fluctuation $\Sigma_{\rm d}$ by
\begin{equation*}
  \Sigma^2_{\rm d}=\tfrac12\,\overline{|O_{n+1,n+1}-O_{nn}|^2},
\end{equation*}
where the bar is an average over the energy window. The smooth function changes
only by an amount of order $e^{-S_a}$ between neighboring levels, so it cancels
in the difference, and the factor $\tfrac12$ makes $\Sigma^2_{\rm d}$ the variance of
a single diagonal element. In a chaotic sector $\Sigma_{\rm d}$ falls as
$e^{-S_a/2}$, whereas in integrable systems it falls far more slowly and only a
weak form of the ETH holds~\cite{Alba,LeBlond}. A small variance could still hide a few anomalous eigenstates, which the strong
ETH forbids~\cite{KimIkedaHuse}. We therefore estimate the smooth function at the
energy $E_n$ by the average $\bar O(E_n)$ of the diagonal elements $O_{mm}$ over
the eigenstates $m$ of the same block whose energies $E_m$ are close to $E_n$,
and measure the deviation of each element from it,
\begin{equation*}
  z_n=\frac{O_{nn}-\bar O(E_n)}{\sigma(E_n)},
\end{equation*}
where $\sigma(E_n)$ is the standard deviation of the same elements $O_{mm}$
around their average. The average runs over $51$ neighboring eigenstates in the $S_3$ chain, and over one
fortieth of the block in the Fibonacci chain, where the eigenstates used cover the central $80\%$ of the block. In the
type-III chain it has a Gaussian weight in $E_m-E_n$, of width one twentieth of the energy window. If the ETH holds, the $z_n$ behave as $N$ independent
Gaussian random numbers of zero mean and unit variance, with $N$ the number of
eigenstates of the block in the energy window, and the largest $|z_n|$ grows
only as $\sqrt{2\ln N}$. For an eigenstate that violates the ETH, $|z_n|$ would
instead grow as $e^{S_a/2}$. At fixed small $\omega$ the envelope $f_O(\bar E,\omega)$ is constant, so the
off-diagonal elements are predicted to be Gaussian with zero
mean~\cite{LeBlond}. The ratio 
$\Gamma_O=\overline{|O_{mn}|^2}/\overline{|O_{mn}|}^{\,2}$ tests both
Gaussianity and the symmetry class~\cite{LeBlond}. It equals $\pi/2$ for real
(GOE) and $4/\pi$ for complex (GUE) Gaussian elements, while integrable chains
can give other values. The variance ratio $\Sigma^2_{\rm d}/\Sigma^2_{\rm od}$, with
$\Sigma^2_{\rm od}=\overline{|O_{mn}|^2}$ over pairs with $\omega$ below a few level
spacings, is the matrix-element counterpart of $\langle r\rangle$~\cite{MondainiRigol,DAlessio}. It equals $2$ for GOE and $1$ for GUE matrix elements, and like
$\langle r\rangle$ it detects two sectors superimposed by accident.

\paragraph*{Numerical conventions.} The following conventions hold here and in
sections~\ref{sec:model}--\ref{sec:string}, for all three chains, including the type-III chain of the
End Matter. The diagnostics are those of the previous paragraph, and
table~\ref{tab:checks} gives their values at the largest sizes. The energy and frequency windows
used for each chain are specified in the repository~\cite{CategoricalETHNote}. When a block is a whole sector, the prediction $\Sigma_{\rm d}\sim e^{-S_a/2}$ for the diagonal fluctuation
is $D_b^{-1/2}$, with $D_b$ the block dimension. When momentum is also resolved, a block holds
about one momentum's share of the sector, so $D_b^{-1/2}$ and $e^{-S_a/2}$ differ by a power of $L$,
which shifts fitted exponents by a few hundredths. The sections below state which of the two they use.
The ratios and window statistics need no unfolding, and only the spectral form factors use it.

\begin{figure}[htbp]
\centering
\includegraphics[width=\textwidth]{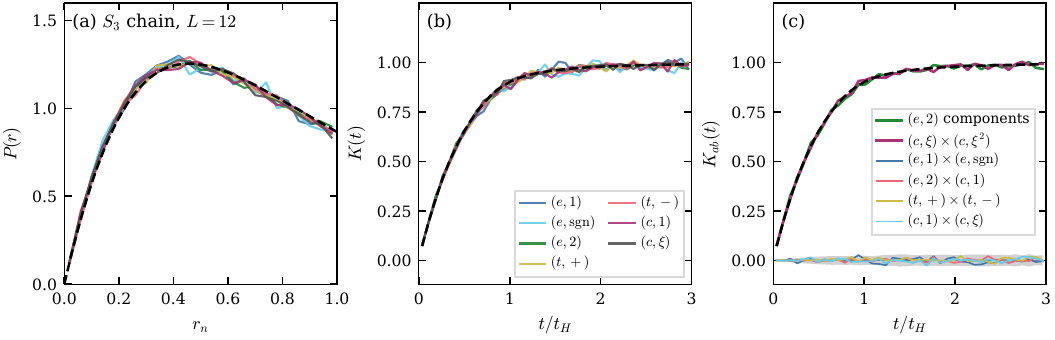}
\caption{Level statistics of the $S_3$ chain at $L=12$, against the GOE (dashed). (a)~Distribution of
the gap ratio $r_n=\min(\delta_n,\delta_{n-1})/\max(\delta_n,\delta_{n-1})$ of consecutive level
spacings $\delta_n$, pooled over the momentum and parity blocks of each sector, against the GOE surmise
of \cite{AtasBogomolnyGiraudRoux}, with the sector colors of (b). (b)~Connected spectral form factors of
the seven sectors, in bins of $t/t_H$. (c)~Pairs of sectors, eq.~\eqref{eq:sff}. The two components of
$(e,\mathbf 2)$ and the conjugate sectors $(c,\xi)$ and $(c,\xi^2)$ follow the GOE curve. The other
pairs vanish within the statistical error, shown as a band of two standard errors.}
\label{fig:sffs3}
\end{figure}

\paragraph{Level statistics.}
\label{sec:s3:levels}
Figure~\ref{fig:sffs3}a shows the distribution of the gap ratios at $L=12$, pooled over the blocks of
each sector, which follows the GOE in all seven sectors. As a further test we use the mean
adjacent-gap ratio \cite{OganesyanHuse,AtasBogomolnyGiraudRoux}, which is $0.5307$ for the GOE. At
$L=12$, from about $10^6$ level gaps, the seven sectors lie at $0.529$--$0.534$.

\paragraph{Spectral form factor.} The gap ratio probes only neighboring levels. The connected spectral
form factor probes the correlations of a spectrum at all separations. The  cross-sector version probes the independence of the spectra of different sectors. We unfold each block to unit mean level spacing with a
polynomial fit of its level staircase, so that the Heisenberg time is $t_H=2\pi$. We cover the
central $80\%$ of the block with Gaussian windows $g_j$ of width $100$ levels. For the window $j$ of a block of the sector $a$ we form the amplitude
$Z^a_j(t)=\sum_n g_j(\varepsilon^a_n)\,e^{-i\varepsilon^a_nt}$, where $\varepsilon^a_n$ are the unfolded levels.
The connected form factor of two sectors is then:
\begin{equation}
  \label{eq:sff}
  K_{ab}(t)=\frac{\overline{\mathrm{Re}\,Z^a_j(t)\,Z^{b}_j(t)^*}
  -\mathrm{Re}\,\overline{Z^a_j(t)}\;\overline{Z^b_j(t)}^{\,*}}{\overline{(N^a_jN^b_j)^{1/2}}},
  \qquad N^a_j=\sum_n g_j(\varepsilon^a_n)^2 ,
\end{equation}
where the overline denotes the average, at fixed $t$, over all the windows of all the blocks of the sector.
A block has fixed momentum and, at $k=-k$ modulo $2\pi$, fixed reflection parity, and blocks with the same
spectrum at $\pm k$ are counted once. For $a\neq b$ each block of $a$ is paired with one block of $b$, and
blocks without a partner are left out. For the two components of $(e,\mathbf 2)$ the paired blocks have the
same momentum, for $(c,\xi)$ and $(c,\xi^2)$ they have opposite momenta, and for sectors with unrelated
spectra they have the same integer $n$ in $k=2\pi(n+h)/L$. The two blocks of a pair are unfolded with the
same map and share their windows, so that equal energies enter with equal phases. For $a=b$ this is
the form factor $K(t)$ of one sector, normalized to a plateau of one.

Panels b and c of figure~\ref{fig:sffs3} show the form factors at $L=12$. In all seven sectors $K(t)$ follows the GOE curve. The
curves are averaged over bins of width $0.075$ in $t/t_H$, and their deviations from the GOE curve, at most
$0.04$, are consistent with the statistical errors.
The cross-sector form factor follows the GOE curve for the two components of $(e,\mathbf 2)$, which the
tube algebra identifies, and for $(c,\xi)$ and $(c,\xi^2)$, which complex conjugation exchanges. In both
pairs the two spectra come from separate diagonalizations and agree level by level to
$2\times10^{-12}$. For the four other pairs the cross-sector form factor vanishes within the
statistical error, where the error of each bin is taken from its scatter over the windows. Its time average
over $0.1<t/t_H<0.8$ is at most $3\times10^{-3}$ in magnitude, about one standard error.

\subsection{Neutral and dressed observables}
\label{sec:s3:matrix}

In this subsection we discuss three $S_3$-invariant observables and show that they obey the ETH in all
seven sectors, at the center of the spectrum and for $L=8,\dots,12$. The estimators and the robustness
checks are in the repository \cite{CategoricalETHNote}.

\paragraph{Three invariant observables.} An observable that preserves every sector must be invariant
under all of $S_3$, and under the twisted translation if it is to preserve the momentum. We take the
zero-momentum averages
\begin{equation}
  \label{eq:s3obs}
  O \;=\; \frac1L\sum_{n=0}^{L-1}T_x^{\,n}\,o\,T_x^{-n},\qquad
  o\in\Big\{\delta_{s_0,s_1},\ X_0+X_0^{T},\ \delta_{s_0,s_1}\delta_{s_1,s_2}\Big\}.
\end{equation}
The three operators are the bond observable $O_{\rm bond}$, with infinite-temperature mean $1/3$, the field observable
$O_{\rm field}$, the transverse field, with mean $0$, and $O_{\rm three}$, which tests whether three
neighboring colors agree and does not appear in $H_x$. Up to a multiple of the identity and a
normalization, $X_0+X_0^T$ is the only one-site operator invariant under all of $S_3$. The twisted
translation carries $o$ across the seam with the twist, so eq.~\eqref{eq:s3obs} defines the observable
in the untwisted Hilbert space and in the two twisted ones. Between momentum eigenstates the matrix elements of $O$ are those of the
local operator $o$, whose weight spreads over the whole sector, so the entropy $S$ entering the ETH ansatz is the
entropy of the full sector, all momenta included.

\paragraph{Diagonal elements.} The diagonal elements thermalize in every sector. At $L=12$ their central
averages lie at $0.3289$--$0.3292$ for $O_{\rm bond}$, at $-0.0101$ to $-0.0096$ for $O_{\rm field}$ and
at $0.1049$--$0.1051$ for $O_{\rm three}$, in all seven sectors. Between $L=10$ and $12$ the diagonal
fluctuation $\Sigma_{\rm d}$ shrinks by a factor of $0.55$--$0.59$ per added
site, against the expected $3^{-1/2}=0.577$, and the slope of $-\log\Sigma_{\rm d}$ against $S$ lies at
$0.50$--$0.56$. For a few eigenstates $O_{nn}$ lies further from $\bar O(E_n)$ than expected from Gaussian statistics. The largest $|z|$ exceeds the Gaussian reference scale $\sqrt{2\ln N}$ by $3.0$ at $L=8$, by up to
$2.3$ at $L=9$--$11$ and by at most $1.2$ at $L=12$. In absolute terms the outliers shrink with $L$, and the largest
deviation of any diagonal element of $O_{\rm bond}$ from the running mean falls from $0.10$--$0.15$ at $L=8$ and $9$ to $0.02$--$0.06$ at $L=12$, as for the Fibonacci chain.
The rare eigenstates are discussed in the repository \cite{CategoricalETHNote}.

\paragraph{Off-diagonal elements.} At fixed frequency $\omega=E_m-E_n$ the ETH~\eqref{eq:eth} states
that the root mean square of the off-diagonal elements scales as $e^{-S/2}\,|f_O(\bar E,\omega)|$, with
$f_O$ independent of the system size. We therefore fit $\log\mathrm{RMS}(O_{mn})=\mathrm{const}-p\,S$
at fixed $|\omega|$, where the ETH predicts $p=1/2$. The exponent is free of conventions, since a change
of energy unit, a rescaling of $O$ and a shift of $O$ by the identity change only the constant.

\begin{figure}[htbp]
\centering
\includegraphics[width=\textwidth]{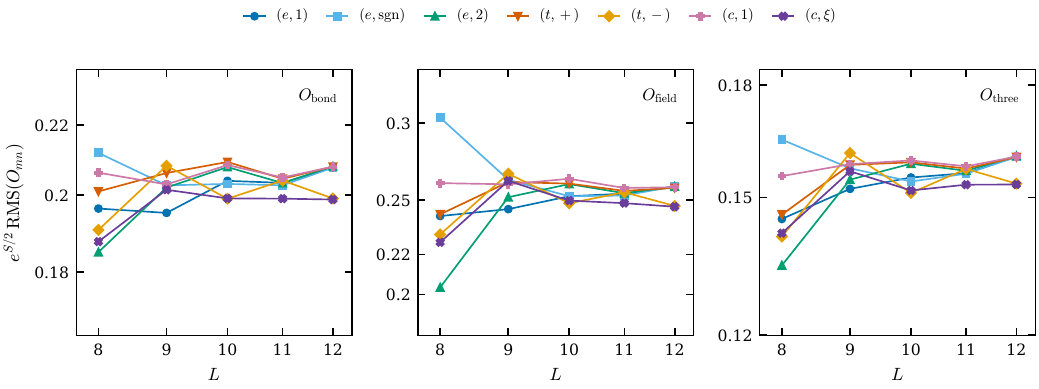}
\caption{Compensated matrix elements $e^{S/2}\,\mathrm{RMS}(O_{mn})$ in the primary window
$0.086\le|\omega|<0.232$, with $S$ the entropy of the full sector, for the seven sectors and the three
observables. The vertical axes are logarithmic.}
\label{fig:s3compensated}
\end{figure}

In the primary window $0.086\le|\omega|<0.232$, below the frequency at which the spectral function
starts to fall, the exponents fitted over $L=10$--$12$ lie at $0.48$--$0.51$ for the three observables
in all sectors, and at $0.45$--$0.53$ over $L=8$--$12$. The rescaled quantity $e^{S/2}\,\mathrm{RMS}$,
which eq.~\eqref{eq:eth} predicts to be independent of $L$, is constant within a few percent from
$L=10$ on, and the same in all sectors to $3$--$5\%$ at $L=11$ and $12$ (figure~\ref{fig:s3compensated}). The exponents do
not depend on the frequency window. In narrow windows, the central $10\%$ of each block with $\omega$
below six local level spacings, the variance ratio $\Sigma^2_{\rm d}/\Sigma^2_{\rm od}$ lies at $1.94$--$2.07$ at $L=12$, around the GOE value $2$. In the same windows the magnitude
ratio $\Gamma$ lies at $1.62$--$1.67$ for $O_{\rm bond}$ and at $1.64$--$1.77$ for the other two observables, slightly above the Gaussian value $\pi/2$, which
it approaches from above as the blocks grow (details in the repository \cite{CategoricalETHNote}).

\paragraph{Dressed observables.}
\label{sec:s3:dressed}
An invariant observable dressed by a unitary operator, implementing the symmetry, has in the
$(e,\mathbf 2)$ sector, the apparent violations of the ETH found for the dressed observables of the
type-III chain (section~\ref{sec:typeIII:eth}). Let $\ket{+,n}$ be the eigenstates of $H_e$ in
$(e,\mathbf 2)$ with $U(\sT)=+1$, and $\ket{-,n}=\tfrac{1}{\sqrt3}\big(U(\sC)-U(\sC^2)\big)\ket{+,n}$ their
degenerate partners. On the doublet $U(\sT)$ acts as $\sigma_z$ and $\tfrac{i}{\sqrt3}(U(\sC)-U(\sC^2))$
as $\sigma_y$. Since $O_{\rm bond}$ commutes with every $U(g)$, the two dressed observables factorize:
\begin{equation}
  \label{eq:s3dressed}
  D_{\sT}=U(\sT)\,O_{\rm bond}=\sigma_z\otimes O_{\Mc},\qquad
  D_{\sC}=\tfrac{i}{\sqrt3}\big(U(\sC)-U(\sC^2)\big)\,O_{\rm bond}=\sigma_y\otimes O_{\Mc},
\end{equation}
with the reduced matrix elements $(O_{\Mc})_{nm}=\braket{+,n|O_{\rm bond}|+,m}$, as $\On_z$ and $\On_x$ do in the
type-III chain. In the frame of $U(\sT)$, $D_{\sT}$ has two branches $\pm O_{\rm bond}(\bar E)$ of
diagonal elements, and $D_{\sC}$ has no diagonal elements but elements of order one, equal in magnitude to $(O_{\Mc})_{nn}$,
between the degenerate partners. The frame of $U(\sC)$ exchanges the two roles, so no frame puts both
observables in the standard form of the ETH, while the reduced operator is the same in both frames.
The partner matrix elements are the diagonal term of eq.~\eqref{eq:wecharged} between the two components of
$(e,\mathbf 2)$, with the dressing operator as the intertwiner, and the factorization
\eqref{eq:s3dressed} resolves them. At $L=8$--$12$, in the basis that diagonalizes $U(\mathsf{C})$, the matrix
elements of $D_{\mathsf{T}}$ between degenerate partners average to the thermal value
of $O_{\mathrm{bond}}$, and their ratio to the off-diagonal elements grows by a factor close to
$\sqrt3$ per site, as the ETH for $O_{\Mc}$ predicts (details in the repository
\cite{CategoricalETHNote}). The $S_3$ chain therefore shows the same mechanism as the type-III chain. In the type-III chain the apparent violations follow from an exact anomaly, unlike the violation of Ref.~\cite{Fukushima:2024projective}, which needs a field that breaks one of two projectively represented $\Z_N$ factors. The elements of order one between exactly degenerate states do not dephase, since they connect states of equal energy.
A dressed observable therefore relaxes to $O(\bar E)$ times the expectation value of the conserved intertwiner in the initial state, as found for projective representations \cite{Onoda} and as we check numerically \cite{CategoricalETHNote}. The categorical ansatz accounts for this late-time value.

\subsection{Charged operators}
\label{sec:s3:charged}

In this subsection we test the ansatz \eqref{eq:wecharged} on operators of definite tube charge in the
untwisted space, where it reduces to the non-abelian ETH with the ordinary Clebsch--Gordan coefficients
of $S_3$ \cite{Murthy}. The operators that create the twisted sectors, the analogs of the
defect-creation operator of the Fibonacci chain (section~\ref{sec:boundary}), are analyzed in the
repository \cite{CategoricalETHNote}.

\paragraph{Operators and selection rules.} With $Z=\mathrm{diag}(1,\xi,\xi^2)$ the clock operator, the
zero-momentum averages $\bar Z=\tfrac1L\sum_jZ_j$ together with $\bar Z^\dagger$ form a doublet of charge
$(e,\mathbf 2)$, with $U(\sC)\bar ZU(\sC)^\dagger=\xi^2\bar Z$ and $U(\sT)\bar ZU(\sT)=\bar Z^\dagger$.
Their real combinations are proportional to the averages of the color order parameter
$\ket{0}\bra{0}-\tfrac13$ and of its partner. The zero-momentum average $i\bar A$ of $iA$, with $A=X_0-X_0^{T}$, has charge
$(e,\mathrm{sgn})$. The fusion rules $(e,\mathbf 2)\otimes(e,\mathbf 2)=(e,\mathbf 1)\oplus
(e,\mathrm{sgn})\oplus(e,\mathbf 2)$ and $(e,\mathrm{sgn})\otimes(e,\mathbf 2)=(e,\mathbf 2)$ fix the
channels: $\bar Z$ connects $(e,\mathbf 2)$ with $(e,\mathbf 1)$, with $(e,\mathrm{sgn})$, and the two
components of $(e,\mathbf 2)$ with each other, and $i\bar A$ connects $(e,\mathbf 1)$ with
$(e,\mathrm{sgn})$ and each component of $(e,\mathbf 2)$ with itself. All forbidden channels vanish to
$10^{-15}$, and the Wigner--Eckart relations between the components of the doublet hold to $10^{-15}$.

\paragraph{Normalization.} Let $P_a$ project onto one component
$W_a$ of an $S_3$ representation of dimension $d_a$. At infinite
temperature we average over all pairs of states in $W_a$ and $W_b$,
\begin{equation}
  \label{eq:s3kappa}
  \kappa_{a\to b}
  =\frac{\sum_{m,n}|\langle b,n|O|a,m\rangle|^2}{\dim W_a\,\dim W_b}
  =\frac{\|P_b O P_a\|_F^2}{\dim W_a\,\dim W_b}
  \simeq \frac{6\|O\|_F^2}{3^{2L}}\,
  \frac{|\mathrm{CG}_{a\to b}|^2}{d_b},
\end{equation}
where $\mathrm{CG}_{a\to b}$ is the $S_3$ Clebsch--Gordan
coefficient for coupling $O$ to component $a$ to give $b$.

Only the last step uses the large-$L$ limit. Inserting the
projectors \eqref{eq:S3projector} gives traces of the form
$\mathrm{Tr}[U(g)O U(h)O^\dagger]$, where $O$ is the zero-momentum part of a one-site operator.
In each term of the sum over positions, the two insertions act on at most two sites. At every
other site the trace counts the colors fixed by $gh$, three for
the identity, one for a transposition and none for a three-cycle.
Thus only $h=g^{-1}$ contributes to leading order. Schur
orthogonality then gives
$\|P_b O P_a\|_F^2\simeq(d_a/6)\|O\|_F^2|\mathrm{CG}_{a\to b}|^2$.
Since $\dim W_a\simeq 3^L d_a/6$, the factor $d_a$ cancels,
leaving $1/d_b$. This is eq.~\eqref{eq:kappa} in the isotopy
normalization,
$|C^{\,\nu}_{W_a\to W_b}|^2\propto
|\mathrm{CG}_{a\to b}|^2(d_a/d_b)^{1/2}$.

For $\bar Z$ the squared CG coefficient is $1/2$ from the $\xi$
component to either singlet and $1$ from the $\xi^2$ component
to the $\xi$ component. Dividing by $d_b$ gives $1/2$ in all
three cases. For $i\bar A$ we obtain $1$ between the singlets
and $1/2$ within each component of the doublet.

Keeping all terms in the trace gives the exact ratios at finite
$L$. With $m=3^{L-1}$, the three weights of $\bar Z$, in the
order above with the trivial representation first, are in the
ratios $(m+L)/(m+1)$, $(m-L)/(m-1)$ and $1$. Their relative
spread (range divided by the mean) falls from $2.4\times10^{-3}$
at $L=9$ to $1.2\times10^{-4}$ at $L=12$. The ratio for
$i\bar A$ is $2m^2/(m^2-1)$. These ratios are independent of
the Hamiltonian. We next test whether they persist at fixed
frequency, as sector blindness predicts.

\paragraph{Sector blindness.} To test sector blindness without a normalization convention we divide
the mean squared matrix element of each channel by its $\kappa_{a\to b}$, which carries the
Clebsch--Gordan normalization. Sector blindness predicts that
$Q_{a\to b}(\omega)=\overline{|O_{mn}|^2}(\omega)/\kappa_{a\to b}$ is one function of $\omega$ for all
channels of one operator. At $L=12$, comparing the channels at equal $\omega$, the channels
$(e,\mathbf 2)\to(e,\mathbf 1)$ and $(e,\mathbf 2)\to(e,\mathrm{sgn})$ of $\bar Z$ agree to $3\%$ across
the measured frequency bins, and the two channels of $i\bar A$ to about $4\%$. The channel between the two components of
$(e,\mathbf 2)$ converges more slowly. Relative to $(e,\mathbf 2)\to(e,\mathbf 1)$ it carries more weight
below $\omega\approx0.1$ and less near $\omega\approx0.3$, by factors of $1.12$ and $0.93$ at $L=12$, down
from $1.34$ and $0.87$ at $L=10$, and it agrees above $\omega\approx0.5$. The ratios $\Gamma_{O}$ of all
channels lie at $1.61$--$1.63$ at $L=12$, as for the neutral observables.

\paragraph{The diagonal term.} Fusion allows a diagonal term in the channels from $(e,\mathbf 2)$ to
itself, for $i\bar A$ within one component and for $\bar Z$ between a state of one component and its partner in the
other. We find no smooth part above the fluctuations, as expected from locality.
At $L=12$ the mean of the diagonal elements is $-6.5\times10^{-4}$ for $i\bar A$ and $2.6\times10^{-4}$
for $\bar Z$, against root mean squares of $0.027$ and $0.0084$. The root mean square is $1.46$ times
that of the off-diagonal elements at small $\omega$, close to the ratio $\sqrt2$ of the GOE fluctuation
term.

\FloatBarrier
\section{Non-invertible symmetry: the Fibonacci chain}
\label{sec:model}

The Fibonacci category $\Fib$ has two simple objects $\{\mathbf 1, \tau\}$ with the single nontrivial fusion rule $\tau\otimes\tau = \mathbf 1 \oplus \tau$, which fixes the quantum dimension $d_\tau = \phigold=\frac{1+\sqrt{5}}{2}$. This symmetry cannot be obtained by gauging a finite group, with or without an anomaly, since the quantum dimensions of every fusion category obtained in that way are integers, by Corollary~8.43 of~\cite{Etingof:2002vpd}. The only non-trivial $F$-symbol is the $2\times2$ matrix
\begin{equation}
  \label{eq:Fdata}
  F^{\tau\tau\tau}_{\tau} \;=\;
  \begin{pmatrix} \phigold^{-1} & \phigold^{-1/2} \\
                  \phigold^{-1/2} & -\phigold^{-1} \end{pmatrix}
\end{equation}
in the $(\mathbf 1, \tau)$ basis of the internal channel. The braiding is fixed by the two $R$-phases\footnote{These are the complex conjugates of the usual choice, so that $d_\tau^{-1}\sum_c d_c R^{\tau\tau}_c=e^{-4\pi i/5}$ is the conjugate of the usual topological spin of $\tau$. The phases we list as topological spins, in table~\ref{tab:sectors} and elsewhere, are the eigenvalues of the monodromy $\Ttw^{L}$ of eq.~\eqref{eq:monodromy}, and the labels $(\tau,\mathbf 1)$ and $(\mathbf 1,\tau)$ follow them. Complex conjugation exchanges the two conventions together with $W_2$ and $W_3$.} $R^{\tau\tau}_{\mathbf 1} = e^{4\pi i/5}$ and $R^{\tau\tau}_{\tau} = e^{-3\pi i/5}$. Every operator in this section is built from this categorical data alone. 
By \eqref{eq:tubealgebra} a lasso is a line $a$ wrapped around the ring with a junction in
$\mathrm{Hom}(a\otimes x,y\otimes a)$, and for $\Fib$ there are seven of them. Two act within the periodic chain, the
identity and the wrapped $\tau$ line. Three act within the twisted chain, the identity and two in which a wrapped $\tau$
line crosses the defect. One maps the periodic chain to the twisted chain, and one maps back. The tube algebra is
therefore seven-dimensional, and it decomposes as $\Tube=\mathbb C^3\oplus{\rm Mat}_2$. The three one-dimensional
representations are the anyons $(\mathbf 1,\mathbf 1)$, $(\tau,\mathbf 1)$ and $(\mathbf 1,\tau)$. The two-dimensional one is
$(\tau,\tau)$, with one component in the periodic chain and one in the twisted chain, and the ${\rm Mat}_2$ block contains
the intertwiners between them. For a hands-on discussion of the Fibonacci tube algebra we refer to \cite{FerragattaVanRees}. Our lattice construction builds on lattice realizations of topological defects and shifted translations in anyonic and RSOS chains \cite{BuicanGromov,AMF,Belletete,Sinha}, on the projectors of \cite{FerragattaVanRees} onto the representations of the Fibonacci tube algebra, and on the tube algebra of symmetries given by matrix product operators \cite{LDV}.

The chain has a Fibonacci anyon $\tau$ on each of its $L$ sites. A single anyon has no states of its own. The
states of the chain instead record how the anyons fuse, one after the other, around the ring. Each link $i$ carries a
label $x_i\in\{\mathbf 1,\tau\}$, the result of fusing $x_{i-1}$ with the anyon on site $i$. Since
$\mathbf 1\otimes\tau=\tau$, a label $\mathbf 1$ is always followed by $\tau$, and this is the only constraint. The allowed
labelings form an orthonormal basis. There are $F_{L-1}+F_{L+1}$ of them, with $F_n$ the Fibonacci numbers and
$F_1=F_2=1$. This number grows as $\phigold^L$, so each anyon contributes a factor of its quantum dimension
$d_\tau=\phigold$. Local operators are
morphisms of the category acting on a few consecutive links, combinations of the $F$-moves that
rearrange the fusion tree.

\subsection{The untwisted sector}
The Hamiltonian of the untwisted sector is the periodic golden chain \cite{Feiguin} with a
next-nearest-neighbor perturbation:
\begin{equation}
  \label{eq:H}
  H(\lambda) \;=\; -\sum_{i=1}^{L} \Pi^{(1)}_i
  \;+\; \frac{\lambda}{2} \sum_{i=1}^{L}
  \left( \Pi^{(1)}_i \Pi^{(1)}_{i+1} + \Pi^{(1)}_{i+1} \Pi^{(1)}_i \right),
\end{equation}
where $\Pi^{(1)}_i$ projects anyons $(i,i+1)$ onto their identity fusion channel. An $F$-move rotates
$(x_{i-1}, x_i, x_{i+1})$ into the basis in which the two anyons fuse to a definite channel, the
identity channel is kept, and the inverse $F$-move returns to the link basis:
\begin{equation}
  \label{eq:eF}
  \big(\Pi^{(1)}_i \big)_{x'_i,\, x_i}
  \;=\;
  \big[F^{x_{i-1}\tau\tau}_{x_{i+1}}\big]_{x_i\,\mathbf 1}
  \big[F^{x_{i-1}\tau\tau}_{x_{i+1}}\big]_{x'_i\,\mathbf 1},
\end{equation}
diagonal in every other link. Throughout we work at the chaotic point $\lambda = 1.25$, with the
integrable golden chain $\lambda=0$ as contrast, and at even $L$. The chain is integrable also at
$\lambda=2$, where, with the Temperley--Lieb generators $e_i=\phigold\,\Pi^{(1)}_i$,
$\phigold^2H(2)=\sum_i(\{e_i,e_{i+1}\}-\phigold\,e_i)$ is the integrable Hamiltonian of eq.~(2.18) of
Ref.~\cite{IkhlefJacobsenSaleur}. The symmetries of the untwisted
periodic chain are translations $T$, parity, and the lasso $\Wt$ \cite{FerragattaVanRees}, the
$\tau$-line wrapped around the spatial circle at a fixed time\footnote{We reserve the term defect for a
line localized on the chain and extended in time, a twisted boundary condition. The conserved charge
$\Wt$ is by contrast a symmetry operator, a $\tau$-line wrapped around the spatial circle at a fixed
time.}. We write the lasso actions as $\mathcal{L}^{d,c}_{y\leftarrow x}:\mathcal H_x\to\mathcal H_y$,
following \cite{FerragattaVanRees}, where the simple lines $c,d$ specify the
network.
The lasso $\Wt$ commutes with $H$, since we can slide a line past any $F$-move and so past every term of $H$. Two wrapped lines
fuse as $\tau\otimes\tau=\mathbf 1\oplus\tau$, which gives $\big(\Wt\big)^2=\mathbf 1+\Wt$. The eigenvalues $w$ therefore obey
$w^2=1+w$. They are $\phigold$, with multiplicity $F_{L-1}$, and $-1/\phigold$, with multiplicity $F_{L+1}$, and they split
the periodic chain into the sectors $W_+$ and $W_-$. Neither eigenvalue has unit modulus, so the lasso is non-unitary.
Taking the adjoint replaces the wrapped line by its dual. Since $\tau$ is self-dual, $\Wt$ is Hermitian. In the link basis it is the matrix product operator
\begin{equation}
  \label{eq:Wexplicit}
  \big(\Wt\big)_{\{y\},\{x\}} \;=\; \prod_{i=1}^{L}
  \big[F^{\,\tau\,x_{i-1}\,\tau}_{\;y_i}\big]_{y_{i-1}\,x_i},
\end{equation}
the parallel transport of a probe $\tau$ anyon once around the ring, fusing through each anyon in turn,
whose two ends meet at the initial link and fuse into the vacuum channel.
The operator fuses the probe line into the path, and so replaces each label $x_i$ by a label $y_i$ in $\tau\otimes x_i$.

\subsection{The twisted sector}
To construct the $\tau$-twisted sector we fuse a marked defect $\tau$ into the chain at a location we call  the seam, which
gives a chain of $L+1$ links. This extra $\tau$ marks the place where the defect line
crosses the chain, and it is not one of the physical anyons. Since the line is topological it should not interact with its
neighbors. The two physical anyons on either side of it should interact instead as if they were next to each other. To write this interaction we braid one of them past the defect, act with the same projectors as in the bulk,
and braid it back. We obtain all the terms at once if we take the terms $h_0$ at one place away from the seam, and
translate them around the ring with a translation that leaves the defect in place. The Hamiltonian is then the orbit sum\footnote{At $\lambda=0$ this Hamiltonian
is the golden-chain instance of the defect anyonic chains of Bellet\^ete et al.\ \cite{Belletete}, and
the analog of the RSOS seam term of Sinha et al.\ \cite{Sinha}.}
\begin{equation}
  \label{eq:Htw}
  \Htw(\lambda) \;=\; \sum_{n=0}^{L-1} \Ttw^{\,n}\, h_0\, \Ttw^{-n},
  \qquad
  h_0 = -\Pi^{(1)}_1 + \tfrac{\lambda}{2}
  \big(\Pi^{(1)}_1 \Pi^{(1)}_2 + \Pi^{(1)}_2 \Pi^{(1)}_1\big),
\end{equation}
where $h_0$ acts on the chain with the defect present and $\Ttw = {\check R_0}\,T_{\rm cyc}$ is the
twisted translation \cite{AMF,Sinha}. The cyclic shift
$T_{\rm cyc}\ket{x_0\, x_1 \cdots x_{L}} = \ket{x_{L}\, x_0 \cdots x_{L-1}}$ translates the physical
anyons but drags the seam along with them, and the braiding $\check R_0$, $R^{\tau\tau}$ represented on
the link basis, undoes the drag\footnote{\label{fn:chirality}Braiding and its inverse, the defect
passing under or over the physical anyon, are distinct operations. Choosing one introduces a chirality
into the construction, which has to be made consistently on each link. Globally the choice is a
convention. Complex conjugation $\Theta$ exchanges the two global choices,
and so does the reflection $\mathcal R$, so their product, the $\CRT$ symmetry of
section~\ref{sec:fib:chaos}, preserves each.}. The product therefore translates
the physical chain by one site while holding the seam fixed, and it is an exact symmetry of
eq.~\eqref{eq:Htw}. 
After $L$ steps the chain has made a full turn. In the periodic chain a full turn does nothing, $T^L=\mathbf 1$. In
the twisted chain it takes the defect once around the ring, past every physical anyon, and back to the seam. The operator
$\Ttw^L$ that does this is called the monodromy. On the states of an anyon it is a phase, the topological spin of the
anyon, just as $T_x^L=U(x)$ is in the $S_3$ chain of Section~\ref{sec:s3:model}. The wrapped line \eqref{eq:Wexplicit} also
goes once around the ring, but it is an extra $\tau$ line that we fuse into the chain. In the monodromy the defect itself
moves, and it crosses the anyons. Using $T_{\rm cyc}^{L+1}=\mathbf 1$ we find
\begin{equation}
  \label{eq:monexplicit}
  \Ttw^{L} \;=\; {\check R_0\, \check R_1 \cdots \check R_{L-1}}\,
  T_{\rm cyc}^{-1},
  \qquad
  {\check R_j} \;=\; R^{\tau\tau}_{\mathbf 1}\, \Pi^{(1)}_j
  \;+\; R^{\tau\tau}_{\tau}\,\big(\mathbf 1 - \Pi^{(1)}_j\big),
\end{equation}
where each $\check R_j \equiv F^{-1}\,{\rm diag}\bigl(R^{\tau\tau}_{\mathbf 1},R^{\tau\tau}_{\tau}\bigr)\,F$
is $R^{\tau\tau}$ written in the computational basis at link $j$. It decomposes the twisted chain into
the three sectors $W_1$, $W_2$, $W_3$:
\begin{equation}
  \label{eq:monodromy}
  \Ttw^{L} \;=\; P_1 + e^{4\pi i/5}\, P_2 + e^{-4\pi i/5}\, P_3,
  \qquad
  {\rm rank}\,(P_1,P_2,P_3) = (F_{L+1}, F_L, F_L).
\end{equation}
These are the sectors that we expect. By \eqref{eq:wecompmorph} the anyon $(a,b)$ has a component in $\mathcal H_y$ when
the line $y$ appears in $a\otimes b$. The line $\tau$ appears for $(\tau,\mathbf 1)$, $(\mathbf 1,\tau)$ and $(\tau,\tau)$, so the
twisted chain has three sectors, with topological spins $e^{4\pi i/5}$, $e^{-4\pi i/5}$ and $1$. The line $\mathbf 1$ appears for
$(\mathbf 1,\mathbf 1)$ and $(\tau,\tau)$, so the periodic chain has two.
Since $\Ttw^{L}$ is an order-five phase, $\Ttw$ has order $5L$, and the fractional part of its momentum
is the topological spin of the anyon of the sector. The $P_i$ are the minimal central idempotents of
the $\tau$-twisted block of the tube algebra and therefore coincide with those constructed in
\cite{FerragattaVanRees}. Table~\ref{tab:sectors} collects the five sectors. The twisted sector $W_1$
and the untwisted sector $W_-$ are related by an intertwiner and hence predicted to be isomorphic, which
we verify below. As with the doublets of the type-III chain, the two components are exactly
isospectral, but here they lie in two different Hilbert spaces, and the intertwiner is built from the
non-invertible $\tau$ line. 
It is the one lasso that maps $\mathcal H_{\mathbf 1}$ to $\mathcal H_\tau$. This is a $\tau$ line wrapped once around the ring, whose two ends meet at a junction with a third $\tau$ line. The third line starts at the junction and runs forward in time, and it is the defect of the twisted chain. Such a junction exists because $\tau\otimes\tau$ contains $\tau$. The lasso annihilates $W_+$, since the anyon $(\mathbf 1,\mathbf 1)$ has no component in the twisted chain. We normalize it to a partial isometry $E_{21}$, with $E_{12}=E_{21}^\dagger$ and $P_-$ the projector onto $W_-$. It satisfies
\begin{equation}
  \label{eq:intertwinerprops}
  E_{12}E_{21}=P_-,\qquad E_{21}E_{12}=P_1,\qquad
  E_{21}\,H_{\rm untw}=\Htw\,E_{21},\qquad
  E_{21}\,O=O^{\rm tw}\,E_{21}
\end{equation}
for every neutral observable $O$ and its twisted counterpart (section~\ref{sec:obs}). These relations
imply the identity between $W_-$ and $W_1$ that we check in section~\ref{sec:crosssector}. On the lattice $E_{21}$ is a
translation-covariant network built from the defect-creation operator of section~\ref{sec:string}, with
no adjustable parameter, and it satisfies these relations to $2\times10^{-10}$ or better at
$L=6$--$12$. Its explicit form, and figures of the other constructions of this section, are in the
repository \cite{CategoricalETHNote}.

\begin{table}[t]
\centering
\begin{tabular}{lcccl}
\hline\hline
$Z(\Fib)$ anyon $\mu$ & $d_\mu$ & spin $\theta_\mu$ & dimension &
realization \\
\hline
$(\mathbf 1,\mathbf 1)$ & $1$ & $1$ & $F_{L-1}$ &
untwisted $W_+$ \\
$(\tau,\tau)$ & $\phigold^2$ & $1$ & $F_{L+1}$ each &
untwisted $W_-$ and twisted $W_1$ \\
$(\tau,\mathbf 1)$ & $\phigold$ & $e^{4\pi i/5}$ & $F_L$ &
twisted $W_2$ \\
$(\mathbf 1,\tau)$ & $\phigold$ & $e^{-4\pi i/5}$ & $F_L$ &
twisted $W_3$ \\
\hline\hline
\end{tabular}
\caption{The four anyons of the Drinfeld center $Z(\Fib) = \Fib\boxtimes\overline{\Fib}$ and the
tube-algebra blocks that realize them: quantum dimension $d_\mu$, topological spin $\theta_\mu$, sector
dimension (Fibonacci counts), and realization. The $(\tau,\tau)$ anyon is realized twice, in the
untwisted $W_-$ and the twisted $W_1$ blocks, related by an intertwiner of the tube algebra.}
\label{tab:sectors}
\end{table}

The twisted translation transports the projectors covariantly, $\Ttw \Pi^{(1)}_i \Ttw^{-1} =
\Pi^{(1)}_{i+1}$, with the projectors at the seam defined by this transport. Away from the seam $\Ttw$ merely relabels links, and at the seam the braid carries the defect through the crossing consistently.

\FloatBarrier
\subsection{Chaos in every sector}
\label{sec:fib:chaos}
\label{app:stats}

In this subsection we establish that the perturbed Fibonacci chain at $\lambda=1.25$ is chaotic in every
tube-algebra sector, with the integrable golden chain $\lambda=0$ used as contrast\footnote{In
\cite{ODea} it was observed that an unresolved non-invertible symmetry can be detected using spectral
statistics. Here we resolve that symmetry.}. The full analysis and code, including the fidelity
susceptibility of the eigenvectors, is in the repository \cite{CategoricalETHNote}.

In addition to the tube algebra we resolve translation, and we compute the spectrum and every eigenstate
inside a single momentum block. The reflection $\mathcal R$ maps $k\to-k$ and pairs the blocks at $k$ and $-k$ into
exact copies, of which we keep one. On the twisted chain the reflection and complex conjugation each reverse the crossing convention at
the seam (footnote~\ref{fn:chirality}), so neither is a symmetry, but their product is. The conjugate
chiral sectors $W_2$ and $W_3$ are nevertheless exactly isospectral, with $W_2$ at momentum $k$
matching $W_3$ at $-k$. The antiunitary
combination $\mathcal R\Theta$, a $\CRT$ symmetry,\footnote{The reflection $\mathcal R$ supplies R, and
$\Theta$ supplies time reversal (T) together with the chiral anyon conjugation (C). The anyons at issue
are self-conjugate, so C acts trivially and $\mathcal R\Theta$ here coincides with reflection--time
reversal.} acts within each block, thereby fixing the symmetry class to be GOE instead of splitting the
block. Only at the two self-conjugate momenta does parity become a unitary symmetry of a block, which we
then resolve as well.

\paragraph{Level statistics.} The mean adjacent-gap ratio \cite{OganesyanHuse,AtasBogomolnyGiraudRoux},
pooled over the momentum blocks of each sector, converges to the GOE value $0.5307$ in all five sectors.
At the largest sizes it is $0.5312(5)$ and $0.5303(3)$ for the untwisted $W_+$ and $W_-$ at $L=30$, and
$0.5309(9)$ and $0.5307(5)$ for the twisted $W_1$ at $L=26$ and the chiral pair at $L=28$. Resolving
parity in the self-conjugate blocks is necessary: leaving it unresolved in $W_1$ gives $0.5202$ at
$L=22$, and resolving it restores $0.5301(21)$. The spectra of $W_-$ and $W_1$ agree level by level
within $10^{-13}$ over the entire spectrum, at every $L$ and $\lambda$ we tested, as the
intertwiner predicts.

\begin{figure}[htbp]
\centering
\includegraphics[width=\textwidth]{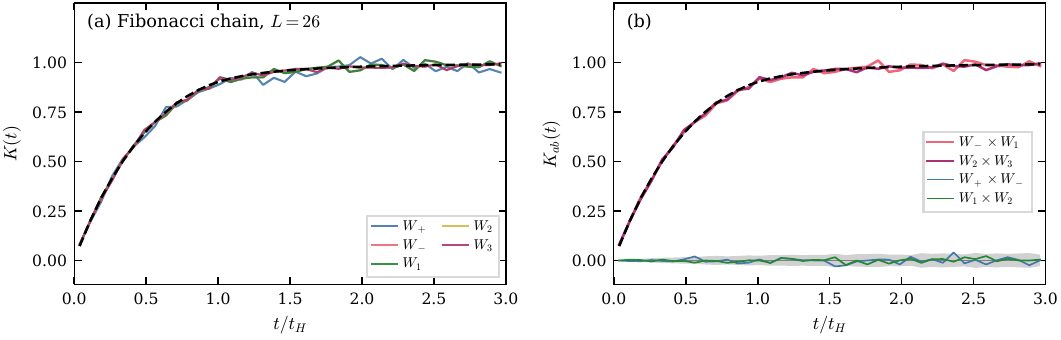}
\caption{Connected spectral form factors of the Fibonacci chain at $L=26$, in bins of $t/t_H$, against
the GOE curve (dashed). (a)~The five sectors. (b)~Pairs of sectors, eq.~\eqref{eq:sff}. The pairs
related by the tube algebra ($W_-$ and $W_1$) or with complex-conjugate topological spins ($W_2$ and $W_3$) follow the
GOE curve. The other pairs vanish within the statistical error, shown as a band of two standard
errors.}
\label{fig:sfffib}
\end{figure}

\paragraph{Spectral form factor.} Figure~\ref{fig:sfffib} shows the form factors of
eq.~\eqref{eq:sff} at $L=26$. In all five sectors $K(t)$ follows the GOE curve, and the deviations of
the binned curves from it, at most $0.06$, are consistent with the statistical errors. The cross-sector form factor
follows the GOE curve for $W_-$ and $W_1$, which the tube algebra identifies, and for $W_2$ and $W_3$,
whose topological spins are complex conjugate. The spectra of both pairs agree level by level within
$10^{-13}$. For $W_+\times W_-$ and $W_1\times W_2$ the cross-sector form factor vanishes within the
statistical error, with an average over $0.1<t/t_H<0.8$ of at most $3\times10^{-3}$ in magnitude,
about one standard error. The form factor also detects a symmetry left unresolved. Merging the $W_+$
and $W_-$ blocks of each momentum, as a diagonalization without the lasso would leave them, gives
$K=0.82$ at $t=t_H/2$, where the GOE curve is at $0.64$, while two independent GOE spectra of the same sizes give $0.83$.

\FloatBarrier
\section{Neutral operators in the Fibonacci chain}
\label{sec:operators}
\label{sec:superselection}

In this section we test the categorical ETH for the neutral operators of the Fibonacci chain. 
A more elaborate analysis, including the integrable point, rare eigenstates, non-local neutral operators and a
real-time check, is in the repository \cite{CategoricalETHNote}.

Every local projector $\Pi^{(1)}_i$ is a morphism of the category, so it commutes with sliding the probe
anyon of eq.~\eqref{eq:Wexplicit} past it. It therefore commutes with the lasso $\Wt$, with the monodromy
$\Ttw^L$ in the twisted chain, and with the full tube algebra. Local operators are thus neutral and have
no matrix elements between different sectors, unlike the local charged operators of an ordinary symmetry
or of the type-III chain, such as $Z_1$. Within a sector the ETH~\eqref{eq:eth} applies with the sector
entropy $S_a(\bar E)$, and the smooth functions coincide for sectors related by intertwiners
(section~\ref{sec:crosssector}), and we expect from locality that they become indistinguishable for all sectors at large $L$.

\subsection{The observables}
\label{sec:obs}

We take zero-momentum observables, the orbit averages of the three simplest independent local
operators \cite{MondainiRigol,LeBlond}:
\begin{equation}
  \label{eq:obs}
  \Oeps = \frac{1}{L}\sum_{i} \Pi^{(1)}_i,
  \qquad
  \Oc = \frac{1}{L}\sum_{i} \Pi^{(1)}_i \Pi^{(1)}_{i+2},
  \qquad
  \Oj = \frac{i}{L}\sum_{i} \big[ \Pi^{(1)}_i,\, \Pi^{(1)}_{i+1} \big].
\end{equation}
$\Oeps$ is the identity-channel density, the energy density of the integrable golden chain, $\Oj$ is
the energy current of the golden chain, conserved at $\lambda=0$, and $\Oc$ is a generic operator, not conserved at
$\lambda=0$ and absent from the deformed Hamiltonian. All three are non-conserved at $\lambda=1.25$ and
commute with $\Wt$. On the twisted chain the same operators are transported by the twisted translation:
\begin{equation}
  \label{eq:obstw}
  O^{\rm tw} \;=\; \frac{1}{L}\sum_{n=0}^{L-1}
  \Ttw^{\,n}\, o \, \Ttw^{-n},
  \qquad o \in \big\{ \Pi^{(1)}_1,\; \Pi^{(1)}_1 \Pi^{(1)}_3,\;
  i[\Pi^{(1)}_1, \Pi^{(1)}_2] \big\},
\end{equation}
which commute with $\Ttw$ and are therefore zero-momentum observables as well.

\subsection{Diagonal and off-diagonal ETH}
\label{sec:results}

Every sector obeys the GOE-class ETH, with smooth functions that depend only weakly on the sector.
Table~\ref{tab:summary} collects the diagnostics of Section~\ref{sec:s3:sectors} at the largest
sizes. Only the momentum blocks $k=1,\dots,\lceil L/2\rceil-1$ enter, since the blocks at $-k$ are mirror
copies and those at $k=0,\pi$ are reducible under parity (section~\ref{app:stats}). The diagonal
fluctuation $\Sigma_{\rm d}$, computed per sector by pooling its momentum blocks,
collapses for all sectors and all three observables onto $\Sigma_{\rm d}\simeq0.3\,D_b^{-1/2}$, with a
fitted exponent of $-0.48$ for $\Oc$ and a common prefactor. At the integrable point the non-conserved $\Oc$ falls
only as $D_b^{-0.14}$, consistent with weak ETH \cite{Alba,LeBlond}. For each observable we pool the periodic
and twisted blocks separately. The largest deviation $\max|z|$ stays close to the Gaussian reference scale
$\sqrt{2\ln N}$, exceeding it by at most $1.3$ at $L=24$--$30$, and the largest value of $\lvert O_{nn}-\bar O(E_n)\rvert$ falls from $0.11$--$0.16$ at $L=16$ to $0.013$--$0.015$ at
$L=30$, as the strong ETH requires. The off-diagonal elements
are Gaussian, with $\Gamma$ at $\pi/2$ within a few percent over the two decades of $\omega$ we resolve,
and the variance ratio approaches the GOE value $2$ in every sector.

\begin{table}[htbp]
\centering
\small
\begin{tabular}{llccc}
\hline\hline
observable & family & $\Sigma^2_{\rm d}/\Sigma^2_{\rm od}$ &
$\Gamma$ (small $\omega$) & $\Sigma_{\rm d}\sqrt{D_b}$ \\
\hline
$\Oeps$ & untw $W_-$, $L{=}30$      & $2.02(9)$  & $1.613(22)$ & $0.34$ \\
        & untw $W_+$, $L{=}30$      & $2.04(7)$  & $1.575(15)$ & $0.34$ \\
        & tw $W_2{=}W_3$, $L{=}28$  & $2.08(3)$  & $1.573(9)$  & $0.34$ \\
$\Oc$   & untw $W_-$, $L{=}30$      & $1.99(6)$  & $1.545(16)$ & $0.29$ \\
        & untw $W_+$, $L{=}30$      & $2.07(7)$  & $1.560(15)$ & $0.29$ \\
        & tw $W_2{=}W_3$, $L{=}28$  & $2.01(3)$  & $1.574(7)$  & $0.30$ \\
        & untw $W_-$, $L{=}20$, $\lambda{=}0$ & $147(23)$ & $7.50(15)$ & $0.37$ \\
$\Oj$   & untw $W_-$, $L{=}30$      & $2.16(10)$ & $1.532(23)$ & $0.29$ \\
        & untw $W_+$, $L{=}30$      & $2.00(5)$  & $1.593(14)$ & $0.29$ \\
        & tw $W_2{=}W_3$, $L{=}28$  & $2.01(3)$  & $1.580(9)$  & $0.29$ \\
\hline\hline
\end{tabular}
\caption{Pooled diagnostics at the largest sizes, untwisted $L=30$, twisted $L=28$, blocks of size $D_b$
up to $\sim 4.5\times10^4$. The reference values are a ratio of $2$ and $\Gamma = \pi/2 \simeq 1.571$ for
GOE, and a ratio of $1$ and $\Gamma = 4/\pi \simeq 1.273$ for GUE. The last column is the 
diagonal fluctuation $\Sigma_{\rm d}$ rescaled by $\sqrt{D_b}$, a size- and sector-independent
number of order one for a thermal sector.}
\label{tab:summary}
\end{table}

\paragraph{Sector blindness.} No local operator can measure the topological charge, so up to the
density of states of each sector the smooth functions should not depend on the sector. The binned
diagonal curves $\Oc(\bar E)$ of the untwisted $W_-$ and the three twisted sectors coincide at $L=26$,
exactly for $W_-$ and $W_1$, which the intertwiner relates, and for $W_2$ and $W_3$, which are paired by
conjugation, and within the statistical error between the two pairs. There is one exception. For the current $\Oj$ the splitting between $W_+$ and $W_-$ decays only
slowly with $L$ (see the repository \cite{CategoricalETHNote}), so it remains statistically significant at
the sizes we reach. It may come from the nearby integrable points, the golden chain at $\lambda=0$, where $\Oj$ is the
energy current, and the point $\lambda=2$, which is closer to our working point.

\subsection{Exact cross-sector identities}
\label{sec:crosssector}

The tube algebra ties the twisted sector $W_1$ to the untwisted sector $W_-$ exactly. On their face these
are two different chaotic many-body systems, with different Hilbert spaces and different Hamiltonian
matrices, and the ETH would model their matrix elements by independent pseudo-random amplitudes $R_{mn}$.
The intertwiner of eq.~\eqref{eq:intertwinerprops} dictates instead that they coincide. This tests the
identification of the two sectors and the construction of the operators in the twisted chain, more
sensitively than the isospectrality of the two sectors. We compare each momentum block of $W_1$ with the
block of $W_-$ at the same momentum, order the matrix elements of both by energy, and compare their
magnitudes, which do not depend on the phases of the eigenvectors. For the three observables $\Oeps$, $\Oc$
and $\Oj$ we find, in every momentum block,
\begin{equation}
  \label{eq:mat2result}
  \big|\,O^{\rm tw}_{mn}\,\big|_{W_1}
  \;=\;
  \big|\,O^{\rm untw}_{mn}\,\big|_{W_-}
  \qquad\text{for all } m,n.
\end{equation}
This is an exact lattice statement at finite $L$, and it holds at every system size we tested, to
$3\times10^{-14}$ up to $L=12$ and to $3\times10^{-11}$ up to $L=18$. The identity extends beyond these
observables and beyond magnitudes\footnote{We add four further observables, three-site products and the
range-$3$ and range-$4$ correlators. With one choice of phase for each eigenvector, all matrix elements of
the seven observables agree between the two blocks, to $4\times10^{-14}$ at $L=8$, $10$ and $12$. At opposite
momenta the magnitudes still agree, by reflection, but no choice of phases aligns the matrix elements.}.

The sectors $W_2$ and $W_3$ belong to different anyons, so no intertwiner relates them. They are exchanged
by complex conjugation, combined with a unitary that restores the crossing convention at the seam. This
antiunitary map commutes with every projector $\Pi^{(1)}_i$ and with $\Ttw$, so it takes $W_2$ at momentum
$k$ to $W_3$ at momentum $-k$, and we find $|O^{(2)}_{mn}|=|O^{(3)}_{mn}|$ between these blocks to
$10^{-12}$. The diagonal elements of $\Oeps$ and $\Oc$ are equal in the two blocks, and those of the
current $\Oj$ have opposite signs.

\subsection{The spectral function}

\begin{figure}[htbp]
\centering
\includegraphics[width=\textwidth]{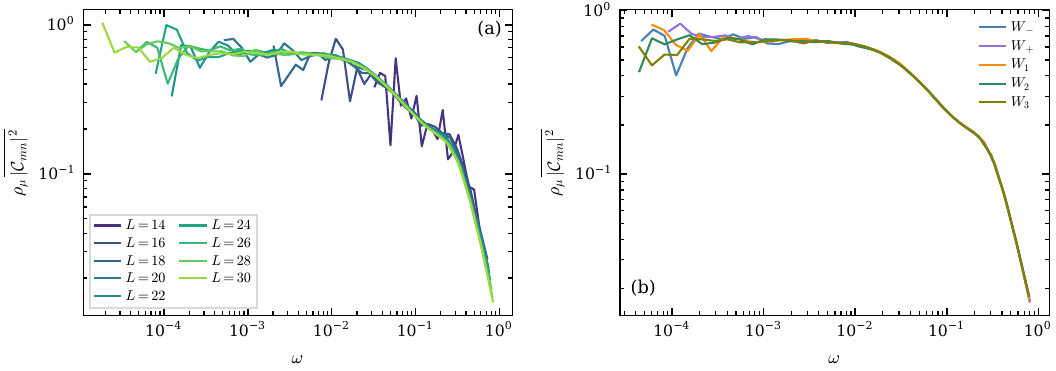}
\caption{The spectral function $|f_{\Oc}(\bar E,\omega)|^2 = \rho_\mu\,
\overline{|\Oc_{mn}|^2}$ at the band center. Left: smoothness and collapse across $L = 14$--$30$ for the
untwisted sector $W_-$, with a low-$\omega$ plateau that extends to lower $\omega$ as $L$ grows and a
fast high-frequency decay. Right: all five sectors at $L=26$ fall on one curve, so $f$ is
sector-independent within our resolution. The twisted $W_1$ curve overlaps the untwisted $W_-$ curve
exactly (eq.~\eqref{eq:mat2result}).}
\label{fig:f2}
\end{figure}

Figure~\ref{fig:f2} shows $\rho_\mu\,\overline{|\Oc_{mn}|^2}$, the finite-size estimator of
$|f_{\Oc}(\bar E,\omega)|^2$ at the band center. Here $\rho_\mu\simeq L\rho_b$ is the density of states of the
full sector, with $\rho_b$ that of one momentum block. The profiles collapse across $L$ onto a single smooth
function with a low-frequency plateau and a rapid high-frequency falloff, the standard chaotic shape
\cite{Beugeling2,MondainiRigol}, and the plateau extends to lower $\omega$ as $L$ grows, consistent with a
Thouless scale moving toward zero. At fixed size the spectral functions of all five sectors are
indistinguishable, so the smooth functions of the Fibonacci chain are sector-blind at this resolution.
The infinite-temperature autocorrelation functions, computed by typicality and Chebyshev time
evolution, agree with the Fourier transform of these matrix elements at the level of a few percent.
The comparison is in the repository \cite{CategoricalETHNote}.

\FloatBarrier
\section{Charged operators in the Fibonacci chain}
\label{sec:string}

In this section we construct the simplest charged operators of the Fibonacci chain, compute their
matrix elements, and test the categorical ETH ansatz on them. A charged object is in general a
collection of maps acting on and between twisted Hilbert spaces, since an anyon representation is
spread over several of them. Local operators are neutral, so the charged operators are extended
strings, but their charge sits at the two endpoints and the body of the string is transparent, so they
obey the same sector blindness as the local operators. The full analysis, with the drawings of the
constructions and the derivations, is in the repository \cite{CategoricalETHNote}.

\subsection{The open $\tau$-string family}
\label{strings}

Fix an interval $I = \{a, \dots, a{+}\ell{-}1\}$ of $\ell$ consecutive links of the untwisted chain.
Holding the two boundary links at definite charges $x_a = c$ and $x_{a+\ell-1} = d$, the admissible
interior labelings span the interval fusion tree
\begin{equation}
  \label{eq:interval}
  \mathcal H_I(c,d) = {\rm span}\big\{\ket{x_a{=}c,\,x_{a+1},\dots,x_{a+\ell-1}{=}d}\big\},
  \qquad
  \dim \mathcal H_I(c,d) = \big(N_\tau^{\,\ell-1}\big)_{cd},
\end{equation}
where $N_\tau = \left(\begin{smallmatrix}0&1\\1&1\end{smallmatrix}\right)$ is the Fibonacci fusion
matrix in the basis $(\mathbf 1,\tau)$, and the ring decomposes into cut-charge sectors
$\mathcal H_{\mathbf 1} \cong \bigoplus_{c,d}\mathcal H_I(c,d)\otimes\mathcal H_{\bar I}(d,c)$. The open
string is the transport of a probe $\tau$ anyon that builds $\Wt$ in eq.~\eqref{eq:Wexplicit}, run only
over $I$ and left open at both ends:
\begin{equation}
  \label{eq:partial-transporter}
  \big[\mathcal O_{I;c'd';cd}\big]_{y,x}
  = \prod_{i=a}^{a+\ell-2}
    \left(F^{\tau x_i\tau}_{y_{i+1}}\right)^{y_i}{}_{x_{i+1}},
  \qquad
  x_a = c,\; x_{a+\ell-1} = d,\; y_a = c',\; y_{a+\ell-1} = d',
\end{equation}
a map $\mathcal H_I(c,d)\to\mathcal H_I(c',d')$. At each end the endpoint charge fuses with the probe
$\tau$ and is glued to the complementary interval. Admissibility leaves four such ``basic junctions'' at
each end, $\mathbf 1\to\tau$, $\tau\to\mathbf 1$, and $\tau\to\tau$ in its two fusion channels, which
are recorded by the neighboring link outside $I$. The general string is a linear combination of junction
pairs, a 16-dimensional family, and the factorized dressings $v_{\rm L}\otimes v_{\rm R}$ give strings of
definite endpoint charge. The commutator $\|[O(\ell), \Pi^{(1)}_k]\|$ vanishes at machine precision for
every site $k$ in the interior of the string and outside it, and only the sites touching the two
endpoint links contribute. As with the neutral operators we use the Hermitian combination of the string
and its conjugate, at zero momentum in the untwisted sector.

\paragraph{The string in the twisted sector.} The same construction on the $L{+}1$ links of the twisted
chain gives the twisted string. Since the sectors $W_1,W_2,W_3$ are labeled by topological spin, we
average it over the twisted translation with a spin grading:
\begin{equation}
  \label{eq:twstring}
  O_s(\ell) \;=\; \frac{1}{5L}\sum_{n=0}^{5L-1}
    e^{-2\pi i s n/5L}\;\Ttw^{\,n}\,\tfrac{1}{2}\big(O(\ell) + O(\ell)^\dagger\big)\,
    \Ttw^{-n},
  \qquad
  \Ttw\,O_s(\ell)\,\Ttw^{-1} = e^{2\pi i s/5L}\,O_s(\ell),
\end{equation}
one operator per grade $s\in\mathbb Z_{5L}$, with $O_s(\ell)^\dagger=O_{-s}(\ell)$. 
The residue $s\bmod5$ fixes the ratio $e^{2\pi is/5}$ of the topological spins of the two sectors that $O_s$
connects.

\paragraph{The defect-creation operator.} The defect-creation operator
$\mathcal D:\mathcal H_{\mathbf 1}\to\mathcal H_\tau$ maps the periodic chain to the twisted chain by
inserting one new link $y_0$ at the seam:
\begin{equation}
  \label{eq:seaminsert}
  \mathcal D\,\ket{x_0\,x_1\cdots x_{L-1}}
  \;=\; \ket{y_0\,x_0\,x_1\cdots x_{L-1}}.
\end{equation}
There is one rectangular map $\mathcal D_\alpha$ per admissible junction $\alpha=(x_{L-1},y_0,x_0)$, four
in all, and the general operator is $\mathcal D(\zeta)=\sum_\alpha \zeta_\alpha \mathcal D_\alpha$. 
It commutes with the bulk projectors away from the seam. We average it over translations as in \eqref{eq:twstring}, with $\Ttw$ acting on the left and the
translation $T$ of the periodic chain on the right. This gives operators $\mathcal D_s$ that obey
$\Ttw\,\mathcal D_s\,T^{-1}=e^{2\pi is/5L}\,\mathcal D_s$. Since $T^L=1$ on the periodic chain, it follows
that $\Ttw^L\,\mathcal D_s=e^{2\pi is/5}\,\mathcal D_s$, so $\mathcal D_s$ maps only to the twisted sector
with topological spin $e^{2\pi is/5}$.

\paragraph{Endpoint charge.}
\label{app:cmatrix}
Transporting one endpoint once around the ring with the twisted translation, starting from the sector
$W_+$, maps each basic junction to a combination of the four,
$\Ttw^{L}\,\mathcal D_\beta\,P_+ = \sum_\alpha Q_{\alpha\beta}\,\mathcal D_\alpha\,P_+$, with $P_+$ the
projector onto $W_+$. Ordering the junctions $(x_{L-1},y_0,x_0)$ as
$(\mathbf 1,\tau,\tau)$, $(\tau,\tau,\mathbf 1)$, $(\tau,\tau,\tau)$, $(\tau,\mathbf 1,\tau)$,
we obtain the monodromy matrix
\begin{equation}
  \label{eq:Cmatrix}
  Q \;=\;
  \begin{pmatrix}
    0 & 0 & 0 & \phigold^{1/2} R_{\mathbf 1}\\[2pt]
    [F]_{\mathbf{11}}/R_\tau & 0 & 1 & 0\\[2pt]
    [F]_{\mathbf{11}}^2 R_{\mathbf 1}^2 & [F]_{\mathbf{11}} & [F]_{\mathbf{11}}^2 & 0\\[2pt]
    [F]_{\mathbf{11}}[F]_{\mathbf 1\tau}/R_{\mathbf 1} &
    [F]_{\mathbf{11}}[F]_{\mathbf 1\tau}/R_\tau &
    [F]_{\mathbf{11}}[F]_{\mathbf 1\tau}R_{\mathbf 1}^2 & 0
  \end{pmatrix},
\end{equation}
where $[F]_{\mathbf{11}}=\phigold^{-1}$, $[F]_{\mathbf 1\tau}=\phigold^{-1/2}$ and
$[F]_{\tau\tau}=-\phigold^{-1}$ are the entries of eq.~\eqref{eq:Fdata}, and $R_{\mathbf 1}=e^{4\pi i/5}$,
$R_\tau=e^{-3\pi i/5}$. The relation holds only on $W_+$. This sector carries the trivial anyon, so the
final sector is the charge of the endpoint, and $\Ttw^{L}$ reads its spin.
We evaluate $Q$ by contracting the transported junction with the original one in
the Hilbert--Schmidt inner product on $W_+$. The bulk of the ring contributes the power $B^{L-1}$ of a $3\times3$
Hermitian transfer matrix with eigenvalues $\phigold$ and $-\phigold^{-1}$ (twice), which collapses onto
its rank-one projector, and the only remaining amplitudes are the fusion weight $F$ and a single
crossing $\check R$ at the junction site. The result is independent of $L$, which we verify to machine
precision for $L=3$--$40$, and its closed form, built entirely from the $F$- and $R$-symbols, holds in
exact arithmetic, with $Q^5=\mathbf 1$. Its
characteristic polynomial factorizes as $(z-1)^2(z^2+\phigold z+1)$, with roots the topological spins
$\{1,1,e^{\pm4\pi i/5}\}$, and the multiplicities $(2,1,1)$ give the endpoint charge content
\begin{equation}
  \label{eq:endpointcontent}
  V_{\rm end}\;=\;2\,(\tau,\tau)\,\oplus\,(\tau,\mathbf 1)\,\oplus\,(\mathbf 1,\tau).
\end{equation}
The left eigenvectors of $Q$, the endpoint \emph{caps} $v$ with $v^\dagger Q=\theta\,v^\dagger$ for the
topological spin $\theta$ of the channel, project a dressing $\zeta$ onto definite anyon type, with
amplitude $v^\dagger\zeta$:
\begin{align*}
v_{(\tau,\mathbf 1)} &= \bigl(\phigold^{-1/2},\ \phigold^{-1/2},\ -\phigold^{-1/2},\ 1\bigr), \\
v_{(\mathbf 1,\tau)} &= \bigl(\phigold^{-1/2}R_{\mathbf 1}^{2},\ \phigold^{-1/2}R_{\mathbf 1},\ -\phigold^{-1/2}R_{\mathbf 1},\ 1\bigr), \\
(\tau,\tau):\quad
v^{(\tau,\tau)}_1 &= \bigl(\phigold^{-1/2}R_{\mathbf 1},\ \phigold^{-1/2}R_\tau,\ \phigold^{-3/2}R_\tau,\ 1\bigr),\qquad
v^{(\tau,\tau)}_2 = \bigl(\phigold^{-2}\overline{R_{\mathbf 1}^{2}},\ \phigold^{-2},\ 1,\ \phigold^{-3/2}R_{\mathbf 1}^{2}\bigr).
\end{align*}
A dressing $\zeta$ of definite charge satisfies $Q\zeta=\theta\zeta$, while a cap $v^\dagger$ extracts the amplitude $v^\dagger\zeta$. In this basis $Q$ is non-normal, and none of the four vectors $v$ above is a right eigenvector. Using any one of them as a dressing therefore mixes charges. Since $Q$ is categorical, the same caps arise on the twisted chain and for the defect-creation operator. The defect-creation operator has a single endpoint, while the net charge of an open string is the fusion channel of its two endpoint charges.

\subsection{Sector-changing ETH}
\label{sec:sectorchanging}

\begin{figure}[htbp]
\centering
\includegraphics[width=\textwidth]{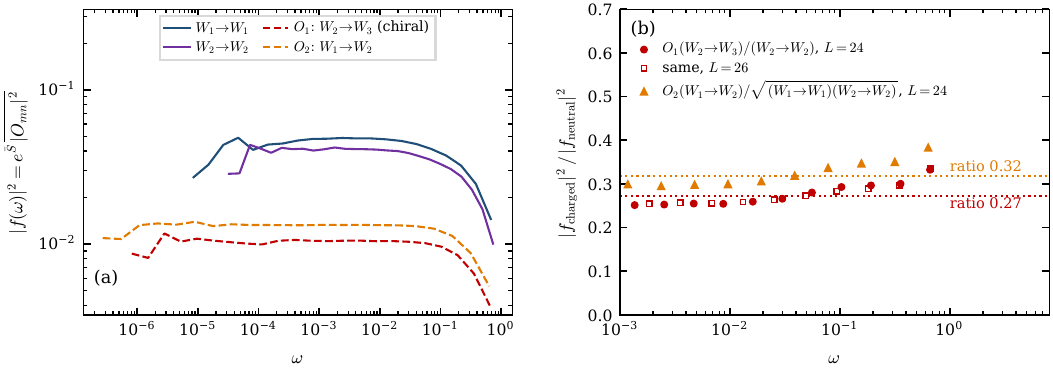}
\caption{Spectral functions of the twisted sector-changing operators ($L=24$, with the chiral ratio also
at $L=26$). (a) The spectral functions for the charged $O_1\!:W_2\to W_3$ and $O_2\!:W_1\to W_2$ are
proportional, over four decades in $\omega$, to the neutral within-sector functions $W_1\to W_1$ and
$W_2\to W_2$. (b) The charged-to-neutral ratio is approximately flat in $\omega$ across the thermal
window at a size-stable constant, $0.27$ for the chiral pair (coincident at $L=24$ and $L=26$) and $0.32$
for the $W_1\leftrightarrow W_{2,3}$ channels. The $W_1\to W_2$ channel joins sectors of different size,
so its neutral reference is the geometric mean of the $W_1\to W_1$ and $W_2\to W_2$ functions, and its
density weight is the same geometric mean $e^{\bar S}=\sqrt{\rho_1\rho_2}$ of eq.~\eqref{eq:wecharged},
so both ratios compare mean-square matrix elements directly. The conjugate chiral sectors give identical
spectral functions to machine precision. The proportionality constants depend on conventions.}
\label{fig:twstr}
\end{figure}

Between sectors carrying different anyons the ansatz \eqref{eq:wecharged} is purely off-diagonal,
with the mean entropy of the two sectors. In the untwisted chain the string of
charge $(\tau,\tau)$ is the only operator that connects $W_+$ and $W_-$, and the ansatz reads:
\begin{equation}
  \label{eq:ethcharged}
  \braket{m, W_+ | O^{(\tau,\tau)} (\ell)| n, W_-}
  \;=\; C^{(\tau,\tau)}_{W_-\to W_+}\;
  e^{-\bar S(\bar E)/2}\, f_{(\tau,\tau)}(\bar E,\omega)\, R^{(+-)}_{mn},
\end{equation}
where $C^{(\tau,\tau)}_{W_-\to W_+}=e^{-4\pi i/5}$ by \eqref{eq:CGFib}. At $L=28$ and $\ell=6$ the cross-sector magnitudes follow the half-normal distribution of the GOE, $\Gamma_{+-}\simeq1.57$, and exclude the Rayleigh distribution of the GUE. The neutral within-sector channel of the same string is GOE as well, with $\Gamma$ at $1.573$--$1.575$, and the charged and neutral spectral functions share one shape up to normalization. In the twisted chain the spin grade isolates the sector-changing amplitudes: $O_1$ connects $W_2\to W_3$ and $O_2$, $O_3$ connect $W_1$ to $W_2$, $W_3$ respectively. These channels are GOE-class as well, for example $\Gamma = 1.570$ for $O_1$ at $L=26$, and their spectral functions are proportional to the neutral ones over four decades in $\omega$ (figure~\ref{fig:twstr}). For $4\lesssim\ell<L/2$ the matrix elements depend only weakly on the length of the string, at the $10\%$ level, as expected for a charge carried by the endpoints. Eq.~\eqref{eq:blind} does not predict the proportionality of the charged and neutral spectral functions, since it compares the sectors of one charge and not different charges.

\subsection{Defect-creating operators}
\label{sec:boundary}

The anyons $(\tau,\mathbf 1)$ and $(\mathbf 1,\tau)$ live only in the twisted chain, so from the
untwisted chain only the defect-creation operator reaches them. The spin-graded $\mathcal D_s$ reaches
$W_1,W_2,W_3$ for $s\bmod5=0,2,3$, and the grades $s\equiv1,4$ vanish identically, since the endpoint
spectrum contains no such spins. Within each momentum block the matrix elements are real Gaussian, both for a
dressing of definite charge and for a single cap. In the best-resolved channel, $W_-\to W_1$, each single cap sits
within $2\%$ of $\Gamma=\pi/2$. The
block strength depends on the momentum transfer $p$ between the two chains, and for the equal-weight operator it
is not symmetric under $p\to-p$. We therefore normalize the matrix elements within each pair of momentum
blocks before combining their magnitudes to compute $\Gamma_O$.

The channel $W_-\!\to\!W_1$ connects the two components of the $(\tau,\tau)$ anyon, so the ansatz
\eqref{eq:wecharged} allows a diagonal term there, with $\delta_{mn}$ referring to the eigenbases matched
by the intertwiner. The two sectors are isospectral, so these are the $\omega=0$ pairs, the analog of
the matrix elements of $J_+$ between two magnetic components of one $SU(2)$ multiplet. At $L=16$ and $18$
they carry $2.0(2)$ and $2.1(1)$ times the off-diagonal power at $|\omega|$ below three level spacings, for an
operator of charge $(\tau,\tau)$, close to the GOE ratio $\Sigma^2_{\rm d}/\Sigma^2_{\rm od}=2$ of the fluctuation
term with no smooth part above it, since a nonzero $O_{(\tau,\tau)}(\bar E)$ would exceed the
off-diagonal power by a factor of order $D_b$. The charged content of the doublet channel is carried by
the fluctuations, as the ansatz prescribes.

\subsubsection{Partially polarized matrix elements}
\label{sec:hoyt}

Within a momentum block each tube charge contributes a single reduced operator, up to a factor. This is not
obvious for $(\tau,\tau)$, whose endpoint space is two-dimensional. However we find at $L=8$, $10$ and $12$ that
its two endpoint operators are proportional to each other within a block, with a ratio proportional to
$e^{i\pi/10}\tan(p/2)$ where $p$ is the momentum transfer. The antiunitary symmetry $\mathcal R\Theta$ maps the
reduced operator to itself up to a phase, so the matrix elements of an operator of definite charge have one common
phase in each block and are real Gaussian once we remove it. The phases of different charges differ. In the channel
$W_-\to W_1$ the charges $(\tau,\tau)$, $(\tau,\mathbf 1)$ and $(\mathbf 1,\tau)$ all contribute, so an operator
that mixes them is in general complex.
At fixed momentum transfer $p$, mean energy and frequency, we model the matrix elements by a complex
Gaussian with covariance eigenvalues $\sigma_1^2\ge\sigma_2^2$. Their magnitudes then follow the Hoyt
distribution, with the ratio
\begin{equation}
  \label{eq:gammahoyt}
  \Gamma(q)\;=\;\frac{\pi}{2}\,\frac{1+q^2}{E\!\big(1-q^2\big)^{2}},
  \qquad q=\frac{\sigma_2}{\sigma_1}\in[0,1],
\end{equation}
where $E$ is the complete elliptic integral of the second kind. It interpolates monotonically between
the GOE value $\pi/2$ at $q=0$ and the GUE value $4/\pi$ at $q=1$. We call matrix elements with $0<q<1$
partially polarized.

For example, take the two $(\tau,\tau)$ caps as the dressing, with the weights that they have when we expand the equal-weight dressing in the four caps, $0.53$ and $1.42$ in magnitude for caps of unit norm. For pairs of blocks with opposite momenta in $W_-$ and $W_1$, we measure $\Gamma_O\simeq1.50$ for this combination and $\Gamma_O\simeq1.60$ for either cap alone at $L=16$, $18$ and $20$. We divide the matrix elements by their root mean square in each energy and frequency bin within each pair of blocks before combining their magnitudes~\cite{CategoricalETHNote}. The value of $q$ in \eqref{eq:gammahoyt} varies with the momentum transfer. Each cap on its own gives matrix elements with one common phase in each block, since $\mathcal R\Theta$ maps the cap to itself up to a phase, but the phases of the two caps differ by $\pi/10$. The two do not combine into one phase, as the two copies of $(\tau,\tau)$ do, because a cap used as a dressing does not have a definite charge and the operator still contains $(\tau,\mathbf 1)$ and $(\mathbf 1,\tau)$. The equal-weight operator contains more of them, and there the median over momentum blocks is $q\simeq0.58$, that is $\Gamma(q)\simeq1.32$, at $L=8$, $10$ and $12$. At the same lengths the operator of charge $(\tau,\tau)$ has $q=0$ in every momentum block. The small $\Gamma_O$ is therefore a property of the operator and not a violation of the ETH, which asks us to resolve the tube charge of the operators as well as of the states.

\subsection{Clebsch--Gordan structure}
\label{sec:we}

Assuming sector blindness, the ansatz predicts that, at fixed anyon charge, the ratios of spectral functions of different channels
of the same operator are ratios of squared magnitudes of Clebsch--Gordan coefficients, independent of $\omega$. The isotopy
normalization of section~\ref{sec:wetheorem} fixes these ratios, and we test them in this section.

\paragraph{The CG coefficients.} We evaluate the diagram \eqref{eq:weCGdiagram} for the Fibonacci chain. Each line is
its own dual, so we drop the bars and write an anyon as a pair of lines $(a,b)$ with $a,b\in\{\mathbf 1,\tau\}$. Let
$[F^{abc}_d]_{ef}$ change the basis from the tree $((ab)_e\,c)_d$ to the tree $(a\,(bc)_f)_d$. For a charge $\nu=(a_1,b_1)$ that ends
on the line $x$, a source $\mu=(a_2,b_2)$ in $\mathcal H_y$ and a target $\mu'=(a_3,b_3)$ in $\mathcal H_{y'}$ we find
\begin{equation}
  \label{eq:CGFib}
  C^{\,\nu x}_{\mu y\to\mu' y'}=\Big(\frac{d_\nu\,d_\mu}{d_{\mu'}}\,\frac{d_{y'}}{d_x\,d_y}\Big)^{1/4}
  \sum_{u,w}\,[F^{a_1b_1y}_{y'}]_{xw}\,[F^{b_1a_2b_2}_{w}]_{uy}\,R^{b_1a_2}_u\,
  [F^{a_2b_1b_2}_{w}]_{ub_3}\,[F^{a_1a_2b_3}_{y'}]_{a_3w}\,,
\end{equation}
where $u$ and $w$ run over $\mathbf 1$ and $\tau$. A symbol vanishes when fusion forbids it. Otherwise $[F^{abc}_d]_{ef}$ is one
if any of $a,b,c,d$ is trivial, $R^{ab}_c$ is one if $a$ or $b$ is trivial, and the remaining values are those of
\eqref{eq:Fdata} and the text below it. The first two $F$-moves bring the lines $b_1$ and $a_2$ to a common vertex, $R$ crosses
them, and the last two $F$-moves fuse the lines into those of the target. In the prefactor, the first ratio is the isotopy
normalization and the second normalizes the junction of $x$ and $y$.

\begin{table}[htbp]
\centering
\setlength{\tabcolsep}{6pt}
\begin{tabular}{ll|lllll}
\hline\hline
charge $\nu$ & line $x$ & $1$ & $\phigold^{-1/2}$ & $\phigold^{-1}$ & $\phigold^{-2}$ & $\sqrt5\,\phigold^{-5/2}$ \\
\hline
$(\mathbf 1,\mathbf 1)$ & $\mathbf 1$ & $W_aW_a$ & & & & \\
$(\tau,\tau)$ & $\mathbf 1$ & $W_+W_-$, $W_-W_-$ & $W_1W_2$, $W_1W_3$ & $W_2W_3$ & $W_1W_1$ & \\
$(\tau,\tau)$ & $\tau$ & $W_+W_1$ & $W_-W_2$, $W_-W_3$, $W_2W_3$ & & $W_-W_1$, $W_1W_2$, $W_1W_3$ & $W_1W_1$ \\
$(\tau,\mathbf 1)$ & $\tau$ & $W_+W_2$, $W_2W_2$ & $W_-W_1$, $W_1W_3$ & $W_-W_3$ & $W_1W_1$ & \\
$(\mathbf 1,\tau)$ & $\tau$ & $W_+W_3$, $W_3W_3$ & $W_-W_1$, $W_1W_2$ & $W_-W_2$ & $W_1W_1$ & \\
\hline\hline
\end{tabular}
\caption{The squared CG coefficients $|C|^2$ of the Fibonacci chain in the isotopy normalization, from \eqref{eq:CGFib}. The columns index values of $|C|^2$, and the entries are the channels with that $|C|^2$. Here $W_aW_b$ stands for the channel $W_a\to W_b$ and its reverse, which have the same $|C|^2$, and $W_aW_a$ in the first row for all five sectors. All other channels vanish.}
\label{tab:CGFib}
\end{table}

Table~\ref{tab:CGFib} lists $|C|^2$ for every charge and every channel. We use only some of these below. To give an idea how the diagrams work, we can walk through two simple examples. In $W_+\to W_-$ the source is trivial. The charge is a cup of the $\tau$ line and the target is a cap, each divided by $\sqrt{\phigold}$. They close into a loop, whose value is $d_\tau=\phigold$, so $C^{(\tau,\tau)}_{W_+\to W_-}=1$. In $W_2\to W_3$ one leg of the cup crosses the source line, and a cap joins the other leg to it. What is left is a single line with a curl, which is a phase, divided by $\sqrt{\phigold}$. Therefore $|C^{(\tau,\tau)}_{W_2\to W_3}|^2=\phigold^{-1}$.

\paragraph{Normalization.} Three operators carry the charge $(\tau,\tau)$: the untwisted string $W_+\!\to\!W_-$, the twisted string $W_2\!\to\!W_3$, and the defect-creation operator $W_+\!\to\!W_1$. The ratio $\mathcal I_{+-}(\omega)/\mathcal I_{23}(\omega)$ of the spectral functions $\mathcal I_{ab}=e^{\bar S}\,\overline{|O_{mn}|^2}$, which eq.~\eqref{eq:wecharged} gives as $|C|^2|f|^2$, is flat in $\omega$ to $1\%$ below $\omega\approx0.07$ (Fig.~\ref{fig:ratio}). There it lies about $3\%$ above $\phigold$ at $L=24$, and it falls to about $1\%$ below $\phigold$ at $\omega=0.2$. At accessible sizes its value depends on the lengths of the two arcs, and this finite-size drift sets its uncertainty. For the trace ratio
$\Tr[P_+O_0P_-O_0]/\Tr[P_3O_1P_2O_1^\dagger]$ we use strings of length $\ell=2$ with equal weights at both ends.
In the periodic chain $O_0$ is the average of $\tfrac12(O(2)+O(2)^\dagger)$ over the $L$ translations.
In the twisted chain we use $O_1$ of \eqref{eq:twstring} with $s=1$.
At equal arc length the endpoint amplitudes and the factors from the body of the string divide out.
The ratio is independent of the Hamiltonian and of any energy window. It decreases monotonically from $1.6222$ at $L=12$ to
$1.6193$ at $L=20$, toward the golden ratio $\phigold=1.61803\ldots$.
The corrections are consistent with $L^{-2}$ at large $L$. The string carries momentum $0$ in the periodic
chain and $2\pi/(5L)$ in the twisted chain. When we increase the twisted momentum, the corrections grow
approximately as the square of the momentum difference.
The limit is $\phigold$, the ratio of the squared CG coefficients of the two channels in
Table~\ref{tab:CGFib}, since the sector sizes cancel in the ratio of traces. With orthonormal coupled states the coefficient of $W_2\to W_3$ would carry an extra factor
$1/\sqrt\phigold$ and the ratio would be $\phigold^2$, so the measurement selects the isotopy
normalization as the one in which sector blindness holds. 
The ratio $\mathcal I_{+1}(\omega)/\mathcal I_{+-}(\omega)$ is flat in $\omega$ as well, and every matrix element
that the categorical ETH predicts to vanish does vanish.

\paragraph{The chirality ratio.}
\label{app:rkin}
The relative phases of the caps defined below eq.~\eqref{eq:endpointcontent} appear only through
interference, in an operator of indefinite anyon type. We probe them with the equal-weight
defect-creation operator $\mathcal D=\sum_\alpha\mathcal D_\alpha$. With the channel strength
$\mathcal I_{W_a\to W_b}(\omega)\equiv e^{\bar S}\,\overline{|\mathcal D_{mn}|^{2}}$, the chirality ratio
$\mathcal X=\mathcal I_{W_+\to W_2}/\mathcal I_{W_+\to W_3}$ compares its two chiral channels. The sectors
of the two conjugate charges are paired (section~\ref{sec:fib:chaos}), so
their entropies, reduced spectral functions and Clebsch--Gordan magnitudes are equal and cancel in $\mathcal X$,
which is independent of $\omega$ and measures the operator's two channel coefficients alone. Projected onto the $W_+$ source,
each chiral channel is rank one, and a defect-creation operator with any dressing $\zeta\in\mathbb C^4$
collapses to a single reduced operator per channel,
\begin{equation}
  \label{eq:rankone}
  \mathcal D_s(\zeta)\,P_+ \;=\; c_s(\zeta)\,X_s,
  \qquad c_s(\zeta)=u_s^{T}\zeta,\quad u_s=\frac{\bar v_s}{v_s^\dagger v_s},\quad s=2,3,
\end{equation}
an identity that holds at $10^{-15}$ for $L=8$--$16$, with $X_s$ canonically normalized. The component
ratio of the two conjugate caps, $v_{(\mathbf 1,\tau)}/v_{(\tau,\mathbf 1)}=(R_{\mathbf 1}^{2},R_{\mathbf
1},R_{\mathbf 1},1)$, grades the basic junctions into three classes by the power of $R_{\mathbf 1}$.
Writing $I_k(\zeta)$ for the operator's total junction amplitude in class $k$, the sum of
$\bar v_{(\tau,\mathbf 1),\alpha}\,\zeta_\alpha$ over the class, the two coefficients are, up to a common
norm:
\begin{equation}
  \label{eq:rkingeneral}
  c_2(\zeta)\;=\;I_0+I_1+I_2,
  \qquad
  c_3(\zeta)\;=\;I_0+\bar R_{\mathbf 1}\,I_1+\bar R_{\mathbf 1}^{2}\,I_2,
\end{equation}
so the conjugate channel sees the same three amplitudes, with class $k$ rotated by the $k$-th power of
the topological spin. For the equal-weight operator $I_0=1$, $I_1=0$ and $I_2=\phigold^{-1/2}$, which
gives
\begin{equation}
  \label{eq:chiraldecomp}
  c_2 \;=\; 1+\phigold^{-1/2},
  \qquad
  c_3 \;=\; 1+\phigold^{-1/2}\,e^{2\pi i/5},
\end{equation}
and the closed form
\begin{equation}
  \label{eq:rkin}
  \mathcal X = \frac{|1+\phigold^{-1/2}|^2}
  {|1+\phigold^{-1/2} e^{2\pi i/5}|^2}
  = \frac{\phigold^{5/2}+2\phigold}{\phigold^{5/2}+1}
  = 1.51639\ldots
\end{equation}
The measured ratio, weighted over $L=16$--$24$, is $1.5141(38)$. Summed over all pairs of states,
the ratio of the squared Frobenius norms of the two channels agrees with the prediction $|c_2(\zeta)/c_3(\zeta)|^2$ to twelve
digits at $L=8$, $10$ and $12$, for this and five random complex dressings. The asymmetry comes from the relative
phase $e^{2\pi i/5}=\bar R_{\mathbf 1}^{2}$ between the two terms in $c_3$ in Eq.~\eqref{eq:chiraldecomp}, which is purely categorical. No
fusion-rule counting could produce it, since any quantity built from the fusion rules alone is invariant
under conjugating the braiding, which exchanges the two channels and would force $\mathcal X=1$. The
interference phase is the relative phase of the reality conditions that $\mathcal R\Theta$ imposes on
the two chiral caps, $-R_\tau = \bar R_{\mathbf 1}^{2}$, and the difference of such phases between charges
produces the partially polarized elements of Section~\ref{sec:hoyt}.

\paragraph{The diagonal term.} The diagonal term of the ansatz \eqref{eq:wecharged} makes a separate
prediction. As for a vector operator within a spin multiplet, fusion allows diagonal channels for a
non-trivial charge, here $(\tau,\tau)\in(\tau,\tau)\otimes(\tau,\tau)$, with a smooth diagonal function
$C^{\,\nu}_{W_a\to W_a}O_\nu(\bar E)$ in the sectors $W_a=W_-,W_1$. This competes with sector blindness: at fixed string
length the binned diagonal curves of the open string coincide across all five sectors, in the allowed
and in the forbidden channels\footnote{At $L=22$ and $L=24$ the binned curves of the five sectors
differ pairwise by at most $5\times10^{-3}$ and $1.5\times10^{-3}$, consistent with the statistical
error and falling by about a factor of three between the two sizes. The curves of $W_2$ and $W_3$
coincide exactly, by the conjugation that pairs the chiral sectors.}. Long strings resolve it. 
For the charge $(\tau,\tau)$ we find from \eqref{eq:CGFib} that
$C^{(\tau,\tau)}_{W_1\to W_1}=[F]_{\tau\tau}\,C^{(\tau,\tau)}_{W_-\to W_-}$ with $[F]_{\tau\tau}=-\phigold^{-1}$, while by
\eqref{eq:intertwinerprops} a neutral operator has the same matrix elements in $W_-$ and $W_1$. For the open string $O(\ell)$ with equal-weight
dressing at both ends, on the same $\ell$ links of the two chains, the difference of the averages over $W_-$ and $W_1$
therefore isolates the charged diagonal. It is $\phigold$ times the charged average in $W_-$, and at infinite temperature we find
\begin{equation}
  \label{eq:diagwrap}
  \frac{{\rm Tr}_{W_-}\,O(\ell)}{D_-}
  \;-\;\frac{{\rm Tr}_{W_1}\,O(\ell)}{D_1}
  \;=\; c_\ell\; \phigold^{-2(L-\ell)}\,,
\end{equation}
with $D_-=D_1$ the dimension of the two sectors and $c_\ell$ independent of $L$ to four digits over $L=10$--$16$. At
large $\ell$
\begin{equation}
  \label{eq:clasymp}
  c_\ell \;=\; (-1)^{\ell}\,\phigold^{-2}\left(1+O(\phigold^{-2\ell})\right)\,.
\end{equation}
This charged diagonal is thus exponentially small in $L$ at fixed $\ell$, as required by locality, and of order one for a string that extends across the chain. The averages over $W_-$ and $W_+$, which belong to different anyons, differ in the same way, with the limit $(-1)^\ell\phigold^{-1}$ in place of $(-1)^\ell\phigold^{-2}$.

We test the CG coefficient of the channel $W_-\to W_-$ in the fluctuation term. Each charge $\nu$ contributes
$|C^{\,\nu}_{W_a\to W_b}|^2\,|f_\nu(\omega)|^2$ to the strength $\mathcal I_{ab}$ of the untwisted channel
$W_a\to W_b$. Since $|C^{(\tau,\tau)}_{W_+\to W_-}|^2=1$, we obtain
\begin{equation}
  \label{eq:cgdiag}
  \frac{\mathcal{I}_{--}(\omega)-\mathcal{I}_{++}(\omega)}{\mathcal{I}_{+-}(\omega)}
  \;=\;\big|C^{(\tau,\tau)}_{W_-\to W_-}\big|^2,
\end{equation}
where the operator-dependent functions cancel. Evaluated on eight dressings, the combination converges
to a common value as $L$ grows, with a spread across dressings that falls to $0.06$ at $L=20$, while
the individual $\mathcal I_{ab}$ do not. For the equal-weight string the value is $1.003(4)$ at
$L=28$. 
Table~\ref{tab:CGFib} predicts the value one. Within the diagonal blocks the string also obeys the GOE fluctuation relation,
with $\Sigma^2_{\rm d}/\Sigma^2_{\rm od}=1.98$ and $1.96$ in $W_+$ and $W_-$ at $L=24$.

\end{document}